\documentclass[
paper=letter,%
numbers=noendperiod,%
captions=nooneline,%
DIV=10%
]{scrartcl}

\usepackage[T1]{fontenc}%
\usepackage{lmodern}%
\usepackage[american]{babel}%
\usepackage{microtype}%

\usepackage[
hyperref,%
table%
]{xcolor}%

\usepackage{scrlayer-scrpage}%

\usepackage{calc}%
\usepackage{rotating}%
\usepackage{amsmath}%
\usepackage{mathtools}%
\usepackage{amssymb}%
\usepackage{amsthm}%
\usepackage{thmtools}%
\usepackage{etoolbox}%
\usepackage{xparse}%
\usepackage{bm}%
\usepackage{bbm}%
\usepackage{enumitem}%
\usepackage[calc]{datetime2}%
\usepackage{graphicx}%
\usepackage{grffile}%
\usepackage{tikz}%
\usepackage{wrapfig}%
\usepackage{tabularx}%
\usepackage{siunitx}%
\usepackage{booktabs}%
\usepackage{multirow}%
\usepackage{fancyvrb}%
\usepackage{textcomp}%
\usepackage{listings}%
\usepackage{csquotes}%
\usepackage{pgfplots} \pgfplotsset{width=6cm,compat=1.9}%
\usepackage{dsfont} %
\usepackage[
style=authoryear,%
dashed=false,%
hyperref=true,%
useprefix=true,%
maxnames=2,%
uniquelist=minyear,%
maxbibnames=6,%
uniquename=false,%
seconds=true,%
date=iso,%
urldate=iso%
]{biblatex}%
\usepackage[
hypertexnames=false,%
setpagesize=false,%
pdfborder={0 0 0},%
pdfstartview=Fit,%
bookmarksopen=true,%
bookmarksnumbered=true%
]{hyperref}%
\usepackage[hyphens]{xurl}
\hypersetup{breaklinks=true}

\setkomafont{pageheadfoot}{\normalfont\normalcolor\sffamily}%
\setkomafont{pagenumber}{\normalfont\normalcolor\sffamily}%
\automark{section}%
\setkomafont{captionlabel}{\normalfont\normalcolor\sffamily\bfseries}%

\newcommand*{\mysquare}{\rule[0.18em]{0.36em}{0.36em}}
\newcommand*{\mytriangle}{\raisebox{0.12em}{\resizebox{0.48em}{0.48em}{$\blacktriangleright$}}}
\newcommand*{\mybar}{\rule[0.32em]{0.62em}{0.08em}}
\newcommand*{\mydot}{\raisebox{0.14em}{\resizebox{0.44em}{!}{$\bullet$}}}
\setlist{%
  align=left,%
  labelindent=0mm, %
  leftmargin=!,%
  itemindent=0mm, %
  listparindent=\parindent,%
  parsep=0mm,%
  topsep=1mm,%
  itemsep=1mm%
}
\setlist[itemize,1]{label={\mysquare}, labelwidth=\widthof{\mysquare\ }}%
\setlist[itemize,2]{label={\mytriangle}, labelwidth=\widthof{\mytriangle\ }}%
\setlist[itemize,3]{label={\mybar}, labelwidth=\widthof{\mybar\ }}%
\setlist[itemize,4]{label={\mydot}, labelwidth=\widthof{\mydot\ }}%
\setlist[enumerate,1]{label=\arabic*), labelwidth=\widthof{9)}}%
\setlist[enumerate,2]{label=\arabic{enumi}.\arabic*), labelwidth=\widthof{9.9)}}%
\setlist[enumerate,3]{label=\arabic{enumi}.\arabic{enumii}.\arabic*), labelwidth=\widthof{9.9.9)}}%
\setlist[enumerate,4]{label=\arabic{enumi}.\arabic{enumii}.\arabic{enumiii}.\arabic*), labelwidth=\widthof{9.9.9.9)}}%

\allowdisplaybreaks%
\newcommand*{\abstractnoindent}{}%
\let\abstractnoindent\abstract
\renewcommand*{\abstract}{\let\quotation\quote\let\endquotation\endquote
  \abstractnoindent}
\deffootnote[1em]{1em}{1em}{\textsuperscript{\thefootnotemark}}%
\definecolor{blue}{RGB}{58, 95, 205}%
\definecolor{red}{RGB}{205, 41, 144}%
\definecolor{orange}{RGB}{238, 118, 0}%
\definecolor{chocolate}{RGB}{205, 102, 29}%

\lstdefinestyle{input}{
  backgroundcolor=\color{black!12},%
  commentstyle=\itshape\color{black!50},%
  keywordstyle=\bfseries\color{black},%
  stringstyle=\color{black}%
}

\lstdefinestyle{output}{
  backgroundcolor=\color{black!6}%
}

\lstdefinestyle{codestyle}{
  language={},%
  keywords={},%
  otherkeywords={}%
}

\lstnewenvironment{codeinput}[1][]{%
  \lstset{style=input, style=codestyle}
  #1%
}{\vspace{-0.25\baselineskip}}%

\lstnewenvironment{codeoutput}[1][]{%
  \lstset{style=output, style=codestyle}
  #1%
}{\vspace{-0.25\baselineskip}}%

\expandafter\let\csname Sinput\endcsname\relax
\expandafter\let\csname endSinput\endcsname\relax
\expandafter\let\csname Soutput\endcsname\relax
\expandafter\let\csname endSoutput\endcsname\relax

\lstdefinestyle{Rstyle}{
  language=R,%
  keywords={},%
  otherkeywords={}%
}

\lstnewenvironment{Sinput}[1][]{%
  \lstset{style=input, style=Rstyle}
  #1%
}{\vspace{-0.25\baselineskip}}%

\lstnewenvironment{Soutput}[1][]{%
  \lstset{style=output, style=Rstyle}
  #1%
}{\vspace{-0.25\baselineskip}}%

\lstdefinestyle{Cstyle}{
  language=C,%
  keywords={},%
  otherkeywords={}%
}

\lstnewenvironment{Cinput}[1][]{%
  \lstset{style=input, style=Cstyle}
  #1%
}{\vspace{-0.25\baselineskip}}%

\lstnewenvironment{Coutput}[1][]{%
  \lstset{style=output, style=Cstyle}
  #1%
}{\vspace{-0.25\baselineskip}}%

\lstdefinestyle{Bashstyle}{
  language=bash,%
  keywords={},%
  otherkeywords={}%
}

\lstnewenvironment{Bashinput}[1][]{%
  \lstset{style=input, style=Bashstyle}
  #1%
}{\vspace{-0.25\baselineskip}}%

\lstnewenvironment{Bashoutput}[1][]{%
  \lstset{style=output, style=Bashstyle}
  #1%
}{\vspace{-0.25\baselineskip}}%

\lstdefinestyle{LaTeXstyle}{
  language=[LaTeX]TeX,%
  texcs={},%
  keywords={},%
  otherkeywords={}%
}

\lstnewenvironment{LaTeXinput}[1][]{%
  \lstset{style=input, style=LaTeXstyle}
  #1%
}{\vspace{-0.25\baselineskip}}%

\lstnewenvironment{LaTeXoutput}[1][]{%
  \lstset{style=output, style=LaTeXstyle}
  #1%
}{\vspace{-0.25\baselineskip}}%

\DeclareNameAlias{sortname}{family-given}%
\DefineBibliographyExtras{american}{\DeclareQuotePunctuation{}}%
\renewbibmacro*{volume+number+eid}{%
  \setunit*{\addcomma\space}%
  \printfield{volume}%
  \printfield{number}}
\DeclareFieldFormat*{number}{(#1)}
\DeclareFieldFormat*{title}{#1}%
\DeclareFieldFormat{doi}{%
  \ifhyperref
    {\href{http://dx.doi.org/#1}{\nolinkurl{doi:#1}}}%
    {\nolinkurl{doi:#1}}}%
\renewbibmacro*{in:}{}%
\DeclareFieldFormat{isbn}{ISBN #1}%
\DeclareFieldFormat{pages}{#1}%
\DeclareFieldFormat{url}{\url{#1}}%
\DeclareFieldFormat{urldate}{\mkbibparens{#1}}%
\renewcommand*{\cite}[2][]{\textcite[#1]{#2}}%

\makeatletter
\renewcommand\thmt@autorefsetup{%
  \@xa\def\csname\thmt@envname autorefname\@xa\endcsname\@xa{\thmt@thmname}%
}
\makeatother

\newif\ifstarttheorem
\declaretheoremstyle[%
  spaceabove=0.5em,
  spacebelow=0.5em,
  headfont=\sffamily\bfseries\global\starttheoremtrue,
  notefont=\sffamily\bfseries,
  notebraces={(}{)},
  headpunct={},
  bodyfont=\normalfont,
  postheadspace=\newline%
]{myMainStyle}
\declaretheorem[style=myMainStyle, numberwithin=section]{definition}%
\declaretheorem[style=myMainStyle, sibling=definition]{proposition}
\declaretheorem[style=myMainStyle, sibling=definition]{lemma}
\declaretheorem[style=myMainStyle, sibling=definition]{theorem}

\declaretheorem[style=myMainStyle, sibling=definition]{remark}
\declaretheorem[style=myMainStyle, sibling=definition]{example}

\makeatletter
\preto\itemize{%
  \if@inlabel
    \ifstarttheorem
      \mbox{}\par\nobreak\vskip\glueexpr-\parskip-\baselineskip+0.25em\relax\hrule\@height\z@
    \fi%
  \fi%
  \global\starttheoremfalse%
 \def\tempa{proof}%
 \ifx\tempa\mycurrenvir
    \ifstarttheorem
      \mbox{}\par\nobreak\vskip\glueexpr-\parskip-\baselineskip+0.25em\relax\hrule\@height\z@
    \fi%
 \fi%
 \global\starttheoremfalse%
}
\preto\enditemize{\global\starttheoremfalse}
\makeatother

\makeatletter
\preto\enumerate{%
  \if@inlabel
    \ifstarttheorem
      \mbox{}\par\nobreak\vskip\glueexpr-\parskip-\baselineskip+0.25em\relax\hrule\@height\z@
    \fi%
  \fi%
  \global\starttheoremfalse%
 \def\tempa{proof}%
 \ifx\tempa\mycurrenvir
    \ifstarttheorem
      \mbox{}\par\nobreak\vskip\glueexpr-\parskip-\baselineskip+0.25em\relax\hrule\@height\z@
    \fi%
 \fi%
 \global\starttheoremfalse%
}
\preto\endenumerate{\global\starttheoremfalse}
\makeatother

\makeatletter
\NewDocumentCommand{\tmb}{O{0.1mm} O{0.1mm} O{0.88} m m m}{%
  \mathrel{%
    \vbox{\offinterlineskip\m@th
      \ialign{%
        \hfil##\hfil\cr
        $\scriptscriptstyle\text{\scalebox{#3}{#4}}\mathstrut$\cr%
        \noalign{\vspace{#1}}%
        \vtop{%
          \ialign{%
            \hfil##\hfil\cr
            $#5$\cr\noalign{\vspace{#2}}%
            $\scriptscriptstyle\text{\scalebox{#3}{#6}}\mathstrut$\cr%
          }%
        }\cr
      }%
    }%
  }%
}
\makeatother

\makeatletter
\NewDocumentCommand{\tmbc}{O{0.1mm} O{0.1mm} O{0.88} m m m}{%
  \mathrel{%
    \vbox{\offinterlineskip\m@th
      \ialign{%
        \hfil##\hfil\cr
        $\scriptscriptstyle\mathclap{\text{\scalebox{#3}{#4}}}\mathstrut$\cr%
        \noalign{\vspace{#1}}%
        \vtop{%
          \ialign{%
            \hfil##\hfil\cr
            $#5$\cr\noalign{\vspace{#2}}%
            $\scriptscriptstyle\mathclap{\text{\scalebox{#3}{#6}}}\mathstrut$\cr%
          }%
        }\cr
      }%
    }%
  }%
}
\makeatother

\usetikzlibrary{shapes.geometric}

\newcommand*{\T}{^{\top}}

\newcommand*{\isim}{\tmb{\tiny{ind.}}{\sim}{}}
\newcommand*{\deq}{\tmb{\tiny{d}}{=}{}}

\newcommand*{\IN}{\mathbb{N}}

\newcommand*{\IR}{\mathbb{R}}

\newcommand*{\Exp}{\operatorname{Exp}}

\newcommand*{\Ig}{\operatorname{Ig}}

\newcommand*{\U}{\operatorname{U}}
\newcommand*{\B}{\operatorname{B}}

\newcommand*{\N}{\operatorname{N}}

\newcommand*{\Beta}{\operatorname{Beta}}
\newcommand*{\BetaB}{\operatorname{BetaB}}

\newcommand*{\I}{\mathbbm{1}}
\newcommand*{\id}{\operatorname{id}}
\newcommand*{\rd}{\mathrm{d}}

\newcommand*{\supp}{\operatorname{supp}}
\newcommand*{\ran}{\operatorname{ran}}

\newcommand*{\D}{\operatorname{D}}

\newcommand*{\ET}{\operatorname{ET}}
\newcommand*{\LS}{\mathcal{LS}}

\newcommand*{\MSE}{\operatorname{MSE}}

\renewcommand*{\P}{\mathbb{P}}
\newcommand*{\E}{\mathbb{E}}

\newcommand*{\var}{\operatorname{var}}
\newcommand*{\cov}{\operatorname{cov}}
\newcommand*{\cor}{\operatorname{cor}}

\newcommand*{\eps}{\varepsilon}

\begin{document}
\thispagestyle{plain}
\begin{center}
  \sffamily
  {\bfseries\LARGE Compound copulas: A unifying theory for major dependence model constructions\par}
  \bigskip\smallskip
  {\Large Marius Hofert\footnote{Department of Statistics and Actuarial Science, The University of
      Hong Kong,
      \href{mailto:mhofert@hku.hk}{\nolinkurl{mhofert@hku.hk}}.},
    Zhiyuan Pang\footnote{Department of Statistics and Actuarial Science, The University of
      Hong Kong,
      \href{mailto:markus.pang@connect.hku.hk}{\nolinkurl{markus.pang@connect.hku.hk}}.}
    \par
    \bigskip
    \today\par}
\end{center}
\par\smallskip
\begin{abstract}
  The class of compound copulas (CCs) is introduced, in which each component of
  a vector of dependent random variables is linked to a subset of dependent
  latent variables through linking functions. CCs have a mixture representation
  and intuitive stochastic representation suitable for sampling. Fundamental
  dependence properties of CCs are derived analytically, along with a general
  tail copula formula under a tail scaling condition, by which the multivariate
  maximal tail concordance measure for capturing asymmetric tail dependence can
  be determined. Major and frequently used copula classes and transformations
  can be recovered as special cases of CCs, including elliptical copulas,
  Archimax (and thus Archimedean and extreme value) copulas, factor copulas,
  Liebscher copulas, Bernstein copulas, and smooth empirical copulas. As an
  example of the remarkable modeling flexibility brought by CCs, a smooth
  empirical copula with tail dependence is constructed.
\end{abstract}
\minisec{Keywords}
Composite copula; latent factor models; elliptical copulas; smooth empirical
copulas; tail dependence.
\minisec{MSC2010}
62H05, %
60E05, %
62E15, %
62H20. %

\section{Introduction}\label{sec:intro}
Modeling complex dependence structures is a central task in multivariate
statistics, and copulas have become a standard tool for this purpose. One
strategy for constructing a new copula from given ones is to compose two copulas
via a set of linking functions. \cite{xiefangyangbu2022} studied the resulting
\emph{composite copulas}
$C(\bm{u})=\E\bigl(C'(H_1(u_1,U_1''),\dots,$ $H_d(u_d,U_d''))\bigr)$,
$\bm{u}\in[0,1]^d$, where $C'$ and $C''$ are $d$-dimensional copulas, and each
$H_j:[0,1]^2\to[0,1]$ is increasing in its first argument and satisfies
$\int_0^1H_j(x,y)\,\rd y=x$, $x\in[0,1]$. A stochastic representation for this
construction is $\bm{U}=(H_{1}^{-1}(U_1',U_1''),\dots,H_d^{-1}(U_d',U_d''))$ for
independent $\bm{U}'\sim C'$ and $\bm{U}''\sim C''$, where $H_j^{-1}$ denotes
the generalized inverse of $H_j$ with respect to its first argument.  It was
shown that Archimedean copulas, Liebscher copulas, max-copulas
(see \cite{zhao2018semiparametric}), Bernstein copulas, and
Farlie--Gumbel--Morgenstern copulas are special cases of composite copulas.

While flexible, the construction of composite copulas has three limitations.
First, $C'$ is required to be a copula. Second, the copula $C''$ of the latent
random vector $\bm{U}''$ must have dimension $d''$ equal to the dimension $d'$
of $C'$.  And third, each coordinate of $C'$ receives precisely one latent
variable from $C''$. In this paper, we introduce compound copulas (CCs) to
generalize composite copulas to overcome these limitations. A CC does not
require $C'$ to be a copula for $C$ to be one as long as $C'$ is a distribution
function on $[0,1]^d$ subject to some constraints. CCs also allow $C''$ to be of
an arbitrary dimension $d''\ge 1$. CCs thus also allow for functions to link each
variable $j$ with a subset of latent variables of $C''$ of size larger than
$1$.

The paper is organized as follows. Section~\ref{sec:def:CC} defines CCs and
assesses their basic properties. Section~\ref{sec:property} derives more
in-depth properties of CCs, including closure under margins, monotonicity with
respect to positive lower orthant dependence, closure under convex combinations
in $C'$ and $C''$, exchangeability, recovery of the component and elementary
copulas, and uniform convergence of $C'$, $C''$, or the linking functions. Also
addressed are tail dependence properties, showing that the tail copula of CCs is
a mixture of the tail copula of $C'$ (if $C'$ is a copula) with weights
determined by the latent variables; hence asymmetric or off-diagonal tail
behavior naturally arises in the CC framework. Section~\ref{sec:connection}
shows that elliptical copulas appear as special cases of CCs, and that CCs are
closed under Gaussianity. We also show that Archimax copulas are CCs. The fact
that elliptical copulas and, as a special case of Archimax copulas, Archimedean
copulas arise from the same construction principle is rather remarkable; see,
for example, \cite{hofertziegel2021} for a rather involved attempt to unify
subsets of those two important parametric copula classes. We further show that
generalized factor copulas and smooth empirical copulas are special cases of
CCs, and, in particular, that CCs can help to construct smooth empirical copulas
with positive tail dependence. Section~\ref{sec:concl} summarizes our findings
with concluding remarks. The appendix contains simulated samples that visualize
the flexibility of CCs, as well as proofs of all presented results.

\section{Construction of compound copulas}\label{sec:def:CC}
\subsection{Definition of compound copulas}
As given in Section~\ref{sec:intro}, composite copulas arise from a base copula $C'$
and a latent copula $C''$ by linking functions $H_j(\cdot,U_j'')$ that, for each
$j=1,\dots,d$, involve exactly one coordinate of $\bm{U}''\sim C''$. As
described, our main goal in this section is to extend this construction in three
natural ways. To this end, we need a more general definition of the concept of a
linking function, given as follows.
\begin{definition}[Linking function]\label{def:linking}
  Let $\bm{U}''=(U_1'',\dots,U_{d''}'')\sim C''$ for a $d''$-dimensional copula $C''$.
  For an index set $I_j\subseteq\{1,\dots,d''\}$ write $\bm{U}_{I_j}''=(U_i'')_{i\in I_j}$,
  $j=1,\dots,d$. A function $H_j:[0,1]^{|I_j|+1}\to[0,1]$ is called a \emph{linking function} for
  $\bm{U}_{I_j}''$ if
  \begin{enumerate}
  \item\label{def:linking:A1} $u_j\mapsto H_j(u_j,\bm{u}_{I_j}'')$ is
  increasing on $[0,1]$ for every $\bm{u}_{I_j}''\in[0,1]^{|I_j|}$; and
  \item\label{def:linking:A2} $\E(H_j(u_j,\bm{U}_{I_j}''))=u_j$ for all $u_j\in[0,1]$.
  \end{enumerate}
\end{definition}
Definition~\ref{def:linking}~\ref{def:linking:A2} is a normalization condition
which also implies that $H_j(0,\bm{U}_{I_j}'')=0$ and $H_j(1,\bm{U}_{I_j}'')=1$
almost surely. Hence, throughout this paper, we assume without loss of generality
that $H_j(0,\bm{u}_{I_j}'')=0$, $H_j(1,\bm{u}_{I_j}'')=1$ for every $\bm{u}_{I_j}''\in[0,1]^{I_j}$.

\begin{lemma}[Pointwise almost sure continuity in the first argument]\label{lem:link:cont}
  Let $H_j:[0,1]^{|I_j|+1}\to[0,1]$ be a linking function for $\bm{U}_{I_j}''$
  as described in Definition~\ref{def:linking}. Then, for every fixed
  $u_j\in(0,1)$, $\lim_{u\to u_j}H_j(u,\bm{U}_{I_j}'')=H_j(u_j,\bm{U}_{I_j}'')$
  almost surely. %
\end{lemma}

Based on index sets $I_1,\dots,I_d$ and corresponding linking functions
$H_1,\dots,H_d$, we can now introduce compound copulas; for notational convenience,
$\bm{H}=(H_1,\dots,H_d)$ denotes the vector of linking functions.
\begin{definition}[Compound copula (CC)]\label{def:CC}
  Let $\bm{U}'\sim C'$ and $\bm{U}''\sim C''$ be independent, where
  $C':[0,1]^d\to[0,1]$ is a grounded distribution function, and $C''$ is a
  $d''$-dimensional copula. For each
  $j=1,\dots,d$, let $I_j\subseteq\{1,\dots,d''\}$ be such that
  $\bigcup_{j=1}^dI_j=\{1,\dots,d''\}$, and let $H_j$ be a linking function for
  the subvector $\bm{U}_{I_j}''=(U_i'')_{i\in I_j}$ of $\bm{U}''$. Assume the
  \emph{mean uniform margin (MUM)} condition $\E\bigl(C'(\bm{1},H_j(u_j,\bm{U}_{I_j}''),\bm{1})\bigr)=u_j$,
  $u_j\in[0,1]$, $j=1,\dots,d$, to hold.
  Then the \emph{compound copula (CC)} is
  \begin{align}
    C^{\text{C}}(\bm{u})\coloneq C''\circ_{\bm{H}}C'(\bm{u})\coloneq\E\bigl(C'(H_1(u_1,\bm{U}''_{I_1}),\dots,H_d(u_d,\bm{U}''_{I_d}))\bigr),\quad \bm{u}\in[0,1]^d. \label{eq:CC}
  \end{align}
\end{definition}

We see that the CC construction randomizes the arguments of $C'$ via the linking
functions according to the mixing distribution $C''$.  If $d''=d$, $C''$ is the
comonotone copula $M(\bm{u})=\min_{1\le j\le d}\{u_j\}$, and $I_j=\{j\}$,
$j=1,\dots,d$, then each linking function $H_j$ is affected by almost surely the
same $U\sim \U(0,1)$. As such, this case is equivalent to considering (the
degenerate case) $d''=1$, $C''=\id$, and $I_j=\{1\}$, $j=1,\dots,d$. %
If $C'$ is a copula and thus has $\U(0,1)$ margins (mainly what we consider in what follows),
then $\E(C'(1,\dots,1,H_j(u_j,\bm{U}_{I_j}''),1,\dots,1))$
$=\E(H_j(u_j,\bm{U}_{I_j}''))=u_j$, $u_j\in[0,1]$, and so the MUM condition is
satisfied. This condition is therefore only relevant if $C'$ is not a copula,
such cases will appear in Section~\ref{sec:smooth:emp}.
If $C'$ is a copula, $d''=d$, and $I_j=\{j\}$, $j=1,\dots,d$, then~\eqref{eq:CC}
reduces to the composite copula as provided in Section~\ref{sec:intro}, so CCs
generalize composite copulas. As we will see especially in
Section~\ref{sec:connection}, CCs generalize major and widely used copula
classes and families.

\begin{remark}[Compatibility condition]\label{rem:compatibility}
  \cite[Theorem~2.2]{xiefangyangbu2022} only considered the case where $d=d''$, $C'$ is a copula,
  and $\{I_j\}=\{j\}$, $j=1,\dots,d$. In this setup, they assumed that, for every $j=1,\dots,d$,
  the conditional distribution function of the copula
  $C^{H_j}(u_j,u_j'')=\int_0^{u_j''}H_j(u_j,\tilde{u}_j'')\,\rd \tilde{u}_j''$
  is continuous in $u_j''\in[0,1]$, where the conditioning is meant to be on the second argument;
  differentiating $u_j''\mapsto C^{H_j}(u_j,u_j'')$ with respect to $u_j''$ gives $H_j(u_j,u_j'')$, and the
  assumed continuity in $u_j''\in[0,1]$ ensures that $u_j''\mapsto H_j(u_j,u_j'')$ is a well defined
  conditional distribution function. Based on this assumption, they showed that
  any function satisfying the two conditions of
  Definition~\ref{def:linking} can be represented as the conditional distribution function
  of a bivariate copula. In examples and constructions, we frequently specify a linking function
  $H_j$ with corresponding index set $I_j\subseteq\{1,\dots,d''\}$ of component $j\in\{1,\dots,d\}$ as
  \begin{align}
    H_j(u_j,\bm{u}_{I_j}'')=C^{H_j}_{j|I_j}(u_j\,|\,\bm{u}_{I_j}'')\coloneq\P(U_j\le u_j\,|\,\bm{U}_{I_j}''=\bm{u}_{I_j}''),
    \quad u_j\in[0,1],\label{eq:H:as:cond:df}
  \end{align}
  where $(U_j,\bm{U}_{I_j}'')\sim C^{H_j}$ for a $(|I_j|+1)$-dimensional copula
  $C^{H_j}$, so that
  $C^{H_j}(u_j,\bm{u}_{I_j}'')=\int_{\bm{0}}^{\bm{u}_j''}H_j(u_j,\tilde{\bm{u}}_{I_j}'')\,\rd
  C_{I_j}''(\tilde{\bm{u}}_{I_j}'')$, %
  where $C_{I_j}''$ is the $I_j$-margin of $C''$ (obtained as the limit of $C''$
  for all components in $\{1,\dots,d''\}\backslash I_j$ going to $1$).  We refer
  to the copulas $C^{H_j}$ as \emph{linking copulas} in what follows.
  For $H_j$ of form~\eqref{eq:H:as:cond:df}, Definition~\ref{def:linking}~\ref{def:linking:A2}
  requires $\E(H_j(u_j,\bm{U}_{I_j}''))
  =\int_{[0,1]^{|I_j|}}H_j(u_j,\bm{u}_{I_j}'')\,\rd C''(\bm{u}_{I_j}'')=u_j$, whereas
  \eqref{eq:H:as:cond:df} requires $\E(H_j(u_j,\bm{U}_{I_j}''))=\int_{[0,1]^{|I_j|}}H_j(u_j,\bm{u}_{I_j}'')$ $\rd C^{H_j}(\bm{u}_{I_j}'')=u_j$.
  Hence, to satisfy Definition~\ref{def:linking}~\ref{def:linking:A2}, the $I_j$-margin
  of $C^{H_j}$ must equal that of $C''$, that is
  \begin{align*}
    C^{H_j}(1,\bm{u}_{I_j}'') = C_{I_j}''(\bm{u}_{I_j}''),\quad\bm{u}_{I_j}''\in[0,1]^{|I_j|}.
  \end{align*}
  We refer to this requirement as the \emph{compatibility condition} between
  $C''$ and $C^{H_j}$. However, this compatibility is sufficient but not
  necessary. To see this, the identity linking function $H_j(u_j,\bm{u}_{I_j}'')=u_j$,
  $u_j\in[0,1]$, $\bm{u}_{I_j}''\in[0,1]^{|I_j|}$ is compatible with any copula
  $C''$. Moreover, when $|I_j|=1$, the marginal copula $C_{I_j}''$ is the $\U(0,1)$ distribution
  function, so the compatibility condition is automatically satisfied for any bivariate copula $C^{H_j}$.
\end{remark}

Our first main result shows that~\eqref{eq:CC} is indeed a copula, provides a stochastic
representation for $C$, and derives the density in case it exists.
\begin{theorem}[Volume, copula, stochastic representation, density]\label{thm:CC:sto}
  Consider the setup of Definition~\ref{def:CC} and let $C^{\text{C}}$ be as in~\eqref{eq:CC}.
  Then the following properties hold.
  \begin{enumerate}
  \item\label{thm:CC:sto:vol} For $\bm{0}\le\bm{a}\le\bm{b}\le\bm{1}$, the $C^{\text{C}}$-volume of $(\bm{a},\bm{b}]$ is
    \begin{align*}
      \Delta_{(\bm{a},\bm{b}]}C^{\text{C}}=\E_{\bm{U}''}(\Delta_{\prod_{j=1}^d(H_j(a_j,\bm{U}_{I_j}''),H_j(b_j,\bm{U}_{I_j}'')]}C').
    \end{align*}
  \item\label{thm:CC:sto:cop} $C^{\text{C}}$ is a copula.
  \item\label{thm:CC:sto:sr} Let $\bm{U}'\sim C'$ and $\bm{U}''\sim C''$ be independent,
    and let $H_j^{-1}$ denote the generalized inverse of $u_j\mapsto H_j(u_j, \bm{u}_{I_j}'')$, $j=1,\dots,d$.
    Then
    \begin{align}
      \bm{U}=(H_1^{-1}(U_1',\,\bm{U}_{I_1}''),\dots,H_d^{-1}(U_d',\,\bm{U}_{I_d}''))\sim C^{\text{C}}.\label{eq:CC:sr}
    \end{align}
  \item Suppose $C'$ is absolutely continuous with density $c'$ and that, for each
    $j=1,\dots,d$, $u_j\mapsto H_j(u_j,\bm{U}_{I_j}'')$ is absolutely continuous
    almost surely. %
    Then $C^{\text{C}}$ has a density $c^{\text{C}}$, given, in terms of $c'(\bm{H}(\bm{u},\bm{u}''))=c'(H_1(u_1,\bm{u}_{I_1}''),\dots,H_d(u_d,\bm{u}_{I_d}''))$, by
    \begin{align*}
      c^{\text{C}}(\bm{u})=\E\biggl(c'(\bm{H}(\bm{u},\bm{U}'')) \prod_{j=1}^d\D_1 H_j(u_j,\bm{U}_{I_j}'')\biggr),\quad \bm{u}\in(0,1)^d.
    \end{align*}
  \end{enumerate}
\end{theorem}

If $\bm{U}\sim C$ for a copula $C$ and $J\subseteq\{1,\dots,d\}$, the
\emph{reflected copula} $\check{C}_J$ is the copula of
$\check{\bm{U}}_J=\bigl(U_1^{1-\I_J(1)}(1-U_1)^{\I_J(1)},\dots,U_d^{1-\I_J(d)}(1-U_d)^{\I_J(d)}\bigr)$,
that is all components with indices in $J$ are reflected. The following result
addresses the reflected copula $\check{C}_J^{\text{C}}$ of $C^{\text{C}}$.  To
this end, for a linking function $H_j$, the \emph{reflected linking function}
$\check{H}_j$ is
\begin{align*}
  \check{H}_j(u_j,\bm{u}_{I_j}'')=1-H_j(1-u_j,\bm{u}_{I_j}''),\quad u_j\in[0,1], \quad \bm{u}_{I_j}''\in[0,1]^{|I_j|}.
\end{align*}

\begin{proposition}[Reflected CCs]\label{prop:CC:reflect}
  Consider the setup of Definition~\ref{def:CC} and assume that $C'$ has
  continuous margins.  For a reflection set $J\subseteq\{1,\dots,d\}$, let
    \begin{align*}
        H_{J,j}(u_j,\bm{u}_{I_j}'')=\begin{cases}
          H_j(u_j,\bm{u}_{I_j}''), & j\notin J,\\
          \check{H}_j(u_j,\bm{u}_{I_j}''), & j\in J,
        \end{cases}
      \quad u_j\in[0,1],\ \bm{u}_{I_j}''\in[0,1]^{|I_j|},\ j\in\{1,\dots,d\}.
    \end{align*}
    Let $\check{C}_J'$ be the $J$-reflection of $C'$. Then the following
    properties hold.
    \begin{enumerate}
        \item\label{item:CC:reflect:is:link}
        $\bm{H}_{J}=(H_{J,1},\dots,H_{J,d})$ is a vector of linking functions for $C''$.
        \item\label{item:CC:reflect:cop}
          The $J$-reflection $\check{C}^{\text{C}}_J$ of the CC $C^{\text{C}}$ is
          $\check{C}^{\text{C}}_J=C''\circ_{\bm{H}_J}\check{C}'_J$. In particular, if $J=\{1,\dots,d\}$,
          then $\check{C}^{\text{C}}_J=\widehat{C^{\text{C}}}$, the survival copula of the CC $C^{\text{C}}$.
      \item If $\check{\bm{U}}'_J=(\check{U}'_{J,1},\dots,\check{U}'_{J,d})\sim \check{C}_J'$ and $\bm{U}''\sim C''$ are independent, then
        \begin{align*}
            \check{\bm{U}}_J=(H_{J,1}^{-1}(\check{U}_{J,1}',\bm{U}_{I_1}''),
            \dots,
            H_{J,d}^{-1}(\check{U}_{J,d}',\bm{U}_{I_d}''))\sim\check{C}^{\text{C}}_J.
        \end{align*}
    \end{enumerate}
\end{proposition}

Appendix~\ref{subsec:sim} contains simulated samples of CCs under four different
scenarios, which highlights the flexibility of CCs and meaning of its inputs.
To this end, and throughout this work, for a label
$\text{L}\in\{\text{Ga},\text{Cl},\text{G},\text{F}\}$, we write
$C^{\text{L}}_{d,\tau}$ for the $d$-dimensional exchangeable (that is, symmetric
in its arguments) copula of family $\text{L}$ with pairwise Kendall's tau equal
to $\tau$. Non-exchangeable Gaussian copulas are written as
$C^{\text{Ga}}_{d,(\tau_{12},\tau_{13},\dots)}$, where the index vector lists
each pairs' Kendall's tau. The $d$-dimensional independence and comonotone
copulas are $\Pi(\bm{u})=\prod_{j=1}^d u_j$.

\section{Properties of compound copulas}\label{sec:property}
\subsection{Fundamental properties of compound copulas}
The following proposition establishes that CCs enjoy several fundamental
properties that are mathematically tractable; more specific properties are discussed
later.
\begin{proposition}[Fundamental properties of CCs]\label{prop:CC:property}
    CCs as defined in Definition~\ref{def:CC} satisfy the following properties.
    \begin{enumerate}
    \item \emph{Closure under margins.} For $J\subseteq\{1,\dots,d\}$ and $\bm{u}\in[0,1]^d$, define
    $\bm{u}_{J}=(u_j)_{j\in J}$ and let
    \begin{align*}
      \bm{u}_{J^c\leftarrow\bm{1}}=\begin{cases}
        u_j,   &j\in J,\\
        1,& j\notin J.
    \end{cases}
    \end{align*}
    Let $\bm{H}_{J}=(H_j)_{j\in J}$ and define $C'_{J}(\bm{u}_{J})=C'(\bm{u}_{J^c\leftarrow\bm{1}})$. Then $C''\circ_{\bm{H}}C'(\bm{u}_{J^c\leftarrow\bm{1}})=C''\circ_{\bm{H}_{J}}C'_{J}(\bm{u}_{J})$.
  \item \emph{Comparison of lower orthant dependence.} If $C_1',C_2'$ are
    grounded distribution functions on $[0,1]^d$ such that $C_1'\preceq C_2'$
    (that is $C_1'$ is less positively lower orthant dependent (PLOD) than
    $C_2'$, so $C'_1(\bm{u})\le C_2'(\bm{u})$, $\bm{u}\in[0,1]^d$), then
    $C''\circ_{\bm{H}} C'_1\preceq C''\circ_{\bm{H}} C'_2$ for all copulas $C''$
    and vector of linking functions $\bm{H}$.
    \item \emph{Closure under convex combinations.} For $\lambda\in[0,1]$,
      grounded distribution functions $C_1'$, $C'_2$ on $[0,1]^d$,
      and $d''$-dimensional copulas $C''_1$, $C''_2$, let
      $\bm{H}$ be a vector of linking functions for both $C''_1$ and $C''_2$
      (which holds, for example, if their $I_j$-margins satisfy $C''_{1,I_j}=C''_{2,I_j}$ for every
      $j$). Assume that the MUM condition holds for both $C_1'$ and
      $C_2'$ under both $C''_1$ and $C''_2$. Then
      \begin{enumerate}[label=(\roman*), labelwidth=\widthof{(iii)}]
      \item $(\lambda C''_1+(1-\lambda)C''_2)\circ_{\bm H}C_1'
        =\lambda(C''_1\circ_{\bm H}C_1')+(1-\lambda)(C''_2\circ_{\bm H}C_1')$; and
      \item $C_1''\circ_{\bm{H}}(\lambda C'_1+(1-\lambda)C_2')
        =\lambda(C_1''\circ_{\bm{H}}C'_1)+ (1-\lambda)(C_1''\circ_{\bm{H}}C'_2)$.
      \end{enumerate}
    \item\label{item:CC:exchangeable}
      \emph{Exchangeability.} Let $C'$ and $C''$ be exchangeable, and $H_1=\dots=H_d=H$.
      If, for every permutation $\pi$ of $\{1,\dots, d\}$, there exists a permutation $\pi''$ of
      $\{1,\dots,d''\}$ such that $I_{j} = \pi''(I_{\pi(j)})$ for all $j=1,\dots,d$,
      then $C^{\text{C}}$ is exchangeable.
    \item\label{item:recov:compo} \emph{Recovery of $C'$, $C''$, $\check{C}''_J$.}
      \begin{enumerate}[label=(\roman*), labelwidth=\widthof{(iii)}]
      \item\label{item:recov:C'} If $H_j(u_j,\bm{u}_{I_j}'')=u_j$, $u_j\in[0,1]$, $j=1,\dots,d$,
      then $C''\circ_{\bm{H}}C'=C'$.
      \item If $d''=d$, $I_j=\{j\}$, $H_j(u_j,u_j'')=\I_{\{u_j''\le u_j\}}$, $j=1,\dots,d$, then
        $C''\circ_{\bm{H}}C'=C''$.
      \item\label{item:recov:C:check} If $d''=d$, $J\subseteq\{1,\dots,d\}$, %
        $I_j=\{j\}$, and
        \begin{align*}
          H_j(u_j,u_j'')=\begin{cases}
            \I_{\{u_j''>1-u_j\}},& j\in J,\\
            \I_{\{u_j''\le u_j\}},& j\notin J,
          \end{cases}
        \end{align*}
        $u_j,u_j''\in[0,1]$, $j=1,\dots,d$, then $C''\circ_{\bm{H}_J}C'=\check{C}''_J$.
      \end{enumerate}
    \item\label{item:CC:elem} \emph{Recovery of elementary copulas.}
      \begin{enumerate}[label=(\roman*), labelwidth=\widthof{(iii)}]
      \item If $I_1,\dots, I_d$ are pairwise disjoint, then $\Pi\circ_{\bm{H}}\Pi=\Pi$
        for any $\bm{H}$.
      \item\label{item:como:cop} If $I_1=\dots=I_d=\{1,\dots,d''\}$ and $H_1=\dots=H_d=H$, then
          $C''\circ_{\bm{H}}M=M$ for any copula $C''$. And if $d''=d$, $I_j=\{j\}$, $j=1,\dots,d$, and
          $H_j(u_j,u_j'')=\I_{\{u_j''\le u_j\}}$, $u_j,u_j''\in[0,1]$, then
          $M\circ_{\bm{H}}C'=M$ for any $C'$.
      \item If $d=d''=2$, $\{I_j\}=\{j\}$, $H_1=H_2=H$, and $H(u_j,u_j'')=1-H(1-u_j,1-u_j'')$, $j=1,2$, then
        $W\circ_{\bm{H}}W=W$.
      \end{enumerate}
    \item\label{item:CC:converge} \emph{Continuity in the component copulas and linking functions.}
      \begin{enumerate}[label=(\roman*), labelwidth=\widthof{(iii)}]
      \item If the sequence of distribution functions $(C_n')_{n=1}^\infty$ converges to $C'$ uniformly,
        then the sequence of CCs $(C''\circ_{\bm{H}}C_n')_{n=1}^\infty$ converges to $C''\circ_{\bm{H}}C'$
        uniformly.
      \item Suppose $C'$ is a copula, and, for each $j=1,\dots,d$,
        the linking function $H_j$ is compatible (in the sense of
        Remark~\ref{rem:compatibility}) with the $I_j$-margin of $C''$
        and with the $I_j$-margin of $C_n''$, $n\in\IN$. Assume
        further that, for each $j\in\{1,\dots,d\}$, the map
        $\bm{u}_{I_j}''\mapsto H_j(u,\bm{u}_{I_j}'')$ is continuous on $[0,1]^{|I_j|}$
        for every $u\in[0,1]$. If the sequence of copulas $(C_n'')_{n=1}^\infty$
        converges to $C''$ uniformly, then the sequence of CCs
        $(C_n''\circ_{\bm{H}}C')_{n=1}^\infty$ converges to
        $C''\circ_{\bm{H}}C'$ uniformly.
      \item\label{item:CC:converge:link} %
        Suppose $C'$ is a copula. For $n\in\IN$, $j=1,\dots,d$, let $H_{n,j}$ be a linking
        function and $\bm{H}_n=(H_{n,1},\dots,H_{n,d})$. Define $D_{n,j}(x):[0,1]\to[0,1]$ as
        $D_{n,j}(u_j)=\E\bigl(|H_{n,j} (u_j,\bm{U}_{I_j}'')-H_j(u_j,\bm{U}_{I_j}'')|\bigr)$.
        If, for $j=1,\dots,d$, the sequence of functions $(D_{n,j})_{n=1}^\infty$
        converges uniformly to $0$ (that is $\lim_{n\to\infty} \sup_{u_j\in[0,1]} D_{n,j}(u_j)=0$, $j=1,\dots,d$),
        then the sequence of CCs $(C''\circ_{\bm{H}_n}C')_{n=1}^\infty$
        converges to $C''\circ_{\bm{H}}C'$ uniformly (that is $\lim_{n\to\infty} \sup_{\bm{u}\in[0,1]^d}|(C''\circ_{\bm{H}_n}C')(\bm{u})-(C''\circ_{\bm{H}}C')(\bm{u})|=0$).
      \end{enumerate}
    \end{enumerate}
\end{proposition}

Proposition~\ref{prop:CC:property}~\ref{item:CC:exchangeable} gives a sufficient
condition for exchangeability when $C'$, $C''$ are themselves exchangeable and
all linking functions are identical. Thus the equal configuration
$I_1=\dots=I_d$ of
Example~\ref{eg:CC:sample}~\ref{item:CC:case4}~\ref{item:CC:case4:equal}
satisfies the condition with $\pi''=\text{id}$. The moving window configuration
$\{1,\dots,7\},\{4,\dots,10\},\{7,\dots,10,1,2,3\}$ of
Example~\ref{eg:CC:sample}~\ref{item:CC:case4}~\ref{item:CC:case4:sw} has a
cyclic symmetry and thus satisfies the condition as well. For example, for
$\pi=[3\ 1\ 2]$, one can verify that the permutation
$\pi''=[8\ 9\ 10 \ 1\ 2\ 3\ 7\ 4\ 5\ 6]$ satisfies $I_{\pi(j)}=\pi''(I_j)$.
For instance, taking $j=1$, we have $\pi(1)=3$, so $I_{\pi(1)}=I_3=$
$\{1,2,3,7,8,9,10\}$, whereas $\pi''(I_1)=$ $\pi''(\{1,\dots,7\})=$
$\{8,9,10,1,2,3,7\}=$ $\{1,2,3,7,8,9,10\}$. Thus $I_{\pi(1)}=\pi''(I_1)$,
verifying the condition for $j=1$.
By contrast, the monotone configuration $\{1\},\{1,\dots,5\},\{1,\dots,10\}$
violates the condition already for $\pi=[2\ 1\ 3]$ since we must have
$\pi''(I_1)=I_2$ but $|I_1|=1\neq5=|I_2|$. This can be confirmed visually in the
bottom-left panel of Figure~\ref{fig:CC:asymmetry:index}. A further failure case is
$I_1=\{1,2\}$, $I_2=\{2,3\}$, $I_3=\{1,4\}$, in which the index sets have equal size but
for $\pi=[2\ 1\ 3]$ we have $|\pi''(I_1)\cap\pi''(I_3)|$
$=|I_2\cap I_3|=0$, yet $|\pi''(I_1)\cap\pi''(I_3)|$ $=|\pi''(I_1\cap I_3)|$
$=|I_1\cap I_3|=1$, a contradiction. We see that symmetry of $C'$,
$C''$ and the index-set pattern jointly influences whether the resulting CC is exchangeable,
with Proposition~\ref{prop:CC:property}~\ref{item:CC:exchangeable} providing a
sufficient condition.

Proposition~\ref{prop:CC:property}~\ref{item:CC:elem}~\ref{item:como:cop} shows
that the comonotone copula $M$ can be obtained as a CC without requiring
$C''=M$. %
This highlights how CCs can generate extremal dependence under arbitrary latent
structures.

\subsection{Tail dependence properties}
The samples presented in Section~\ref{subsec:sim} hint at
the fact that CCs can exhibit lower or upper tail dependence, regardless of
whether they are exchangeable (top-right panel of
Figure~\ref{fig:CC:asymmetry:index}) or not (top-right panel of
Figure~\ref{fig:CC:diff:linkings}). We now investigate these and other notions
of tail dependence for CCs.

If it exists, the classical lower (upper) tail dependence coefficient of a
copula $C$ is $\lambda_{\text{l}}^C=\lim_{u\to0+}\frac{C(u,u)}{u}$
($\lambda_{\text{u}}^C=\lim_{u\to1-}\frac{1-2u+C(u,u)}{1-u}$); see
\textcite{sibuya1960}. However, since CCs allow for asymmetry, the direction of
maximal concentration of probability in one of the two main joint tails may not
be attained along the diagonal of $C$ (see also the bottom-left panel of
Figure~\ref{fig:CC:outer:copula}, for example). To capture such off-diagonal
directions of maximal concentration of probability mass, the maximal tail
concordance measure introduced by \cite{koike2023measuring} and extended by
\cite{koike2026measuring} can be used. In terms of the \emph{(lower) tail
  copula} $\Lambda_{\text{l}}^C(\bm{x})=\lim_{t\to0+}C(t\bm{x})/t$,
$\bm{x}\in [0,\infty)^d$, of a $d$-dimensional copula $C$, the \emph{(lower)
  maximal tail concordance measure (MTCM)} of $C$ is
\begin{align}
    \lambda_{\text{l}}^{\ast,\,C}=\sup_{\bm{b}\in\mathcal{B}}\Lambda_{\text{l}}^C(\bm{b}),
    \quad
    \mathcal{B}=\biggl\{\bm{b}\in(0,\infty)^d:\prod_{j=1}^db_j=1\biggr\}; \label{eq:def:mtcm}
\end{align}
the \emph{upper tail copula} $\Lambda^C_{\text{u}}$ and \emph{upper maximal tail
 concordance measure} $\lambda_{\text{u}}^{\ast,\,C}$ can be defined similarly
using the survival copula $\hat{C}$ of $C$.

For calculating~\eqref{eq:def:mtcm} for a CC $C^{\text{C}}$ as in
Definition~\ref{def:CC}, one would like to exchange the limit as $t\to0+$ with the
expectation over $\bm{U}''$ to obtain a tractable limit. To this end, we first
impose a tail scaling condition on the linking functions $H_1,\dots,H_d$ near
the boundaries of their supports.
\begin{definition}[Tail scaling of linking functions]
  Consider the setup of Definition~\ref{def:CC} and suppose that $C'$ is a copula.
  Fix $j\in\{1,\dots,d\}$. We call the linking function $H_j$ \emph{(lower) tail scaling}
  with \emph{(lower) tail scaling function}
  $h_{\text{l},j}$ if $h_{\text{l},j}:
  [0,1]^{|I_j|}\to[0,\infty)$ is measurable, satisfies
  \begin{align*}
    \frac{H_j(u_j,\bm{U}_{I_j}'')}{u_j}\tmb{}{\to}{$u_j\to0+$} h_{\text{l},j}(\bm{U}_{I_j}'')\quad\text{a.s.},
  \end{align*}
  and $\E(h_{\text{l},j}(\bm{U}_{I_j}''))=1$.
  Similarly, we call $H_j$ \emph{(upper) tail scaling} with \emph{(upper) tail scaling function}
  $h_{\text{u},j}$ if $h_{\text{u},j}: [0,1]^{|I_j|}\to[0,\infty)$ is measurable, satisfies
  \begin{align*}
    \frac{\check{H}_j(u_j,\bm{U}_{I_j}'')}{u_j}\tmb{}{\to}{$u_j\to0+$} h_{\text{u},j}(\bm{U}_{I_j}'')\quad\text{a.s.},
  \end{align*}
  and $\E(h_{\text{u},j}(\bm{U}_{I_j}''))=1$.
\end{definition}

\begin{remark}[Understanding tail scaling]\label{rem:tail:scaling}
  \begin{enumerate}
  \item\label{rem:tail:scaling:L1} Tail scaling is in fact an $L^1$-type
    condition. To see this, consider lower tail scaling, let $H_j$ be a linking
    function and note that, by
    Definition~\ref{def:linking}~\ref{def:linking:A2},
    $\E(H_j(u_j,\bm{U}_{I_j}'')/u_j)=\E(H_j(u_j,
    \bm{U}_{I_j}''))/u_j=u_j/u_j=1$, $u_j\in(0,1]$.  By definition of tail
    scalingness, $\E(h_{\text{l},j}(\bm{U}_{I_j}''))$ $=1$. Since
    $H_j(u_j,\bm{u}_{I_j}'')/u_j$ is nonnegative and converges pointwise to
    $ h_{\text{l},j}(\bm{u}_{I_j}'')$ as $u_j\to0+$, Scheff\'e's lemma (see
    \cite{scheffe1947})
  then implies that $H_j(u_j,\bm{U}_{I_j}'')/u_j\to h_{\text{l},j}(\bm{U}_{I_j}'')$ in $L^1$ as $u_j\to0+$.
  In particular, the family $\{H_j(u_j,\bm{U}_{I_j}'')/u_j,\ u_j\in(0,1]\}$ is
  uniformly integrable.
\item Tail scaling is satisfied, for example, if $C^{H_j}$ has a bounded density
  that converges almost everywhere at the boundary. The
  Farlie--Gumbel--Morgenstern (FGM) copula family and the Archimedean Frank
  family are such examples. On the other hand, tail scaling fails whenever
  $C^{H_j}$ has a bivariate margin that includes the first coordinate and that
  exhibits positive tail dependence. To see why, fix $k\in I_j$ and consider the
  bivariate $(U_j,U_k'')$-margin $C_{j,k}^{H_j}$ of $C^{H_j}$, where the first
  coordinate of $C^{H_j}$ is $U_j$.
  Since $U_k''\sim\U(0,1)$, by conditioning on $\bm{U}_{I_j}''$ and
  using~\eqref{eq:H:as:cond:df}, we can
  verify %
  that $C_{j,k}^{H_j}(u,u)=\E(H_j(u,\bm{U}_{I_j}'')\I_{\{U_k''\le u\}})$.  If $H_j$ is
  lower tail scaling with lower tail scaling function $h_{\text{l},j}$, the
  family $\{H_j(u_j,\bm{U}_{I_j}'')/u_j:u_j\in(0,1]\}$ is uniformly
  integrable. Moreover, since $\I_{\{U_k''\le u\}}\to0$ almost surely as
  $u\to0+$, we have
  $\frac{H_j(u,\bm{U}_{I_j}'')}{u} \I_{\{U_k''\le u\}}\to h_{\text{l},j}(\bm{U}_{I_j}'')\cdot 0=0$ almost surely as $u\to0+$. Hence, Vitali's
  convergence theorem, see \cite[Theorem~4.5.4]{bogachev2007measure}, implies
  that
  \begin{align*}
      \lambda_{\text{l}}^{C_{j,k}^{H_j}}=\lim_{u\to0+}\frac{C_{j,k}^{H_j}(u,u)}{u}
      =\lim_{u\to 0+}\E\biggl(\frac{H_j(u,\bm{U}_{I_j}'')}{u}\I_{\{U_k''\le u\}}\biggr)=0,
  \end{align*}
  contradicting positive lower tail dependence. Thus lower tail scaling forces every
  bivariate margin $(U_j,U_k'')$, $k\in I_j$ of $C^{H_j}$
  to have zero lower tail dependence, which aligns with the FGM and Frank families.
  \end{enumerate}
\end{remark}

We are now in the position to describe the tail copulas of a CC $C^{\text{C}}$.
\begin{proposition}[Tail copulas of CCs]\label{prop:CC:tail:dep}
  Let $C^{\text{C}}$ be a $d$-dimensional CC as in Definition~\ref{def:CC}.
  If $C'$ has lower tail copula $\Lambda^{C'}_{\text{l}}$ and $H_j$ is lower tail scaling with tail scaling function
  $h_{\text{l},j}$, $j=1,\dots,d$, then $C^{\text{C}}$ has lower tail copula
    \begin{align}
        \Lambda^{C^{\text{C}}}_{\text{l}}(\bm{x})=\E\bigl(\Lambda^{C'}_{\text{l}}(x_1h_{\text{l},1}(\bm{U}_{I_1}''),\dots,x_dh_{\text{l},d}(\bm{U}_{I_d}''))\bigr), \quad \bm{x}\in(0,\infty)^d. \label{eq:simp:tail:cop}
    \end{align}
    Similarly, if $C'$ has upper tail copula $\Lambda^{C'}_{\text{u}}$ and $H_j$ is upper
    tail scaling with tail scaling function
    $h_{\text{u},j}$, $j=1,\dots,d$, then $C^{\text{C}}$ has upper tail copula
    \begin{align*}
        \Lambda^{C^{\text{C}}}_{\text{u}}(\bm{x})=\E\bigl(\Lambda^{C'}_{\text{u}}(x_1h_{\text{u},1}(\bm{U}_{I_1}''),\dots,x_dh_{\text{u},d}(\bm{U}_{I_d}''))\bigr), \quad \bm{x}\in(0,\infty)^d.
    \end{align*}
\end{proposition}

Formula \eqref{eq:simp:tail:cop} shows that the tail copula
$\Lambda^{C^{\text{C}}}_{\text{l}}$ of $C^{\text{C}}$ is determined by three
ingredients. First, the copula $C'$ contributes its tail copula. Second, the
copula $C''$ and the index sets $I_1,\dots,I_d$ control the distributions of the
subvectors $\bm{U}_{I_1}'',\dots,\bm{U}_{I_d}''$, which, in turn, control how
$\Lambda^{C'}_{\text{l}}$ is evaluated. And third, the scaling functions
$h_{\text{l},1},\dots,h_{\text{l},d}$ describe how the linking functions
$H_1,\dots,H_d$ behave near zero. To find the corresponding MTCMs, one can
perform a search over all directions determined by $\bm{b}\in\mathcal{B}$, the
resulting strongest dependence in the respective tail is then the MTCM, provided
that the maximizer $\bm{b}^\ast$ exists.  For asymmetric copulas, this direction
typically deviates from the diagonal, thereby revealing non-exchangeable
features that the classical tail dependence coefficient cannot capture.

\subsection{Tail dependence under tail scaling and beyond}
The observations we just made highlight the importance of the question for which
linking copulas $C^{H_j}$ the tail scaling condition holds. If $C^{H_j}$ is a bivariate Archimedean
copula generated by a strict and differentiable %
generator, this question can be answered; see the following proposition. To this end,
a bivariate \emph{Archimedean copula} $C^{\psi}$ with a strict \emph{generator} $\psi$ is
of the form $C^{\psi}(u,u'')=\psi(\psi^{-1}(u)+\psi^{-1}(u''))$
for a continuous, strictly decreasing and convex $\psi:[0,\infty)\to[0,1]$ with
$\psi(0)=1$ and $\lim_{t\to\infty} \psi(t)=0$; see, for example, \cite{mcneilneslehova2009}.
\begin{proposition}[Tail scaling for Archimedean $C^{H_j}$]\label{prop:arch:tail:scaling}
  Assume that $C^{\psi}$ is a bivariate Archimedean copula with differentiable strict generator
  $\psi$. Let %
  $H_j^{\psi}(u_j,u_j'')=C^{\psi}_{1|2}(u_j\,|\,u_j'')=$
  $\frac{\partial}{\partial u_j''}C^{\psi}(u_j,u_j'')$
  $=\frac{\psi'(\psi^{-1}(u_j)+\psi^{-1}(u_j''))}{\psi'(\psi^{-1}(u_j''))}$,
  $u_j,u_j''\in(0,1)$, which is a proper linking function by Remark~\ref{rem:compatibility}.
  Let $\beta_{\text{l}}\coloneq \lim_{t\to\infty}\frac{-\psi'(t)}{\psi(t)}\in[0,\infty]$ and write
  $\psi\in\ET_{\text{l},\beta_{\text{l}}}$. Let also
  $\beta_{\text{u}}\coloneq \lim_{t\to0+} \frac{-\psi'(t)}{\psi(t)}\in(0,\infty]$
  and write $\psi\in\ET_{\text{u},\beta_{\text{u}}}$.
  \begin{enumerate}
   \item\label{item:arch:lower:tail:sup:exp:tail}
     \emph{Lower tail, zero or super-exponential-tail generators.}
     If $\beta_{\text{l}}\in\{0,\infty\}$, then $H_j^{\psi}$ fails the lower tail scaling condition and
     \begin{align*}
       h^{\psi}_{\text{l},j}(u_j'')
       =\lim_{u_j\to0+}\frac{H_j^{\psi}(u_j,u_j'')}{u_j}=0,\quad u_j''\in(0,1).
     \end{align*}
  \item \emph{Lower tail, exponential-tail generators.}  If $\beta_\text{l}\in(0,\infty)$,
   then $H_j^{\psi}$ is lower tail scaling with lower tail scaling function
    \begin{align*}
      h^{\psi}_{\text{l},j}(u_j'')
      =\lim_{u_j\to0+}\frac{H_j^{\psi}(u_j,u_j'')}{u_j}
      =\frac{\beta_{\text{l}}
      e^{-\beta_{\text{l}}\psi^{-1}(u_j'')}}{-\psi'(\psi^{-1}(u_j''))},
      \quad u_j''\in(0,1).
    \end{align*}
  \item \emph{Upper tail, super-exponential-tail generators.} Assume further that $\psi'$ is
    differentiable. If $\beta_{\text{u}}=\infty$, then $H_j^\psi$ fails the upper tail scaling
    condition and
   \begin{align*}
       h^{\psi}_{\text{u},j}(u_j'')
       =\lim_{u_j\to0+}\frac{\check{H}_j^{\psi}(u_j,u_j'')}{u_j}=0,\quad u_j''\in(0,1).
   \end{align*}
  \item \emph{Upper tail, exponential-tail generators.} Assume further that $\psi'$ is
    differentiable and absolutely continuous. If $\beta_{\text{u}}\in(0,\infty)$,
    then $H_j^\psi$ is upper tail scaling with upper tail scaling function
    \begin{align*}
      h^{\psi}_{\text{u},j}(u_j'')
      =\lim_{u_j\to0+}\frac{\check{H}_j^{\psi}(u_j,u_j'')}{u_j}
      =\frac{\psi''(\psi^{-1}(u_j''))}{\beta_{\text{u}}
      \bigl(-\psi'(\psi^{-1}(u_j''))\bigr)},\quad u_j''\in(0,1).
    \end{align*}
  \end{enumerate}
\end{proposition}

Proposition~\ref{prop:arch:tail:scaling} implies that an Archimedean linking
copula $C^{H_j}=C^{\psi}$ with differentiable strict generator $\psi$ satisfies the
lower tail scaling condition if $\psi$ has a non-zero exponential
tail, that is $\lim_{t\to\infty}\frac{-\psi'(t)}{\psi(t)} =
\beta_{\text{l}}\in(0,\infty)$ and similarly satisfies the upper tail scaling condition if
$\lim_{t\to0+}\frac{-\psi'(t)}{\psi(t)} =
\beta_{\text{u}}\in(0,\infty)$. For generators $\psi\in\ET_{\text{l},0}\cup\ET_{\text{l},\infty}$,
or $\psi\in\ET_{\text{u},\infty}$, tail quantities of the CC may
be computed directly by definition; see Example~\ref{ex:tail:compute} later.

Note that for the upper tail, the zero-exponential-tail case $\ET_{\text{u},0}$
is not included in Proposition~\ref{prop:arch:tail:scaling} since it cannot occur for a strict
generator. Indeed, if $\lim_{t\to0+}\frac{-\psi'(t)}{\psi(t)}=0$, then $\psi(0)=1$
implies that $\lim_{t\to 0+}-\psi'(t)=0$, but $-\psi'$ is nonnegative and decreasing on $(0,\infty)$,
so we must have $-\psi'\equiv0$, which contradicts the fact that Archimedean generators cannot be constant. %

Table~\ref{tab:gen} provides an overview of the behavior in the sense of Proposition~\ref{prop:arch:tail:scaling}
for various Archimedean families; family BB6 and BB7 are from \cite[Section~5.2]{joe1997}
and family GB from \cite{barnett1980}.

\begin{table}[htbp]
  \centering
  \small
  \setlength{\tabcolsep}{3.5pt}
  \renewcommand{\arraystretch}{1.5}%
  \resizebox{\textwidth}{!}{%
  \begin{tabular}{@{}c c c c c c c@{}}
    \toprule
    Family & Parameter & $\psi(t)$
    & $\lim_{t\to\infty}\frac{-\psi'(t)}{\psi(t)}$
    & Lower tail
    & $\lim_{t\to0+}\frac{-\psi'(t)}{\psi(t)}$
    & Upper tail\\
    \midrule
    A & $\theta\in[0,1)$
      & $\frac{1-\theta}{e^t-\theta}$
      & $1$
      & $\ET_{\text{l},1}$
      & $\frac{1}{1-\theta}$
      & $\ET_{\text{u},1/(1-\theta)}$\\
    C & $\theta\in(0,\infty)$
      & $(1+t)^{-1/\theta}$
      & $0$
      & $\ET_{\text{l},0}$
      & $\frac{1}{\theta}$
      & $\ET_{\text{u},1/\theta}$\\
    F & $\theta\in(0,\infty)$
      & $-\frac{1}{\theta}\log\bigl(1-(1-e^{-\theta})e^{-t}\bigr)$
      & $1$
      & $\ET_{\text{l},1}$
      & $\frac{e^\theta-1}{\theta}$
      & $\ET_{\text{u},(e^\theta-1)/\theta}$\\
    G & $\theta\in[1,\infty)$
      & $e^{-t^{1/\theta}}$
      & $\I_{\{\theta=1\}}$
      & $\ET_{\text{l},\I_{\{\theta=1\}}}$
      & $\begin{cases}
          1,&\hspace{-0.5em} \theta=1,\\[-0.8ex]
          \infty,&\hspace{-0.5em} \theta>1
        \end{cases}$
      & $\begin{cases}
          \ET_{\text{u},1},&\hspace{-0.5em} \theta=1,\\[-0.8ex]
          \ET_{\text{u},\infty},&\hspace{-0.5em} \theta>1
        \end{cases}$\\
    J & $\theta\in[1,\infty)$
      & $1-(1-e^{-t})^{1/\theta}$
      & $1$
      & $\ET_{\text{l},1}$
      & $\begin{cases}
          1,&\hspace{-0.5em} \theta=1,\\[-0.8ex]
          \infty,&\hspace{-0.5em} \theta>1
        \end{cases}$
      & $\begin{cases}
          \ET_{\text{u},1},&\hspace{-0.5em} \theta=1,\\[-0.8ex]
          \ET_{\text{u},\infty},&\hspace{-0.5em} \theta>1
        \end{cases}$\\
    opC & $\theta>0,\ \beta\in[1,\infty)$
      & $(1+t^{1/\beta})^{-1/\theta}$
      & $0$
      & $\ET_{\text{l},0}$
      & $\begin{cases}
          \frac{1}{\theta},&\hspace{-0.5em} \beta=1,\\[-0.8ex]
          \infty,&\hspace{-0.5em} \beta>1
        \end{cases}$
      & $\begin{cases}
          \ET_{\text{u},1/\theta},&\hspace{-0.5em} \beta=1,\\[-0.8ex]
          \ET_{\text{u},\infty},&\hspace{-0.5em} \beta>1
        \end{cases}$\\
    BB6 & $\theta\in[1,\infty),\ \delta\in(1,\infty)$
      & $1-(1-e^{-t^{1/\delta}})^{1/\theta}$
      & $0$
      & $\ET_{\text{l},0}$
      & $\infty$
      & $\ET_{\text{u},\infty}$\\
    BB7 & $\theta\ge1$, $\delta>0$
      & $1-\bigl(1-(1+t)^{-1/\delta}\bigr)^{1/\theta}$
      & $0$
      & $\ET_{\text{l},0}$
      & $\begin{cases}
          \frac{1}{\delta}, &\hspace{-0.5em} \theta=1,\\[-0.8ex]
          \infty, &\hspace{-0.5em} \theta>1
      \end{cases}$
      & $\begin{cases}
          \ET_{\text{u},1/\delta},&\hspace{-0.5em} \theta=1,\\[-0.8ex]
          \ET_{\text{u},\infty},&\hspace{-0.5em} \theta>1
        \end{cases}$\\
    GB & $\theta\in(0,1]$
      & $\exp\bigl(-(e^{\theta t}-1)/\theta\bigr)$
      & $\infty$
      & $\ET_{\text{l},\infty}$
      & $1$
      & $\ET_{\text{u},1}$\\
    \bottomrule
  \end{tabular}%
  }
  \caption{Archimedean families, their parameter ranges, strict generators and the case of
  Proposition~\ref{prop:arch:tail:scaling} they belong to.}\label{tab:gen}
\end{table}

Consider the bivariate case $d=2$ now. By setting $\bm{x}=(1,1)$ in the tail copula
formula~\eqref{eq:simp:tail:cop}, we obtain the classical lower tail dependence coefficient of
$C^{\text{C}}$, given by
\begin{align*}
    \lambda_{\text{l}}^{C^{\text{C}}} =\Lambda^{C^{\text{C}}}_{\text{l}}(1,1)
    =\E\bigl(\Lambda^{C'}_{\text{l}}(h_{\text{l},1}(\bm{U}_{I_1}''),h_{\text{l},2}(\bm{U}_{I_2}''))\bigr).
\end{align*}

The following example further demonstrates the use of the tail copula
formula~\eqref{eq:simp:tail:cop}, as well as direct evaluation when tail scaling
fails.
\begin{example}[Tail behavior of CCs without tail scaling]\label{ex:tail:compute}
  \begin{enumerate}
  \item \emph{Identical linking functions.} Let $d=d''=2$, $C'$ be an arbitrary bivariate copula with
    lower tail copula $\Lambda_{\text{l}}^{C'}$, $C''=M$, $H_1=H_2$ and $I_j=\{j\}$, $j=1,2$.
    Then $h_{\text{l},1}=h_{\text{l},2}=h_{\text{l}}$ almost
    surely. For $U''\sim\U(0,1)$, using homogeneity (of order $1$) of $\Lambda^{C'}_{\text{l}}$ and the
    fact that $\E(h_{\text{l}}(U''))=1$, we obtain $\Lambda^{C^{\text{C}}}_{\text{l}}(x_1,x_2)=$
    $\E\bigl(\Lambda_{\text{l}}^{C'}(x_1h_{\text{l},1}(U''),x_2h_{\text{l},2}(U''))\bigr)=$
    $\E\bigl(\Lambda_{\text{l}}^{C'}(x_1h_{\text{l}}(U''),x_2h_{\text{l}}(U''))\bigr)=$
    $\E\bigl(h_{\text{l}}(U'')\Lambda_{\text{l}}^{C'}(x_1,x_2)\bigr)=$
    $\Lambda_{\text{l}}^{C'}(x_1,x_2)\E(h_{\text{l}}(U''))=$
    $\Lambda^{C'}_{\text{l}}(x_1,$ $x_2)$, $x_1,x_2\in[0,\infty)$, so $C^{\text{C}}$
    has the same tail behavior as $C'$; in particular, evaluated at $\bm{x}=(1,1)$, we see that
    $\lambda_{\text{l}}^{C^{\text{C}}}=\lambda_{\text{l}}^{C'}$.

  \item \emph{Conditional independence linking.}
    Let $d=2$ and $C'$ be a copula with existing $\Lambda_{\text{l}}^{C'}$.
    Let $d''\in\IN$, $C''$ be an arbitrary $d''$-dimensional copula, and $I_1,I_2\subseteq\{1,\dots,d''\}$
    be non-empty. Set $H_1(u,\bm{u}_{I_1}'')=H_2(u,\bm{u}_{I_2}'')=u$, $u\in[0,1]$,
    and $h_{\text{l},1}= h_{\text{l},2} \equiv 1$. By \eqref{eq:simp:tail:cop}, we thus have
    $\Lambda^{C^{\text{C}}}_{\text{l}}=
    \Lambda^{C'}_{\text{l}}$. Consequently, $\lambda_{\text{l}}^{C^{\text{C}}}=
    \lambda_{\text{l}}^{C'}$ and $\lambda_{\text{l}}^{\ast, C^{\text{C}}}=\lambda_{\text{l}}^{\ast,C'}$.

  \item \emph{Asymmetric linking via Frank.}
    Let $d=2$, $C'=C^{\text{Cl}}$ with parameter $\theta^{\text{Cl}}>0$,
    $C''=\Pi$, $I_1=\{1\}$, $I_2=\{2\}$, and $C^{H_j}=C^{\text{F}}$ with parameter
    $\theta_j^{\text{F}}>0$, $j=1,2$.
    The tail scaling functions are therefore $h_j(u_j'')=(\theta_j^{\text{F}}e^{-\theta_j^{\text{F}}u_j''})/(1-e^{-\theta_j^{\text{F}}})$, $u_j''\in[0,1]$, $j=1,2$.
    The tail copula of $C'$ is $\Lambda^{C'}_{\text{l}}(x_1,x_2)=
    (x_1^{-\theta^{\text{Cl}}}+x_2^{-\theta^{\text{Cl}}})^{-1/\theta^{\text{Cl}}}$, $x_1,x_2\ge 0$.
    Hence the tail copula $\Lambda_{\text{l}}^{C^\text{C}}$ can be obtained by \eqref{eq:simp:tail:cop}
    and evaluated numerically. The MTCM $\lambda_{\text{l}}^{\ast,C^{\text{C}}}$ is obtained by numerically
    maximizing $g(b)\coloneq\Lambda^{C^{\text{C}}}_{\text{l}}(b,1/b)$ over $b\in(0,\infty)$, and the lower
    tail dependence coefficient is simply $g(1)$.
    The left and center panels of Figure~\ref{fig:asym:fgm} show how the MTCM
    $\lambda_{\text{l}}^{\ast,C^{\text{C}}}$ and the maximizer $b^*$ of $g(b)$, $b\in(0,\infty)$,
    change in terms of the strengths of dependence as measured by
    the Kendall's taus $\tau^{C^{H_j}}$ of
    $C^{H_j}$, $j=1,2$. The right panel of
    Figure~\ref{fig:asym:fgm} depicts a sample of size 2000
    from $C^{\text{C}}$ when $\tau^{C^{H_1}}=0.5$, $\tau^{C^{H_2}} =0.05$, and $C'$ has Kendall's tau
    $\tau^{C'}=0.8$, together with the corresponding line along which the MTCM is attained
    ($b^\ast=0.6952$ implies a slope of $1/(b^\ast)^2=2.0691$ and $\lambda_{\text{l}}^{\ast,C^{\text{C}}}=0.4970>0.4705
    =\lambda_{\text{l}}^{C^{\text{C}}}$).
    \begin{figure}
      \centering
      \includegraphics[height=0.24\textheight]{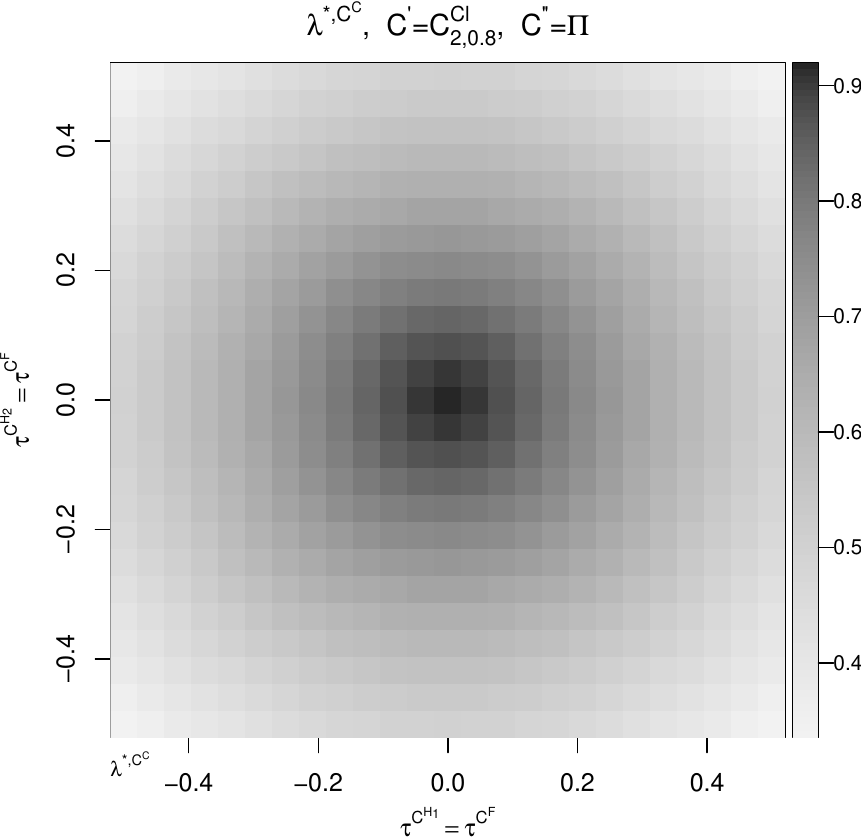}
      \hfill
      \includegraphics[height=0.24\textheight]{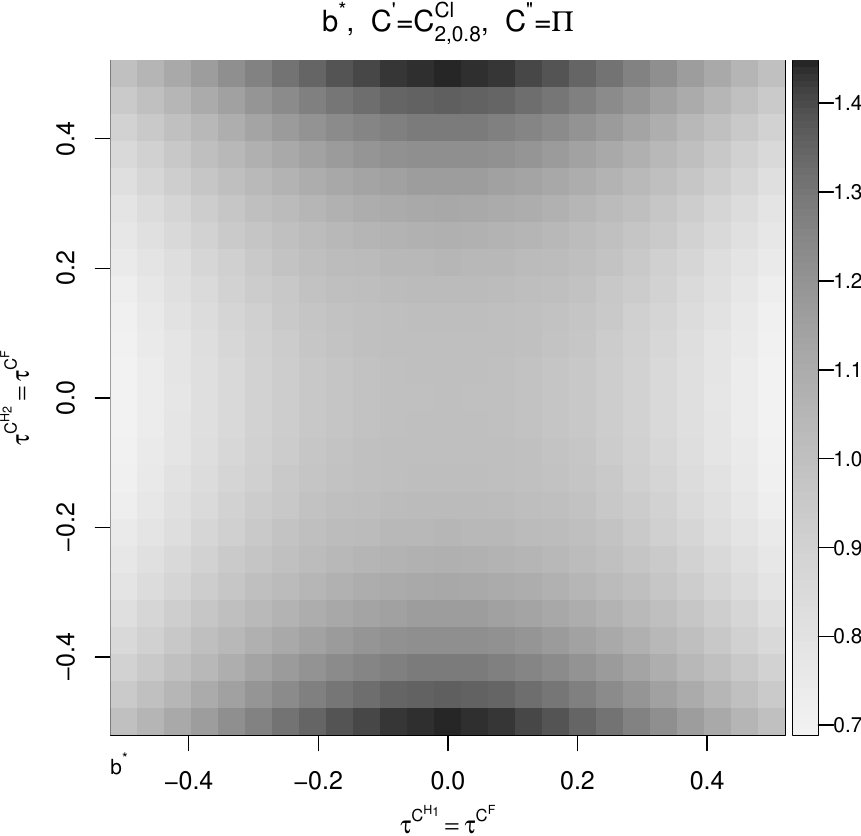}
      \hfill
      \includegraphics[height=0.24\textheight]{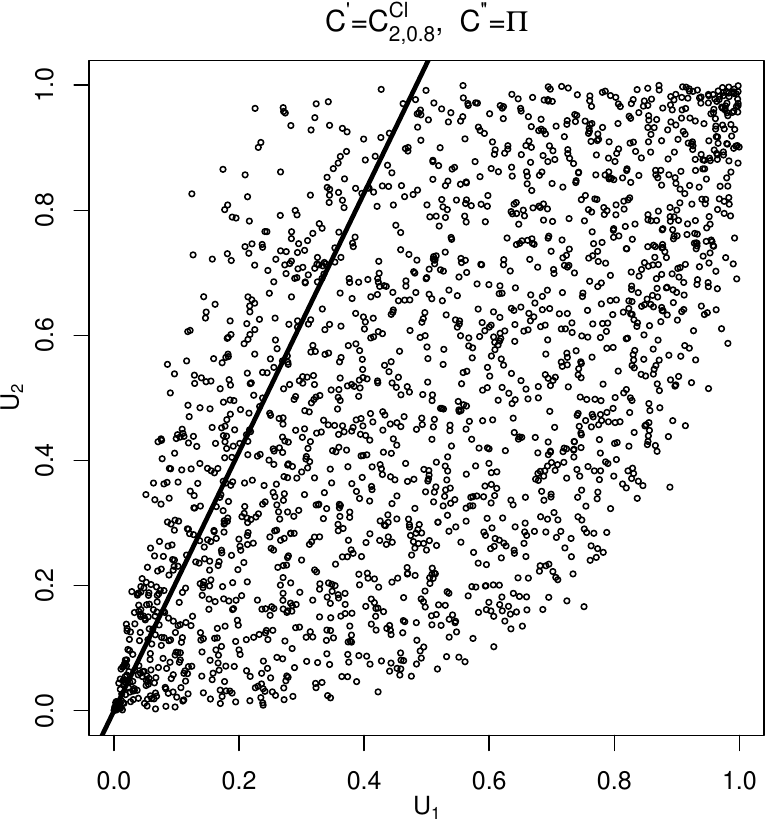}
      \caption{Heat maps of $\lambda_{\text{l}}^{*,\,C^{\text{C}}}$ (left)
        and $b^\ast$ (center) in terms of the Kendall's taus
        $\tau^{C^{H_j}}=\tau^{C^{\text{F}}}$, $j=1,2$, and 2000 samples of $C^{\text{C}}$ for $\tau^{C^{H_1}}=\tau^{C^{\text{F}}}=0.5$,
        $\tau^{C^{H_2}}=\tau^{C^{\text{F}}}=0.05$, $\tau^{C'}=\tau^{C^{\text{Cl}}}=0.8$ (right), overlaid with
        a solid black line indicating the direction of maximal tail
        concordance.}
      \label{fig:asym:fgm}
    \end{figure}

  \item \emph{Conditional identity linking.}  For $d\ge 2$ and $d''=d$, let $C'$
    be an arbitrary copula, $C''=M$, $I_j=\{j\}$, and $C^{H_j}=M$,
    $j=1,\dots,d$. Then $\lambda_{\text{l}}^{C^{H_j}}=1$ and
    $H_j(u_j,u_j'')=\I_{\{u_j''\le u_j\}}$, $j=1,\dots,d$, so the tail scaling
    condition fails.  Nevertheless, by
    Proposition~\ref{prop:CC:property}~\ref{item:CC:elem}~\ref{item:como:cop},
    $C^{\text{C}}=M$, irrespective of $C'$. Hence
    $\Lambda^{C^{\text{C}}}_{\text{l}}(\bm{x})=M(\bm{x})$ and
    $\lambda_{\text{l}}^{\ast, C^{\text{C}}}=1$, attained for
    $\bm{b}^\ast=\bm{1}$.

  \item\label{item:clayton:compute} \emph{Conditional Archimedean linking.} Let
    $d=d''=2$, $C'=\Pi$, $C''=M$, and $I_j=\{j\}$, $j=1,2$. Assume that
    $C^{H_j}=C^{\psi}$ for a bivariate Archimedean copula $C^{\psi}$ with a
    differentiable strict generator that is regularly varying at $\infty$ with
    index $\rho=-1/\alpha$, $\alpha>0$, that is
    $\lim_{t\to\infty}\frac{\psi(tx)}{\psi(t)}=x^{-1/\alpha}$, and
    $H_1=H_2=H^{\psi}$. Then
    $H^\psi(u,u'')=\frac{\psi'(\psi^{-1}(u)+\psi^{-1}(u''))}{\psi'(\psi^{-1}(u''))}$
    and, according to Proposition~\ref{prop:arch:tail:scaling}~\ref{item:arch:lower:tail:sup:exp:tail},
    lower tail scaling fails in this case since monotonicity of $\psi'$ implies via
    the monotone density theorem \cite[Theorem~1.7.2]{bingham1987regular}
    that $\lim_{t\to\infty}\frac{-t\psi'(t)}{\psi(t)}=$ $1/\alpha$ and consequently
    $\lim_{t\to\infty}$ $\frac{-\psi'(t)}{\psi(t)}=0$.
    However, a direct computation of the lower tail dependence coefficient leads to
    \begin{align}\label{eq:arch:lower:tail:coeff}
        \lambda_{\text{l}}^{C^{\text{C}}}
        =\lim_{u\to0+}\frac{1}{u}\E_{U''}\bigl(\Pi(H^\psi(u,U''),H^\psi(u,U''))\bigr)
        =\frac{1}{\alpha}\B\biggl(2+\frac{1}{\alpha},\frac{1}{\alpha}\biggr);
    \end{align}
    see the appendix for details.  Moreover, by
    Proposition~\ref{prop:CC:property}~\ref{item:CC:exchangeable},
    $C^{\text{C}}$ constructed this way is exchangeable and hence
    $\lambda_{\text{l}}^{*, C^{\text{C}}}=\lambda_{\text{l}}^{C^{\text{C}}}$.
    Specific examples of regularly varying generators are Clayton, outer-power
    Clayton, and the BB7 family as listed in Table~\ref{tab:gen}, with indices
    $\rho=-1/\theta$ and $\rho=-1/(\theta\beta)$, and $\rho=-1/\delta$ (the
    latter for all $\theta$), respectively. Therefore, substituting
    $\alpha=-1/\rho$ for any of these $\rho$
    into~\eqref{eq:arch:lower:tail:coeff} gives $\lambda_{\text{l}}^{C^{\text{C}}}$
    for the corresponding family.
  \end{enumerate}
\end{example}

\section{Generalization of various copula classes}\label{sec:connection}
In this section, we show that CCs encompass seemingly unconnected copula
classes. Clearly, CCs encompass composite copulas and thus Archimedean copulas,
Liebscher copulas, max-copulas (see \cite{zhao2018semiparametric}), and
Bernstein copulas (see \cite{zhao2018semiparametric}); see
\cite{xiefangyangbu2022}. We furthermore show that elliptical copulas, Archimax
copulas (hence also extreme value copulas), the (generalized) factor copula
models of \cite{krupskii2013factor} and \cite{krupskii2015structured}, as well
as %
empirical beta and empirical beta-binomial copulas are also special cases of CCs under
suitable choices of $C'$, $C''$, index sets, and linking functions
$H_1,\dots,H_d$. Finally, to demonstrate the flexibility of CCs, we construct a
novel smooth empirical copula estimator which can capture tail
dependence. %

\subsection{Elliptical compound copulas}\label{subsec:ell:CC}
A $d$-dimensional random vector $\bm{X}$ follows an \textit{elliptical
  distribution} with location vector $\bm{\mu}\in\IR^d$, symmetric positive
semi-definite scale matrix (a covariance matrix) $\Sigma\in\IR^{d\times d}$, and
nonnegative radial part $R\sim F_R$, in short $\text{E}_d(\bm{\mu},\Sigma,F_R)$,
if $\bm{X}\deq \bm{\mu}+RA\bm{S}$, where $A$ is the Cholesky factor of $\Sigma$,
and $\bm{S}\sim\U(S^{d-1})$ for
$S^{d-1}\coloneq \{\bm{x}\in\IR^d:\|\bm{x}\|_2=1\}$ is independent of $R$. For
studying \emph{elliptical copulas} $C^{\text{ell}}$, that is the copulas of
$\bm{X}$, we can assume by the invariance principle that, without loss of
generality, $\bm{\mu}=\bm{0}$ and $\Sigma=P$ for a correlation matrix $P$.  If
$R^2\sim\chi_d^2$, then $C^{\text{ell}}$ is a Gaussian copula.  And if
$R=\sqrt{W}Q$ with independent $W\sim F_W$ and $Q\sim\chi_d$ (or, equivalently,
$Q^2\sim\chi_d^2$), see
\cite[Corollary~6.22]{mcneilfreyembrechts2015}, %
one obtains \emph{normal variance mixture copulas}, such as the
$t$ copula with $\nu>0$ degrees of freedom (for
$W\sim\Ig(\nu/2,\nu/2)$), the Laplace copula (for $W\sim
\Exp(1)$), or the symmetric hyperbolic copula (for generalized inverse Gaussian
$W$); see \cite[Section~6.2]{mcneilfreyembrechts2015} for more details.

We are now in the position to show that the important and widely used class of elliptical
copulas is attained by CCs.
\begin{proposition}[Elliptical copulas as CCs]\label{prop:ell:CC}
  Let $\bm{X}\sim \text{E}_d(\bm{0},P,F_R)$ with
  $F_R(0)=0$ and $\bm{S}\sim\U(S^{d-1})$ be independent of
  $R$. Let $C^{\text{ell}}$ be the $d$-dimensional copula of
  $\bm{X}$ and $C^{A\bm{S}}$ be the $d$-dimensional copula of
  $A\bm{S}$, where $A$ is the Cholesky factor of
  $P$.  Moreover, let $C'=C^{A\bm{S}}$, $d''=d$,
  $C''=M$, $I_j=\{j\}$, $j=1,\dots,d$, and
  \begin{align}
    H_j^R(u_j,u_j'')=F_{X_j|R}(F_{X_j}^{-1}(u_j)\,|\,F_R^{-1}(u_j'')),\quad u_j,u_j''\in(0,1),\quad j=1,\dots,d.\label{eq:ell:link}
  \end{align}
  Then $H_j^R$ is a linking function and the corresponding CC
  is $C^{\text{C}}=M\circ_{\bm{H}^R}C^{A\bm{S}}=C^{\text{ell}}$.
\end{proposition}
For an interesting closure result under Gaussian copulas, as well as its
interpretation, see Appendix~\ref{app:gaussianity}.

\subsection{Archimax copulas}
This subsection shows that Archimax copulas (hence also Archimedean and extreme value
copulas) admit a natural representation as CCs.

In terms of a \emph{stable tail dependence function} $\ell:[0,\infty)^d\to[0,\infty)$ that satisfies
\begin{enumerate}
    \item $\ell(\lambda\bm{x})=\lambda\ell(\bm{x})$, $\bm{x}\in[0,\infty)^d$, $\lambda>0$;
    \item $\ell(\bm{e}_j)=1$ for $\bm{e}_j=\bm{0}_{j\leftarrow 1}$, $j=1,\dots,d$; and
    \item $(-1)^k\Delta_{(a_{j_k},b_{j_k}]}\dots\Delta_{(a_{j_1},b_{j_1}]}\ell(\bm{x})\le 0$
    for all $\bm{a}\le\bm{b}$, $\bm{x}\in[0,\infty)^d$, $k\in\{1,\dots,d\}$, and $\{j_1,\dots,j_k\}
    \subseteq\{1,\dots,d\}$,
\end{enumerate}
the corresponding extreme-value copula is $C^{\ell}(\bm{u})=\exp\bigl(-\ell(-\log(u_1),\dots,-\log(u_d))\bigr)$, $\bm{u}\in(0,1]^d$; see~\cite{ressel2013}; for a stochastic interpretation via \emph{D-norms}, see~\cite[T.~3.1.1]{hofmann2009},
according to which $\ell(\bm{x})=\lVert\bm{x}\rVert_{\text{D}}\coloneq \E(\max_{1\le j\le d}\{x_jW_j\})$,
$\bm{x}\in[0,\infty)^d$, where $\bm{W}=(W_1,\dots,W_d)$ is a random vector with $W_j\ge 0$, $\E(W_j)=1$, $j=1,\dots,d$.
For a \emph{completely monotone} Archimedean generator $\psi$, that is, $\psi$ is an Archimedean generator
and $(-1)^n\psi^{(n)}(t)\ge 0$, $t\in(0,\infty)$, $n\in\IN_0$, the $d$-dimensional \emph{Archimax
copula} for any $d\ge 2$ is
\begin{align*}
    C^{\psi,\ell}(\bm{u})=\psi\bigl(\ell(\psi^{-1}(u_1),\dots,\psi^{-1}(u_d))\bigr), \quad \bm{u}\in[0,1]^d;
\end{align*}
see \cite{charpentierfougeresgenestneslehova2014}. By Bernstein's theorem,
$\psi(t)=\LS[F_V](t)=\E(e^{-tV})$, $t\ge 0$, that is $\psi$ is the
Laplace--Stieltjes transform of the \emph{frailty} $V\sim F_V$ with $F_V(0)=0$.
For $\bm{E}$ having copula $C^{\ell}$ and $\Exp(1)$ margins, one has
the stochastic representation $\bm{U}=\psi(\frac{\bm{E}}{V})\sim C^{\psi,\ell}$,
from which we see that the frailty $V$ acts as a common shock to all components
of $\bm{E}$.

The following proposition shows that $C^{\psi,\ell}$ is a CC.
\begin{proposition}[Archimax copulas are CCs]\label{prop:archimax:CC}
  Let $\ell$ be a $d$-dimensional stable tail dependence function and $\psi=\LS[F_V]$ with $F_V(0)=0$.
  Let $C'=C^{\ell}$, $d''=d$, $C''=M$, $I_j=\{j\}$, and
    \begin{align}
      H_j^{\psi}(u_j,u_j'')=\begin{cases}
        u_j, & u_j''=0,\\
        \exp(-F_V^{-1}(u_j'')\psi^{-1}(u_j)), & u_j''\in(0,1],
      \end{cases} \quad u_j\in[0,1], \label{eq:AX:link}
    \end{align}
    $j=1,\dots,d$. Then $H_j^{\psi}$ is a linking function and the corresponding CC
    is $C^{\text{C}}=M\circ_{\bm{H}^{\psi}}C^{\ell}=C^{\psi,\ell}$.
\end{proposition}

If $\ell(\bm{x})=x_1+\dots+x_d$, $\bm{x}\in[0,\infty)^d$, then
$C'=C^{\ell}=\Pi$, so that $C^{\text{C}}$ is the Archimedean copula $C^{\psi}$ generated by
$\psi$.  And if $\psi(t)=e^{-t}$, then $V=1$ almost surely, hence
$H_j(u_j,u_j'')=u_j$, $u_j\in[0,1]$, $u_j''\in[0,1]$, so that $C^{\text{C}}$ is the
extreme value copula $C^{\ell}$ generated by $\ell$. Hence we see that, indeed, the class
of Archimedean and the class of extreme value copulas appear as special cases of
CCs.  The fact that Archimedean copulas and elliptical copulas (see
Section~\ref{subsec:ell:CC}) arise from the same construction principle is
rather remarkable, while previous attempts for such a unification were rather
involved yet incomplete; see \cite{hofertziegel2021}.

\subsection{Generalized factor copulas}
The \emph{$d''$-factor copula} introduced by \cite{krupskii2013factor} assumes
that a random vector $\bm{U}=(U_1,\dots,U_d)$ of observable variables
are conditionally independent given a random vector
$\bm{U}''=(U_1'',\dots,U_{d''}'')\isim \U(0,1)^{d''}$ of latent
factors. The copula of $\bm{U}$ is then
\begin{align}
    C(\bm{u})=\int_{[0,1]^{d''}} \prod_{j=1}^{d}F_{U_j|\bm{U}''}(u_j\,|\, \bm{u}'')\,\rd\bm{u}'', \label{eq:factor:cop}
\end{align}
where $F_{U_j|\bm{U}''}$ denotes the conditional distribution function of $U_j$ given the latent $\bm{U}''$.

If $C'=C''=\Pi$, $I_j=\{1,\dots,d''\}$ and
$H_j(u_j,\bm{u}'')=F_{U_j|\bm{U}''}(u_j\,|\,\bm{u}'')$, $u_j\in[0,1]$,
$\bm{u}''\in[0,1]^{d''}$, $j=1,\dots,d$, then~\eqref{eq:CC} implies that
$C^{\text{C}}(\bm{u})=\E_{\bm{U}''}\bigl(\prod_{j=1}^d
F_{U_j|\bm{U}''}(u_j\,|\,\bm{U}'')\bigr)$, which equals~\eqref{eq:factor:cop}.

The following example presents several models in the realm of~\eqref{eq:factor:cop} introduced
by \cite{krupskii2015structured} %
which are also special cases of CCs.
\begin{example}[Generalized factor copulas as CCs]\label{ex:gen:fac:cop}
All models share that the observable variables $\bm{U}$ are conditionally
independent given the selected latent factors, so $C'=\Pi$. In comparison
to~\eqref{eq:factor:cop}, however, the linking functions are conditional
distribution functions of the form $H_j=F_{U_j|\bm{U}_{I_j}''}$ for
$I_j\neq\{1,\dots,d''\}$, $j=1,\dots,d$.
\begin{enumerate}
\item \emph{Bi-factor copula.} Assume a group structure consisting of $G$ local
  groups and one global factor. The corresponding $d''=G+1$ latent factors are
  assumed to be independent, so
  $\bm{U}''=(U_0'',U_1'',\dots, U_G'')\sim\U(0,1)^{G+1}$, hence $C''=\Pi$.  In
  terms of the group structure,
  $\bm{U}=(U_{1,1},\dots,U_{1,d_1},\dots,U_{G,1},\dots,U_{G,d_g})$, where, for
  all $g=1,\dots,G$, $j=1,\dots,d_g$, the random variable $U_{g,j}$ is assumed
  to only depend on $U_0''$ and $U_g''$. Therefore, for $g=1,\dots,G$,
  $j=1,\dots,d_g$, one has $I_{g,j}=\{0,g\}$ and assumes that
  $H_{g,j}(u_{g,j},\bm{u}_{I_{g,j}}'')
  =F_{U_{g,j}|U_0'',U_g''}(u_{g,j}\,|\,u_0'',u_g'')$.  Since $C'=\Pi$, we obtain
  the \emph{bi-factor copula}
  \begin{align*}
    C^{\text{C}}(\bm{u})&=\E_{\bm{U}''}\biggl(\,\prod_{g=1}^G\prod_{j=1}^{d_g} H_{g,j}(u_{g,j},\bm{U}_{I_{g,j}}'')\biggr)\\
    &=\int_{[0,1]^{G+1}}\prod_{g=1}^G\prod_{j=1}^{d_g}F_{U_{g,j}|U_0'',U_g''}(u_{g,j}\,|\,u_0'',u_g'')\,\rd u_0''\dots\rd u_G''.
  \end{align*}
  Due to the restrictive assumption $C''=\Pi$,
  the CC representation clarifies that all local group factors and the global
  factor are assumed to be independent.  Furthermore, the index sets $I_{g,j}$
  encode which factors (namely the global and respective local factor) the
  observable variable $U_{g,j}$ depends on. Finally, $C'=\Pi$ implies
  conditional independence of the observable variables given the
  factors. More generally, in the CC formulation, $C'$ encodes the residual dependence
  of the observable variables given these selected factors, and the bi-factor model
  assumes this residual copula to be $\Pi$. Ignoring the double-indexed
  group formulation, the bi-factor copula simply equals~\eqref{eq:factor:cop} under
  the assumption that, in the formulation of the latter, each $U_j$ only depends
  on the global $U_1''$ and one additional local $U_{k}''$, $k\in\{2,\dots,d''\}$.

\item \emph{Nested factor copula.} Dropping the global factor $U_0''$ in the
  bi-factor model and allowing a more general dependence structure than
  $\Pi$ among the group factors leads to
  $\bm{U}''=(U_1'',\dots,U_G'')\sim C''$ for an arbitrary
  $G$-dimensional copula $C''$. For $g=1,\dots,G$, $j=1,\dots,d_g$, let
  $I_{g,j}=\{g\}$ and $H_{g,j}(u_{g,j},u_{I_{g,j}}'')=F_{U_{g,j}|U_g''}(u_{g,j}\,|\,u_g'')$.
  Since $C'=\Pi$, we obtain the \emph{nested factor copula}
  \begin{align*}
    C^{\text{C}}(\bm{u})&=\E_{\bm{U}''}\biggl(\,\prod_{g=1}^G\prod_{j=1}^{d_g} H_{g,j}(u_{g,j},\bm{U}_{I_{g,j}}'')\biggr)\\
                        &=\int_{[0,1]^G}\prod_{g=1}^G\prod_{j=1}^{d_g}F_{U_{g,j}|U_{g}''}(u_{g,j}\,|\,u_g'')
                          \,\rd C''(u_1'',\dots,u_G'').
  \end{align*}

\item \emph{Hierarchical factor copula.} Reintroducing the global factor $U_0''$,
  one can consider the vector of latent factors $\bm{U}''=(U_0'',U_1'',\dots,U_G'')$
  having an arbitrary $(G+1)$-dimensional copula $C''$. As in the bi-factor model,
  for every $g=1,\dots,G$, $j=1,\dots,d_g$, let $I_{g,j}=\{0,g\}$ and
  $H_{g,j}(u_{g,j},\bm{u}_{I_{g,j}}'')=F_{U_{g,j}|U_0'',U_g''}(u_{g,j}\,|\,u_0'',u_g'')$.
  Since $C'=\Pi$, we obtain the \emph{hierarchical factor copula}
  \begin{align*}
    C^{\text{C}}(\bm{u})&=\E_{\bm{U}''}\biggl(\,\prod_{g=1}^G\prod_{j=1}^{d_g} H_{g,j}(u_{g,j},\bm{U}_{I_{g,j}}'')\biggr)\\
                        &=\int_{[0,1]^{G+1}}\prod_{g=1}^G\prod_{j=1}^{d_g} F_{U_{g,j}|U_0'',U_g''}(u_{g,j}\,|\,u_0'',u_g'')\,\rd C''(u_0'',\dots,u_G''),
  \end{align*}
  which extends the bi-factor construction by allowing for a more general dependence
  structure among the group-level latent variables $\bm{U}''$ via $C''$.
\end{enumerate}
\end{example}

As we see from Example~\ref{ex:gen:fac:cop}, our CC framework allows for a more
intuitive and transparent insight into the assumptions underlying various factor
copulas. All three models in this example impose $C'=\Pi$, so the observable
variables are conditionally independent given the selected latent factors. The
bi-factor model additionally imposes $C''=\Pi$, while the nested and
hierarchical models relax this by allowing dependence among the factors through
$C''$. CCs with arbitrary copula $C'$ thus allow to capture residual dependence
among the observable variables after conditioning on the factors.

\subsection{Smooth empirical copulas}\label{sec:smooth:emp}
Let $X=(\bm{X}_1^\top,\dots,\bm{X}_n^\top)^\top\in\IR^{n\times d}$ for
$\bm{X}_1,\dots,\bm{X}_n\isim F$ with continuous margins
$F_1,\dots,F_d$ and copula $C$.
Let $R\in\IR^{n\times d}$ denote the matrix of
ranks of $X$ where $R_{i,j}=\text{rank} (X_{i,j})$, $i=1,\dots,n$, $j=1,\dots,d$.
Define the \emph{(non-scaled) pseudo-observations} $\hat{U}_{i,j}=R_{i,j}/n$,
$i=1,\dots,n$, $j=1,\dots,d$; if density evaluation is of interest, one also
considers the (scaled) pseudo-observations $\frac{n}{n+1}\hat{U}_{i,j}\neq 1$.
Then the \emph{empirical copula} is
\begin{align*}
  C_n(\bm{u})=\frac{1}{n}\sum_{i=1}^n\prod_{j=1}^d\I_{\{\hat{U}_{i,j}\le u_j\}}, \quad \bm{u}\in[0,1]^d,
\end{align*}
which provides a nonparametric estimator of the true underlying, but unknown,
copula $C$.  However, since the margins of $C_n$ are
$\U(\{\frac{1}{n},\dots,\frac{n}{n}\})$ instead of $\U(0,1)$, $C_n$ is not a
proper copula. %
This motivates the problem of constructing empirical copulas that have smooth,
$\U(0,1)$ margins, ideally also densities. We show that CCs can attain existing
such estimators and that the CC framework also allows us to construct new smooth
empirical copula estimators.

\begin{proposition}[Empirical CCs]\label{prop:comp:emp:cop}
  Based on $X$, let $C'=C_n$, $C''$ be a $d''=d$-dimensional copula, and $I_j=\{j\}$, %
  $j=1,\dots,d$.
  For $\bm{u}\in[0,1]^d$, let
  $\bm{W}_{n,\bm{u}}=(W_{n,u_1},\dots,W_{n,u_d})$ be a random vector with copula $C''$ and values almost
  surely in $[0,1]^d$, whose $j$th component depends on $u_j$ and satisfies
  $\E(W_{n,u_j})=u_j$, as well as $\frac{1}{n}\sum_{i=1}^n\P(W_{n,u_j}\ge i/n)=u_j$
  for all $u_j\in[0,1]$, $j=1,\dots,d$.
  For $j=1,\dots,d$, let $H_{n,j}(u_j,\bm{u}_{I_j}'')=H_{n,j}(u_j,u_j'')=F^{-1}_{W_{n,u_j}}(u_j'')$,
  $u_j\in[0,1]$, and assume that $u_j\mapsto H_{n,j}(u_j,u_j'')$ is increasing for every $u_j''\in[0,1]$.
  With $\bm{H}_n=(H_{n,1},\dots,H_{n,d})$, the $\bm{W}_{n,\bm{u}}$-mixture
  \begin{align*}
    C_n^{\text{C}}(\bm{u})=C_n^{\text{C},C''}(\bm{u})=C_n^{\text{C},C''\hspace{-0.75ex},\,\bm{H}_n}(\bm{u})=(C''\circ_{\bm{H}_n}C_n)(\bm{u})
    =\E_{\bm{W}_{n,\bm{u}}}(C_n(\bm{W}_{n,\bm{u}})),\quad \bm{u}\in[0,1]^d,
  \end{align*}
  is a CC, the \emph{($C''$-)empirical CC}.
\end{proposition}

The next proposition shows that empirical CCs converge uniformly.
\begin{proposition}[Uniform strong consistency of empirical CCs]\label{prop:CC:consistent}
  Based on $X$ with underlying copula $C$, consider the setup of Proposition~\ref{prop:comp:emp:cop}.
  For $\bm{U}''\sim C''$ and $j=1,\dots,d$, let $D_{n,j}(u_j)=\E(|H_{n,j}(u_j,U_j'')-u_j|)$ and
  assume that $D_{n,j}$ converges uniformly to $0$ (that is $\lim_{n\to\infty} \sup_{u_j\in[0,1]} D_{n,j}(u_j)=0$).
  Then the empirical CC $C_n^{\text{C}}=C''\circ_{\bm{H}_n}C_n$ satisfies
  \begin{align*}
    \sup_{\bm{u}\in[0,1]^d}|C_n^{\text{C}}(\bm{u})-C(\bm{u})| \tmb{a.s.}{\to}{$n\to\infty$} 0.
  \end{align*}
\end{proposition}

The example below illustrates cases of $\bm{W}_{n,\bm{u}}$ that lead to known
smooth empirical copula estimators in our CC framework. To this end, we first
need the following two auxiliary lemmas; the first provides an interpretation of the
mean tail probability condition of Proposition~\ref{prop:comp:emp:cop}.
\begin{lemma}[Mean tail probability]\label{lem:tail:sum}
  For $j=1,\dots,d$, let $W_{n,u_j}$ be a discrete random variable with
  $\supp(W_{n,u_j})\subseteq \{0,1/n,\dots,$ $n/n\}$.
  Then $\E(W_{n,u_j})=\frac{1}{n}\sum_{i=1}^n\P(W_{n,u_j}\ge i/n)$, $j=1,\dots,d$,
  and thus the condition $\E(W_{n,u_j})=u_j$ is equivalent to
  $\frac{1}{n}\sum_{i=1}^n\P(W_{n,u_j}\ge i/n)=u_j$.
\end{lemma}

Lemma~\ref{lem:tail:sum} provides a sufficient condition for which $W_{n,u_j}$
make the linking functions
$H_{n,j}(u_j,\bm{u}_{I_j}'')=F_{W_{n,u_j}}^{-1}(u_j'')$, $u_j\in[0,1]$ in
Proposition~\ref{prop:comp:emp:cop} satisfy the MUM condition. Consider
this choice of linking function for $j=1,\dots,d$.  As in the proof of
Proposition~\ref{prop:comp:emp:cop}, we then have
$\E_{U_j''}(C_n(1,\dots,1,H_{n,j}(u_j,U_j''),1,\dots,1))=\frac{1}{n}\sum_{i=1}^n\P(W_{n,u_j}\ge
i/n)$.  Hence, by Lemma~\ref{lem:tail:sum}, the MUM condition for $C'=C_n$ under
the choice $H_{n,j}(u_j,u_j'')=F_{W_{n,u_j}}^{-1}(u_j'')$, $j=1,\dots,d$,
is equivalent to $\frac{1}{n}\sum_{i=1}^n\P(W_{n,u_j}\ge i/n)=u_j$, and, if
$W_{n,u_j}$ has support in $\{0,1/n,\dots,n/n\}^d$, also to $\E(W_{n,u_j})=u_j$,
$j=1,\dots,d$.

The following auxiliary result from the realm of computational statistics
allows to evaluate the discrete binomial distribution function via the continuous
beta survival function.
\begin{lemma}[Connection between $\B(n,p)$ and $\Beta(\alpha,\beta)$]\label{lem:con:Bnp:Beta:alpha:beta}
  For all $n\in\IN$, $p\in[0,1]$, $F_{\B(n,p)}(x)=\bar{F}_{\Beta(x+1,n-x)}(p)$, $x\in\{0,\dots,n-1\}$. %
\end{lemma}

The following example recovers two existing smooth empirical copula estimators as empirical CCs.
\begin{example}[Smooth empirical copulas as empirical CCs]\label{ex:recov:smooth:emp}
  Based on $X$, let $C'=C_n$, $C''=\Pi$, and $I_j=\{j\}$, $j=1,\dots,d$.
  \begin{enumerate}
  \item\label{ex:recov:smooth:emp:beta} \emph{Empirical beta copula.}  For $j=1,\dots,d$, let
    \begin{align*}
      H_{n,j}(u_j,u_j'')=\frac{1}{n}F^{-1}_{\B(n,u_j)}(u_j''),\quad u_j,u_j''\in[0,1], %
    \end{align*}
    As in Proposition~\ref{prop:comp:emp:cop}, let
    $F_{W_{n,u_j}}^{-1}(u_j'')=H_{n,j}(u_j,u_j'')$ so that
    $W_{n,u_j}\deq F_{W_{n,u_j}}^{-1}(U_j'')=H_{n,j}(u_j,U_j'')=F^{-1}_{\B(n,u_j)}(U_j'')/n$
    with $F^{-1}_{\B(n,u_j)}(U_j'')\sim F_{\B(n,u_j)}$.
    By stochastic monotonicity of the binomial family, the map
    $u_j\mapsto H_{n,j}(u_j,u_j'')$ is increasing. Since $W_{n,u_j}$
    is discrete with support in $\{\frac{0}{n},\frac{1}{n},\dots, \frac{n}{n}\}$,
    and we have $\E(W_{n,u_j})=u_j$, $j=1,\dots,d$,
    Lemma~\ref{lem:tail:sum} implies that
    $\sum_{i=1}^n\frac{1}{n}\P(W_{n,u_j}\ge i/n)=\E(W_{n,u_j})=u_j$,
    $u_j\in[0,1]$, so the MUM condition is satisfied and
    $H_{n,j}$ is a valid linking function, $j=1,\dots,d$. By
    Proposition~\ref{prop:comp:emp:cop}, $C_n^{\text{C}}(\bm{u})$ is thus a
    copula. By Lemma~\ref{lem:con:Bnp:Beta:alpha:beta}, we obtain that
    \begin{align*}
      C_n^{\text{C}}(\bm{u})&=\E_{\bm{W}_{n,\bm{u}}}(C_n(\bm{W}_{n,\bm{u}}))
      =\E_{\bm{W}_{n,\bm{u}}}\biggl(\frac{1}{n}\sum_{i=1}^n\prod_{j=1}^d\I_{\{\hat{U}_{i,j}\le W_{n,u_j}\}}\biggr)\\
      &=\E_{\bm{U}''}\biggl(\frac{1}{n}
      \sum_{i=1}^n\prod_{j=1}^d\I_{\{\hat{U}_{i,j}\le F_{\B(n,u_j)}^{-1}(U''_j)/n\}}\biggr)
      =\E_{\bm{U}''}\biggl(\frac{1}{n}
      \sum_{i=1}^n\prod_{j=1}^d\I_{\{F_{\B(n,u_j)}^{-1}(U''_j)\ge R_{i,j}\}}\biggr)\\ %
      &=\E_{\bm{U}''}\biggl(\frac{1}{n}
      \sum_{i=1}^n\prod_{j=1}^d\I_{\{F_{\B(n,u_j)}^{-1}(U_j'')>R_{i,j}-1\}}\biggr)
      =\frac{1}{n}\sum_{i=1}^n\prod_{j=1}^d\bar{F}_{\B(n,u_j)}(R_{i,j}-1)\\ %
      &=\frac{1}{n}\sum_{i=1}^n\prod_{j=1}^dF_{\Beta(R_{i,j},n+1-R_{i,j})}(u_j), \quad \bm{u}\in[0,1]^d,
    \end{align*}
    so $C_n^{\text{C}}$ equals the empirical beta copula $C_n^{\beta}$ of \cite{segerssibuyatsukahara2017}.
  \item\label{ex:recov:smooth:emp:beta:binom} \emph{Empirical beta-binomial copula.}
    For $j=1,\dots,d$ and a smoothing parameter $\eta\in(1,n)$, let
    \begin{align}
      H_{n,j}(u_j,u_j'')=\frac{1}{n}F_{\BetaB(n,\gamma_\eta u_j,\gamma_\eta(1-u_j))}^{-1}(u_j''),
      \quad u_j\in(0,1), u_j''\in[0,1],\label{eq:beta:bin:link}
    \end{align}
    where $\gamma_\eta\coloneq\frac{n-\eta}{\eta-1}>0$; the limiting
    cases of $\eta\to 1+$ ($\gamma_\eta\to \infty$) and $\eta\to n-$ ($\gamma_\eta\to 0+$)
    will be addressed in Lemma~\ref{lem:emp:beta:binom:limits:eta}.
    As in Proposition~\ref{prop:comp:emp:cop}, let
    $F_{W_{n,u_j}}^{-1}(u_j'')=H_{n,j}(u_j,u_j'')$, so that
    $W_{n,u_j}\deq
    F_{W_{n,u_j}}^{-1}(U_j'')=H_{n,j}(u_j,U_j'')=F_{\BetaB(n,\gamma_\eta u_j,
      \gamma_\eta(1-u_j))}^{-1}(U_j'')/n$.  By stochastic monotonicity of the
    beta-binomial family, the map $u_j\mapsto H_{n,j}(u_j,u_j'')$ is increasing.
    Since $W_{n,u_j}$ is discrete with support in
    $\{\frac{0}{n},\frac{1}{n},\dots, \frac{n}{n}\}$, and we have
    $\E(W_{n,u_j})=\frac{n\gamma_\eta u_j}{n(\gamma_\eta
      u_j+\gamma_\eta(1-u_j))}=u_j$, $j=1,\dots,d$, Lemma~\ref{lem:tail:sum}
    implies that
    $\sum_{i=1}^n\frac{1}{n}\P(W_{n,u_j}\ge i/n)=\E(W_{n,u_j})=u_j$,
    $u_j\in[0,1]$, so the MUM condition is satisfied and $H_{n,j}$ is a valid
    linking function, $j=1,\dots,d$.  By Proposition~\ref{prop:comp:emp:cop},
    $C_n^{\text{C}}(\bm{u})$ is thus a copula. Using the mixture representation
    $\BetaB(n,\alpha,\beta)=\B(n,\Beta(\alpha,\beta))$, letting
    $Y_{\gamma_\eta,u_j}\sim F_{\Beta(\gamma_\eta u_j,\gamma_\eta(1-u_j))}$,
    $j=1,\dots,d$,
    and applying Lemma~\ref{lem:con:Bnp:Beta:alpha:beta}, we obtain that
    \begin{align*}
        C_n^{\text{C}}(\bm{u})
      &=\E_{\bm{W}_{n,\bm{u}}}(C_n(\bm{W}_{n,\bm{u}}))=\E_{\bm{W}_{n,\bm{u}}}\biggl(\frac{1}{n}\sum_{i=1}^n\prod_{j=1}^d\I_{\{\hat{U}_{i,j}\le W_{n,u_j}\}}\biggr)\\
      &=\E_{\bm{U}''}\biggl(\frac{1}{n} \sum_{i=1}^n\prod_{j=1}^d \I_{\{\hat{U}_{i,j}\le F_{\BetaB(n,\gamma_\eta u_j,\gamma_\eta(1-u_j))}^{-1}(U_j'')/n\}}\biggr)\\
      &=\E_{\bm{U}''}\biggl(\frac{1}{n} \sum_{i=1}^n\prod_{j=1}^d \I_{\{F_{\BetaB(n,\gamma_\eta u_j,\gamma_\eta(1-u_j))}^{-1}(U_j'')>R_{i,j}-1\}}\biggr)\\
      &=\frac{1}{n}\sum_{i=1}^n\prod_{j=1}^d \bar{F}_{\BetaB(n,\gamma_\eta u_j,\gamma_\eta(1-u_j))}(R_{i,j}-1)\\
      &=\frac{1}{n}\sum_{i=1}^n\prod_{j=1}^d\E_{Y_{\gamma_\eta,u_j}}(\bar{F}_{\B(n,Y_{\gamma_\eta,u_j})}(R_{i,j}-1))\\
      &=\frac{1}{n}\sum_{i=1}^n\prod_{j=1}^d \E_{Y_{\gamma_\eta,u_j}}(F_{\Beta(R_{i,j},n+1-R_{i,j})}(Y_{\gamma_\eta,u_j})),\quad \bm{u}\in(0,1)^d,
    \end{align*}
    so $C_n^{\text{C}}$ equals the empirical beta-binomial copula
    $C_n^{\nu}$ of \cite{kojadinovic2024class}; note that the
    second-last equality in the above displayed equation
    is the definition of the beta-binomial distribution
    as a mixture of a binomial with respect to a beta distribution.
  \end{enumerate}
\end{example}

The following result shows that the linking functions appearing
in~Example~\ref{ex:recov:smooth:emp}~\ref{ex:recov:smooth:emp:beta}
and~\ref{ex:recov:smooth:emp:beta:binom} satisfy the assumptions of
Proposition~\ref{prop:CC:consistent}, so that both of the resulting smooth
empirical copula estimators are uniformly strongly consistent estimators of the
true underlying, but unknown, copula $C$.
\begin{lemma}[Uniformly strongly consistent estimators of $C$]\label{lem:emp:CC:beta:beta:binomial:unif:strong:cons}
  Consider the setup of Example~\ref{ex:recov:smooth:emp}. Then the empirical
  CCs leading to the empirical beta copula and the empirical beta binomial copula
  satisfy the assumptions of Proposition~\ref{prop:CC:consistent}.
\end{lemma}

We now consider the limits of the empirical beta-binomial copula in
Example~\ref{ex:recov:smooth:emp}~\ref{ex:recov:smooth:emp:beta:binom} for
$\eta\to1+$ and $\eta\to n-$. To this end, we write
$C_n^{\text{C},C''\hspace{-0.75ex},\,\beta}$ and $C_n^{\text{C},C''\hspace{-0.75ex},\,\nu}$ to
denote $C_n^{\text{C},C''\hspace{-0.75ex},\,\bm{H}_n}$ for $\bm{H}_n$ as in the empirical
beta and empirical beta-binomial cases of
Example~\ref{ex:recov:smooth:emp}~\ref{ex:recov:smooth:emp:beta}
and~\ref{ex:recov:smooth:emp:beta:binom}, respectively.
\begin{lemma}[Empirical beta-binomial limits for $\eta\to1+$ and $\eta\to n-$]\label{lem:emp:beta:binom:limits:eta}
  Based on $X$, let $C'=C_n$, $C''$ be a $d''=d$-dimensional copula, and
  $I_j=\{j\}$, $j=1,\dots,d$.
  \begin{enumerate}
  \item For $\eta\to 1+$ and if $C''=\Pi$, the empirical CC
    $C_n^{\text{C},C''\hspace{-0.75ex},\,\nu}$ converges to the empirical beta copula
    $C_n^{\beta}$.
  \item For $\eta\to n-$, $C_n^{\text{C},C''\hspace{-0.75ex},\,\nu}$ converges to $\hat{C}''$.
  \end{enumerate}
\end{lemma}

However, as the following result shows, neither $C_n^{\beta}$ nor $C_n^{\nu}$ from
Example~\ref{ex:recov:smooth:emp} can capture tail dependence.
\begin{lemma}[Tail independence of the smooth empirical copulas $C_n^\beta$ and $C_n^\nu$]\label{lem:smooth:tail:ind}
  For $d=2$, the empirical beta copula $C_n^\beta$ and the empirical
  beta-binomial copula $C_n^\nu$ are tail independent.
\end{lemma}

To demonstrate the flexibility of $C_n^{\text{C},C''\hspace{-0.75ex},\,\nu}$ in
particular and thus the CC framework in general, we now show that an appropriate
choice of $C''\neq\Pi$ can lead to positive tail dependence of $C_n^{\text{C},C''\hspace{-0.75ex},\,\nu}$.
\begin{proposition}[Tail copulas of {\normalfont $C_n^{\text{C},C''\hspace{-0.75ex},\,\nu}$}]\label{prop:tail:cop:eCC:beta:binom:linking}
  Let $d\ge2$, $C'=C_n$, $I_j=\{j\}$, $j=1,\dots,d$, and $H_1=\dots=H_d=H$,
  where $H$ is as in the empirical beta-binomial case~\eqref{eq:beta:bin:link}.
  Let $C''$ be a $d''=d$-dimensional copula with tail copulas $\Lambda_{\text{l}}^{C''}$ and $\Lambda_{\text{u}}^{C''}$. Let
  \begin{align*}
    z_r\coloneq\sum_{k=r}^n\gamma_\eta\binom{n}{k}B(k,n-k+\gamma_{\eta}),\quad r=1,\dots,n,
  \end{align*}
  and $z_{n+1}=0$.  Furthermore, let $\bar{R}_{i,j}=n+1-R_{i,j}$,
  $i=1,\dots,n$, $j=1,\dots,d$. Then, the tail copulas of $C_n^{\text{C},C''\hspace{-0.75ex},\,\nu}$
  exist and are given by
  \begin{align}
    \Lambda_{\text{l}}^{C_n^{\text{C},C''\hspace{-0.75ex},\,\nu}}(\bm{x})
    &=\frac{1}{n}\sum_{i=1}^n\Lambda_{\text{u}}^{C''}(z_{R_{i,1}}x_1,\dots,z_{R_{i,d}}x_d),
      \quad \bm{x}\in[0,\infty)^d,\notag\\
    \Lambda_{\text{u}}^{C_n^{\text{C},C''\hspace{-0.75ex},\,\nu}}(\bm{x})
    &=\frac{1}{n}\sum_{i=1}^n\Lambda_{\text{l}}^{C''}(z_{\bar{R}_{i,1}}x_1,\dots,z_{\bar{R}_{i,d}}x_d),
      \quad \bm{x}\in[0,\infty)^d. \label{eq:eCC:tail:cop}
  \end{align}
\end{proposition}

The following remark provides an interpretation of empirical CCs with beta-binomial linking functions
and addresses qualitative aspects of the choices of $\eta$ and $C''$.
\begin{remark}[Interpretation of tail copulas of {\normalfont $C_n^{\text{C},C''\hspace{-0.75ex},\,\nu}$}, and choices of $\eta$ and $C''$]\label{rem:interpret:choose:eta:Cdouble}
  \begin{enumerate}
  \item
    Proposition~\ref{prop:tail:cop:eCC:beta:binom:linking} shows that the tail
    copulas of $C_n^{\text{C},C''\hspace{-0.75ex},\,\nu}$ are obtained as averages of
    rank-scaled tail copulas of $C''$, where the ranks come from $C'=C_n$.
    The parameter $\eta$ controls the values $z_r$, $r=1,\dots,n$, and thus
    the scaling of the arguments of the tail copulas of $C''$.
    In the bivariate case $d=2$, setting $x_1=x_2=1$ in~\eqref{eq:eCC:tail:cop}
    yields the lower and upper tail dependence coefficients of $C_n^{\text{C},C''\hspace{-0.75ex},\,\nu}$.
  \item\label{rem:interpret:choose:eta:Cdouble:eta} For the choice of $\eta$, we start by showing why one should avoid
    $\eta\to1+$, hence $\gamma_\eta\to \infty$.  Consider the scaling point
    \begin{align*}
      z_r&=\sum_{k=r}^n\gamma_\eta\binom{n}{k}B(k,n-k+\gamma_{\eta})
           =\sum_{k=r}^n\binom{n}{k}\Gamma(k)\frac{\gamma_\eta\Gamma(n-k+\gamma_\eta)}{\Gamma(n+\gamma_\eta)}\\
         &=\sum_{k=r}^n\binom{n}{k}\Gamma(k)
           \frac{\gamma_\eta\Gamma(n-k+\gamma_\eta)}{\Gamma(n+\gamma_\eta-k)
           \prod_{l=0}^{k-1}(\gamma_\eta+n-k+l)}\\
         &=\sum_{k=r}^n\binom{n}{k}\Gamma(k)\frac{\gamma_\eta}{\prod_{l=0}^{k-1}(\gamma_\eta+n-k+l)}.
    \end{align*}
    If $k=1$, then the respective summand is
    $\binom{n}{1}\Gamma(1)\frac{\gamma_\eta}{\prod_{l=0}^{0}(\gamma_\eta+n-1+l)}=$
    $\frac{n\gamma_\eta}{\gamma_\eta+n-1}\to n$ as $\gamma_\eta\to \infty$.  And
    if $k\ge2$, then
    $\binom{n}{k}\Gamma(k)\frac{\gamma_\eta}{\prod_{l=0}^{k-1}(\gamma_\eta+n-k+l)}\to0$
    as $\gamma_\eta\to \infty$. Taken together, we obtain
    \begin{align*}
      \lim_{\gamma_\eta\to\infty}z_r=n\I_{\{r=1\}},\quad r=1,\dots,n+1.
    \end{align*}
    As tail copulas are $0$ if at least one component is $0$, we see that~\eqref{eq:eCC:tail:cop} evaluates
    to $0$ if there is no observation indexed $i$ with rank vector $(R_{i,1},\dots,R_{i,d})=(1,\dots,1)$, that
    is, an observation with componentwise smallest rank. And if there is
    such an observation, then as $\eta\to1+$, homogeneity of order $1$
    implies that $\Lambda_{\text{l}}^{C_n^{\text{C},C''\hspace{-0.75ex},\,\nu}}(1,\dots,1)\to\frac{1}{n}\Lambda_{\text{u}}^{C''}(n,\dots,n)=\Lambda_{\text{u}}^{C''}(1,\dots,1)$. In particular, pairwise tail dependence coefficients
    satisfy $\lambda_{\text{l}}^{C_n^{\text{C},C''\hspace{-0.75ex},\,\nu}}\to\lambda_{\text{u}}^{C''}$.
    Similarly one can show that $\lambda_{\text{u}}^{C_n^{\text{C},C''\hspace{-0.75ex},\,\nu}}\to\lambda_{\text{l}}^{C''}$.

    Note that for $\eta>1$, even if there is an observation with
    with rank vector $(1,\dots,1)$, the latter two results are
    wrong in general. To see this, consider $n=3$, $d=2$, $\eta=2$,
    $\gamma_\eta=\frac{3-2}{2-1}=1$, $C''=M$ and a realized rank matrix $R$ with
    columns $(1,2,3)$ and $(1,3,2)$. Then
    $\Lambda_{\text{u}}^M(x_1,x_2)=\min\{x_1,x_2\}$, $\lambda_{\text{u}}^M=1$,
    and $z_3=1\cdot{3\choose3}B(3,2)=\frac{1}{3}$,
    $z_2=z_3+1\cdot{3\choose2}B(2,2)=\frac{5}{6}$,
    $z_1=z_2+1\cdot{3\choose1}B(1,3)=\frac{11}{6}$, so
    \begin{align*}
      \lambda_{\text{l}}^{C_n^{\text{C},M,\nu}}&=\frac{1}{3}(\min\{z_1,z_1\}+\min\{z_2,z_3\}+\min\{z_3,z_2\})=\frac{1}{3}(z_1+z_3+z_3)\\
                                               &=\frac{1}{3}\biggl(\frac{11}{6}+\frac{1}{3}+\frac{1}{3}\biggr)=\frac{5}{6}<1=\lambda_{\text{u}}^{M}.
    \end{align*}
    So the boundary case $\eta\to1+$ should be avoided.

    Now consider a fixed default choice for $\eta\in(1,n)$. As $n\to\infty$,
    $\gamma_\eta\to\infty$. Thus a fixed default choice such as $\eta=4$
    mentioned in \cite{kojadinovic2024class} makes the construction
    asymptotically equivalent to the case $\eta\to1+$, in which case
    $C_n^{\text{C},C''\hspace{-0.75ex},\,\nu}$ converges to the
    empirical beta copula by Lemma~\ref{lem:emp:beta:binom:limits:eta}.
    Moreover, as seen above, if $\eta\to1+$, then, pairwise,
    $\lambda_{\text{l}}^{C_n^{\text{C},C''\hspace{-0.75ex},\,\nu}}\to\lambda_{\text{u}}^{C''}$
    (respectively
    $\lambda_{\text{u}}^{C_n^{\text{C},C''\hspace{-0.75ex},\,\nu}}\to\lambda_{\text{l}}^{C''}$) or $0$
    according to whether there exists an observation with rank vector
    $(1,\dots,1)$. Hence, for fixed $\eta\in(1,n)$, the tail coefficient
    estimator is unstable and therefore $\eta$ should grow with $n$.

    While the optimal value is possibly data-dependent, our numerical
    experiments indicate that
    $\eta=\max\{n/10,3\}$ %
    is a practical default choice for tail estimation purposes.

  \item Instructions how to choose $C''$ or, typically, its parameters, follow
    similarly from the limit as $\eta\to n-$, in which case, by
    Lemma~\ref{lem:emp:beta:binom:limits:eta},
    $\lambda_{\text{l}}^{\text{C},C''\hspace{-0.75ex},\,\nu}\to\lambda_{\text{u}}^{C''}$ and
    $\lambda_{\text{u}}^{\text{C},C''\hspace{-0.75ex},\,\nu}\to\lambda_{\text{l}}^{C''}$. If
    $\eta\in(1,n)$, our numerical experiments show that for moderate values of
    $\eta$, $\lambda_{\text{l}}^{\text{C},C''\hspace{-0.75ex},\,\nu}$ and
    $\lambda_{\text{u}}^{\text{C},C''\hspace{-0.75ex},\,\nu}$ following from~\eqref{eq:eCC:tail:cop}
    lie below their respective limits.  Hence choosing
    $\lambda_{\text{u}}^{C''}$ ($\lambda_{\text{l}}^{C''}$) equal to a target
    lower (upper) tail dependence coefficient typically results in
    underestimation of $\lambda_{\text{l}}^{\text{C},C''\hspace{-0.75ex},\,\nu}$
    ($\lambda_{\text{u}}^{\text{C},C''\hspace{-0.75ex},\,\nu}$), and exact recovery would require the
    degenerate case $\eta\to n-$. Therefore $C''$ should have a tail dependence
    coefficient larger than the target's. A convenient default choice is
    $\lambda_{\text{l}}^{C''}=\sqrt{\lambda_n^{\text{SS}}}$, where
    $\lambda_{\text{l},n}^{\text{SS}}$ is the nonparametric tail dependence
    estimator of \cite{schmidschmidt2007b}.
  \end{enumerate}
\end{remark}

\begin{example}[Empirical CC with tail dependence]
  In this example, we construct and investigate empirical CCs with tail
  dependence. As true model, we consider the bivariate equi-probable mixture
  $C^{\text{mix}}=0.5C_{2,0.6}^{\text{Cl}}+0.5\hat{C}^{\text{Cl}}_{2,0.6}$ of a
  Clayton copula with Kendall's tau $0.6$ and its survival copula.  Since the
  corresponding parameter of the Clayton copula is $3$, the true tail dependence
  coefficients of $C^{\text{mix}}$ are
  $\lambda_{\text{l}}^{C^{\text{mix}}}=\lambda_{\text{u}}^{C^{\text{mix}}}=2^{-1/3}/2\approx0.3969$.

  Our goal is to investigate the performance of estimating $C^{\text{mix}}$ by
  $C_n^{\text{C},\smash{C^{t_4}_{2,\tau''}},\nu}$, so the empirical CC with
  beta-binomial linking functions based on $C''=C_{2,\tau''}^{t_4}$, where
  $\tau''\approx0.71$ is such that
  $\lambda_{\text{l}}^{C_{2,\tau''}^{t_4}}=\lambda_{\text{u}}^{C_{2,\tau''}^{t_4}}=$
  $\sqrt{\lambda_{\text{l}}^{C^{\text{mix}}}}\approx0.6300$. We focus on two
  main aspects, the quality of approximation in the upper tail (the first two
  points below) and the quality of the implied density in the upper tail (the
  third point below); due to radial symmetry of both $C^{\text{mix}}$ and
  $C_n^{\text{C},\smash{C^{t_4}_{2,\tau''}},\nu}$, the lower tail behavior differs
  only by a negligible Monte Carlo error and is thus omitted.

  \begin{enumerate}
  \item %
    First, we investigate the sample mean and the sample mean sequared error
    (MSE) for the implied tail dependence coefficient estimator $C_n^{\text{C},\smash{C^{t_4}_{2,\tau''}},\nu}$ of $C^{\text{mix}}$ taken over $B=1000$ replications. %

    We assume the realistic scenario to only have pseudo-observations from
    $C^{\text{mix}}$, and thus generate $B$ independent samples of size $1000$
    of pseudo-observations from $C^{\text{mix}}$.  Let these samples be denoted
    by $U_1,\dots,U_B$, with
    $U_b=(\bm{U}_1\T,\dots,\bm{U}_{1000}\T)\T\in\IR^{1000\times d}$,
    $b=1,\dots,B$. Furthermore, for each $n\in\{10,100,1000\}$, let $U_{b,1:n}$
    denote the first $n$ pseudo-observations of each of the $B$ generated
    samples, so that the three samples $U_{b,1:10}$, $U_{b,1:100}$,
    $U_{b,1:1000}=U_b$ share common random variates.  For each
    $n\in\{10,100,1000\}$ and $\eta=\max\{n/10,3\}$, we compute the lower tail
    dependence coefficient
    $\lambda_{\text{l}}^{C_{b,n}^{\text{C},\smash{C^{t_4}_{2,\tau''}},\nu}}$ of the
    $C_{2,\tau''}^{t_4}$-empirical CC with beta-binomial linking functions from the ranks of $U_{b,1:n}$
    via~\eqref{eq:eCC:tail:cop}, where we use
    $C_{b,n}^{\text{C},\smash{C^{t_4}_{2,\tau''}},\nu}$ to denote
    $C_n^{\text{C},\smash{C^{t_4}_{2,\tau''}},\nu}$ based on $U_{b,1:n}$.

    The left panel of Figure~\ref{fig:tail:coeff} displays the sample mean
    squared error given by $\MSE_n=\frac{1}{B}\sum_{b=1}^B(\lambda_{\text{l}}^{C_{b,n}^{\text{C},\smash{C^{t_4}_{2,\tau''}},\nu}} - \lambda_{\text{l}}^{C^\text{mix}})^2$, %
    the right panel the sample mean $\bar{\lambda}_{\text{l},n}=\frac{1}{B}\sum_{b=1}^B\lambda_{\text{l}}^{C_{b,n}^{\text{C},\smash{C^{t_4}_{2,\tau''}},\nu}}$ as functions of $\eta/n$.
    \begin{figure}
      \centering
      \includegraphics[height=0.45\textwidth]{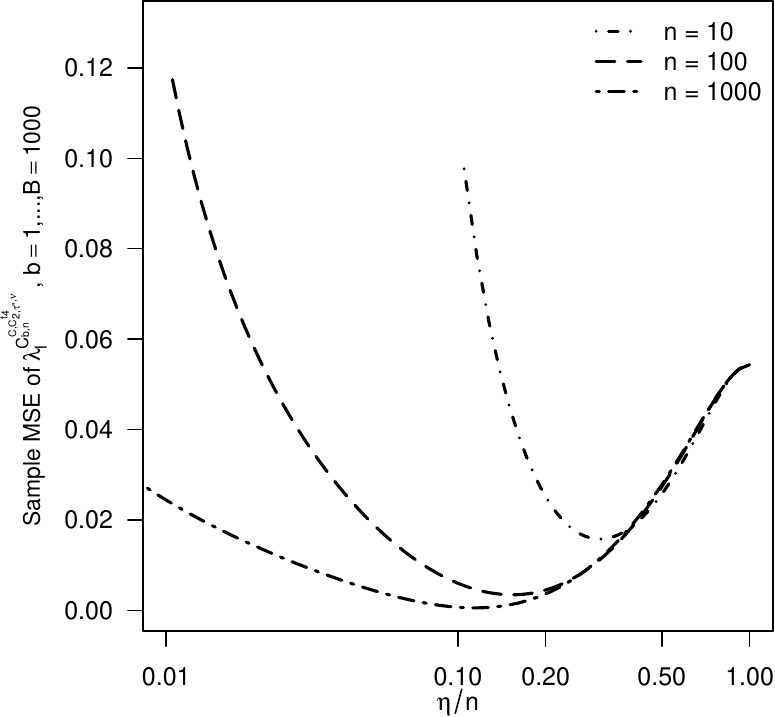}\hfill
      \includegraphics[height=0.45\textwidth]{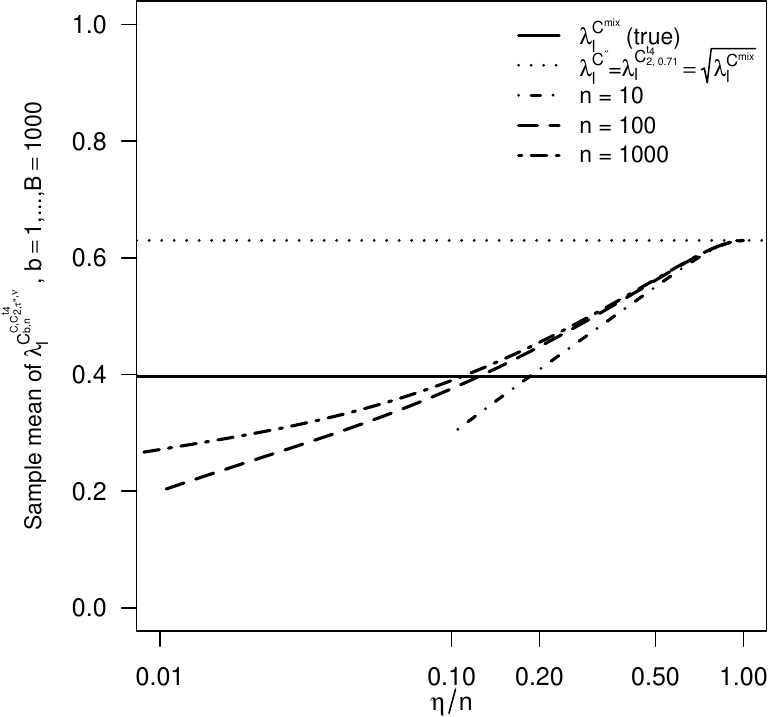}
      \caption{Sample mean squared error
        $\MSE_n=\frac{1}{B}\sum_{b=1}^B(\lambda_{\text{l}}^{C_{b,n}^{\text{C},\smash{C^{t_4}_{2,\tau''}},\nu}}
        - \lambda_{\text{l}}^{C^\text{mix}})^2$ (left) and sample mean
        $\bar{\lambda}_{\text{l},n}=\frac{1}{B}\sum_{b=1}^B\lambda_{\text{l}}^{C_{b,n}^{\text{C},\smash{C^{t_4}_{2,\tau''}},\nu}}$
        (right) as functions of $\eta/n$,
        based on $B=1000$ samples of pseudo-observations of $C^{\text{mix}}$ of size $n\in\{10,
        100,1000\}$. The solid horizontal line indicates the true lower tail
        dependence coefficient of $C^{\text{mix}}$ and the dotted one
        the tail dependence coefficient of $C''=C^{t_4}_{2,\tau''}$.}
        \label{fig:tail:coeff}
    \end{figure}
    From the left panel of Figure~\ref{fig:tail:coeff}, we see that the default
    choice $\eta=\max\{n/10,3\}$ roughly minimizes $\MSE_n$ for all three $n$;
    for example for $n=100$, $\eta=10$ and thus $\eta/n=0.1$.  From the right
    panel of Figure~\ref{fig:tail:coeff}, we see that the estimate
    $\bar{\lambda}_{\text{l},n}=\frac{1}{B}\sum_{b=1}^B\lambda_{\text{l}}^{C_{b,n}^{\text{C},\smash{C^{t_4}_{2,\tau''}},\nu}}$
    of $\lambda_{\text{l}}^{C_n^{\text{C},\smash{C^{t_4}_{2,\tau''}},\nu}}$ is
    increasing in $\eta$. As $\eta\to 1+$, $\gamma_\eta\to\infty$ and
    Remark~\ref{rem:interpret:choose:eta:Cdouble}~\ref{rem:interpret:choose:eta:Cdouble:eta}
    implies that, in this limit, the lower tail dependence coefficient of each
    simulated sample tends either to
    $\lambda_{\text{u}}^{C_{2,\tau''}^{t_4}}\approx0.6300$ or to $0$ depending
    on whether there is an observation with all ranks being $1$ or
    not. Furthermore, as $\eta\to n-$, $C_n^{\text{C},C_{2,\tau''}^{t_4},\nu}$
    converges to the survival copula of $C_{2,\tau''}^{t_4}$, which, by radial
    symmetry, equals $C_{2,\tau''}^{t_4}$. Hence
    $\bar{\lambda}_{\text{l},n}\to\lambda_{\text{l}}^{C_{2,\tau''}^{t_4}}\approx0.6300$
    ($\eta\to n-$).  The estimated curve thus crosses the target
    $\lambda_{\text{l}}^{C^{\text{mix}}}\approx0.3969$, and that happens near
    our default choice $\eta=\max\{n/10,3\}$, consistent with $\MSE_n$ shown in
    the left panel of Figure~\ref{fig:tail:coeff}.
  \item %
    Second, we assess the sample variance of
    $\lambda_{\text{l}}^{C_n^{\text{C},\smash{C^{t_4}_{2,\tau_{b,n}}}\hspace{-0.75ex},\,\nu}}$ in
    order to compare the precision of
    $\lambda_{\text{l}}^{C_n^{\text{C},\smash{C^{t_4}_{2,\tau_{b,n}}}\hspace{-0.75ex},\,\nu}}$ with
    that of the nonparametric benchmark $\lambda_{\text{l}}^{\text{SS}}$ and
    thus assess the stability of the tail dependence
    estimator $\lambda_{\text{l}}^{C_n^{\text{C},C''\hspace{-0.75ex},\,\nu}}$ in this case. %
    To this end, we generate a single bivariate
    sample of size $1000$ from $C^{\text{mix}}$.  For each
    $n\in\{10,100,1000\}$, we use the first $n$ observations of this sample, and
    generate $B=10\,000$ bootstrap samples of size $n$ from them. Within each
    bootstrap sample, we recompute the columnwise ranks to obtain the
    corresponding pseudo-observations.  As before, let us denote these samples
    as $U_{b,1:n}$, $n=10,100,1000$. For each $b=1,\dots,B$ and $n=10,100,1000$,
    compute from $U_{b,1:n}$ the nonparametric tail dependence estimator
    $\lambda_{\text{l},b,1:n}^{\text{SS}}$ of \cite{schmidschmidt2007b}, the
    Kendall's tau $\tau_{b,n}$ such that
    $\lambda_{\text{l}}^{\smash{C^{t_4}_{2,\tau_{b,n}}}}=\sqrt{\lambda_{\text{l},b,n}^{\text{SS}}}$,
    and the implied $C^{t_4}_{2,\tau_{b,n}}$-empirical CC tail dependence
    estimate
    $\lambda_{\text{l}}^{C_n^{\text{C},\smash{C^{t_4}_{2,\tau_{b,n}}}\hspace{-0.75ex},\,\nu}}$
    with beta-binomial linking functions according to Proposition~\ref{prop:tail:cop:eCC:beta:binom:linking}.

    Figure~\ref{fig:tail:boot} shows boxplots of $\lambda_{\text{l}}^{C_n^{\text{C},\smash{C^{t_4}_{2,\tau_{b,n}}}\hspace{-0.75ex},\,\nu}}$ and $\lambda_{\text{l},b,n}^{\text{SS}}$, $b=1,\dots,B$, for $n=10$ (left), $n=100$ (center),
    and $n=1000$ (right).
    \begin{figure}
      \centering
      \includegraphics[width=0.32\textwidth]{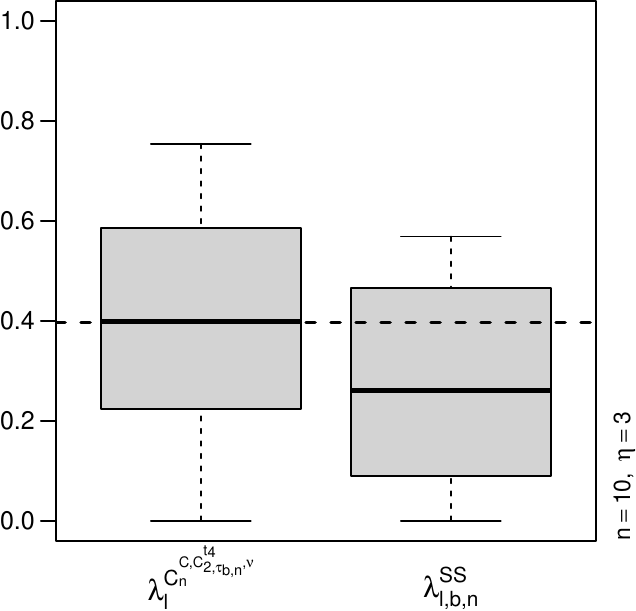}\hfill
      \includegraphics[width=0.32\textwidth]{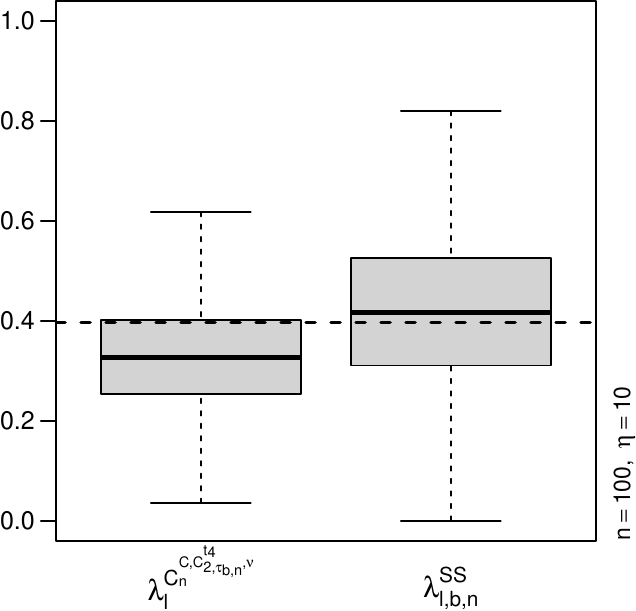}\hfill
      \includegraphics[width=0.32\textwidth]{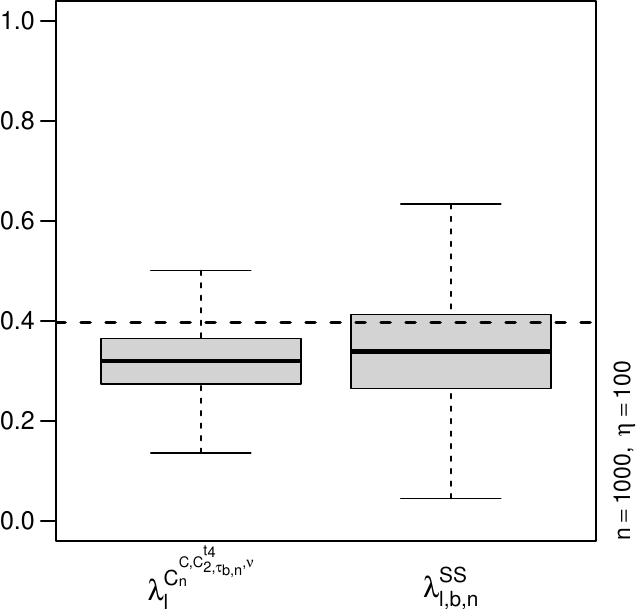}\hfill
      \caption{Boxplots of $\lambda_{\text{l}}^{C_n^{\text{C},\smash{C^{t_4}_{2,\tau_{b,n}}}\hspace{-0.75ex},\,\nu}}$
        and $\lambda_{\text{l},b,n}^{\text{SS}}$, $b=1,\dots,B=10\,000$, for
        $n=10$ (left), $n=100$ (center), and $n=1000$ (right). The
        dashed horizontal lines mark the true value $\lambda_{\text{l}}^{C^{\text{mix}}}
        \approx 0.3969$.}
      \label{fig:tail:boot}
    \end{figure}
    Inferring based on
    $(\lambda_{\text{l}}^{C_n^{\text{C},\smash{C^{t_4}_{2,\tau_{b,n}}}\hspace{-0.75ex},\,\nu}})_{b=1}^B$
    the behavior of the population version
    $\lambda_{\text{l}}^{C_n^{\text{C},\smash{C^{t_4}_{2,\tau_n}}\hspace{-0.5ex},\,\nu}}$, we see
    that for $n=10$,
    $\lambda_{\text{l}}^{C_n^{\text{C},\smash{C^{t_4}_{2,\tau_n}}\hspace{-0.5ex},\,\nu}}$ is less
    biased than the nonparametric estimator $\lambda_{\text{l},n}^{\text{SS}}$.
    For $n=100,1000$, the bootstrap variance reduction factors
    $\var(\lambda_{\text{l},b,n}^{\text{SS}})/\var(\lambda_{\text{l}}^{C_n^{\text{C},\smash{C_{2,\tau_{b,n}}^{t_4}}\hspace{-0.75ex},\,\nu}})$
    being $2.03$, $2.53$, respectively, indicates that
    $\lambda_{\text{l}}^{C_n^{\text{C},\smash{C^{t_4}_{2,\tau_n}}\hspace{-0.5ex},\,\nu}}$ is
    substantially less variable than
    $\lambda_{\text{l},n}^{\text{SS}}$, which reflects that~\eqref{eq:eCC:tail:cop}
    aggregates tail information across all pairs of ranks rather than relying
    solely on those in the extreme tail as $\lambda_{\text{l},n}^{\text{SS}}$
    does.

    Overall, the empirical CC approach provides a more accurate tail dependence
    estimator in the challenging small sample size case and a more precise tail
    dependence estimator in case of moderate to large sample sizes than the classical
    nonparametric benchmark.

  \item %
    Figure~\ref{fig:smooth:densities} compares the true copula density
    $c^{\text{mix}}$ of $C^{\text{mix}}$ (top-left) with its estimates
    $c_n^{\beta}$ (the empirical beta copula density; top-right),
    $c_n^{\text{C},\Pi,\nu}=c_n^\nu$ (the empirical beta-binomial copula density or
    $\Pi$-empirical CC density with beta-binomial linking functions
    and default choice $\eta=\max\{n/10,3\}$; bottom-left), and
    $c_n^{\text{C},\smash{C^{t_4}_{2,\tau_n}}\hspace{-0.5ex},\,\nu}$ (the
    $C^{t_4}_{2,\tau_n}$-empirical CC density with beta-binomial linking
    functions, default choice $\eta=\max\{n/10,3\}$, and $\tau_n$ chosen such that
    $\lambda_{\text{l}}^{\smash{C^{t_4}_{2,\tau_n}}}=\sqrt{\lambda_{\text{l},n}^{\text{SS}}}$;
    bottom-right) in the upper-tail region $[0.8,1]^2$; as mentioned before, the
    lower tail region behavior is similar.
    \begin{figure}
      \centering
      \includegraphics[width=0.48\textwidth]{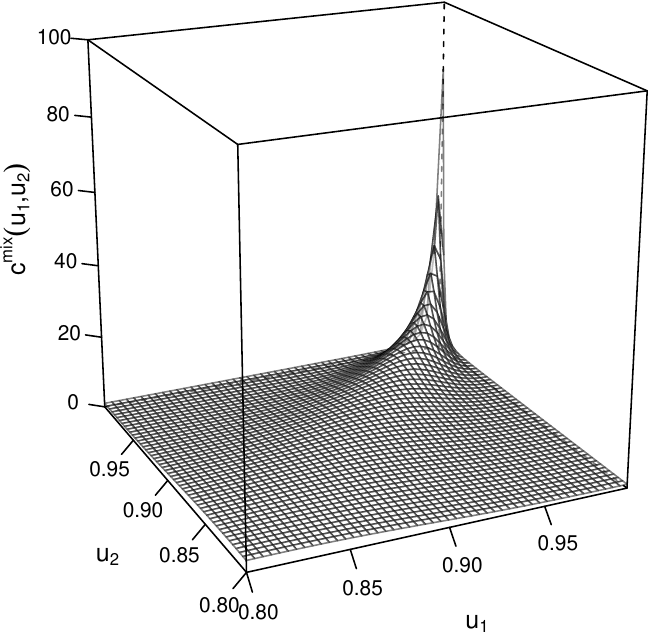}\hfill
      \includegraphics[width=0.48\textwidth]{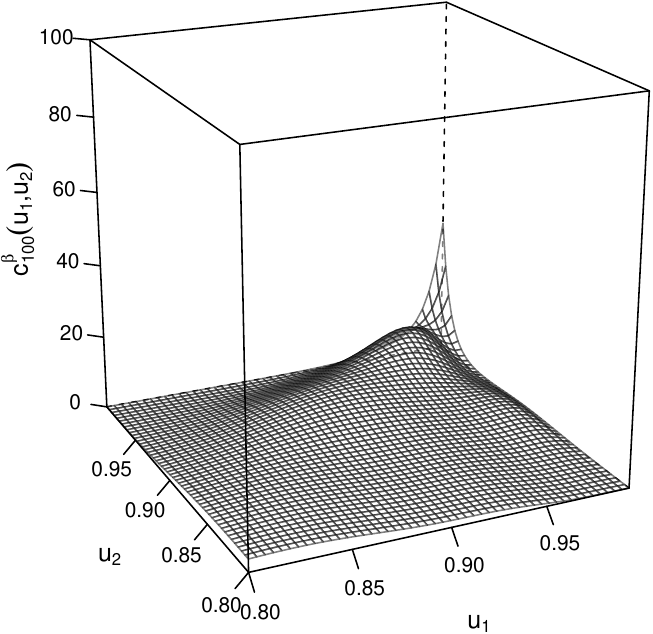}\hfill
      \includegraphics[width=0.48\textwidth]{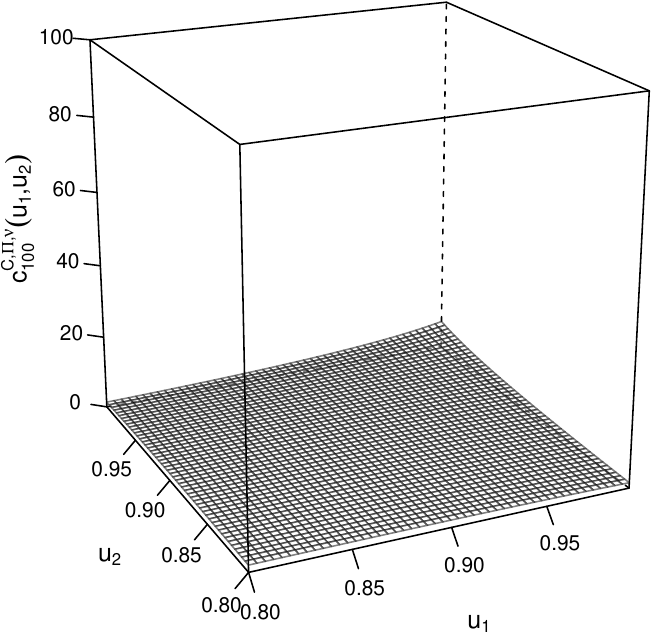}\hfill
      \includegraphics[width=0.48\textwidth]{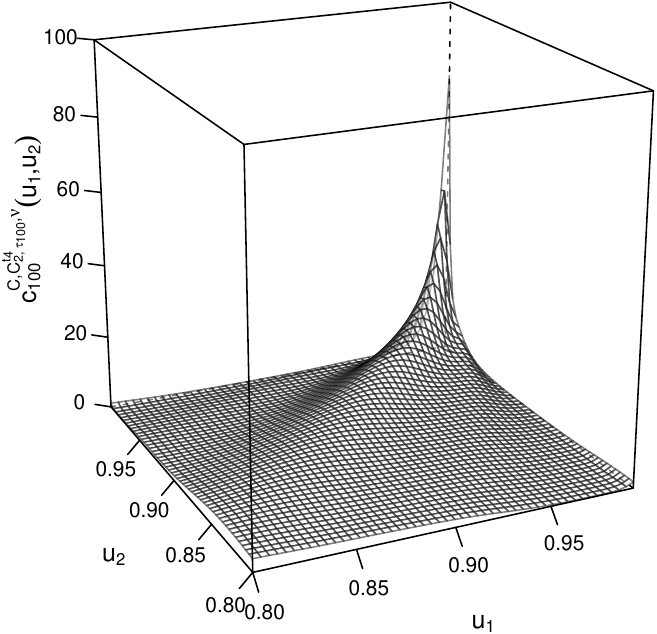}
      \caption{ True copula density $c^{\text{mix}}$ (top-left), empirical beta
        copula density $c_n^{\beta}$ (top-right), empirical beta-binomial copula
        density or $\Pi$-empirical CC density $c_n^{\text{C},\Pi,\nu}=c_n^\nu$
        with beta-binomial linking functions and default choice $\eta=\max\{n/10,3\}$ (bottom-left), and
        $C^{t_4}_{2,\tau_n}$-empirical CC density
        $c_n^{\text{C},\smash{C^{t_4}_{2,\tau_n}}\hspace{-0.5ex},\,\nu}$ with
        beta-binomial linking functions, default choice $\eta=\max\{n/10,3\}$, and $\tau_n$ chosen such that
        $\lambda_{\text{l}}^{\smash{C^{t_4}_{2,\tau_n}}}=\sqrt{\lambda_{\text{l},n}^{\text{SS}}}$
        (bottom-right) based on $n=100$ pseudo-observations from the true model
        $C^{\text{mix}}$.}
      \label{fig:smooth:densities}
    \end{figure}
    All estimates are computed from a single set of pseudo-observation of size
    $n=100$.

    The empirical beta copula density $c_n^{\beta}$ (top-right) visually differs
    from the true $c^{\text{mix}}$ (top-left), is less smooth, and, in line with
    Lemma~\ref{lem:smooth:tail:ind}, fails to capture the upper-tail dependence
    $\lambda_{\text{u}}^{C^{\text{mix}}}\approx0.3969$. The empirical
    beta-binomial or $\Pi$-empirical CC density $c_n^{\text{C},\Pi,\nu}=c_n^\nu$
    with beta-binomial linking functions (bottom-left) is
    smoother but still tail independent; see again Lemma~\ref{lem:smooth:tail:ind}.
    In contrast, the $C^{t_4}_{2,\tau_n}$-empirical CC density
    $c_n^{\text{C},\smash{C^{t_4}_{2,\tau_n}}\hspace{-0.5ex},\,\nu}$ with
    beta-binomial linking functions and $\tau_n$ chosen such that
    $\lambda_{\text{l}}^{\smash{C^{t_4}_{2,\tau_n}}}=\sqrt{\lambda_{\text{l},n}^{\text{SS}}}$
    (bottom-right) is closest to the true density and accurately reflects the
    upper tail dependence of $C^{\text{mix}}$.
  \end{enumerate}
\end{example}

With $C''=M$, the $C''$-empirical CC construction remains fully
nonparametric. As we saw, choosing a parametric latent copula $C''$ such as a
$t$ copula yields a semiparametric class of smooth empirical copula estimators
(nonparametric via $C'=C_n$, parametric via $C''$). Once more, we see the
remarkable flexibility of the CC framework, in this section demonstrated both
for recovering known smooth empirical copula estimators and for constructing a
new empirical copula estimator that not only is uniformly strongly consistent
for the true underlying copula $C$, but has a smoother density and the ability
to capture tail dependence.

\section{Conclusion}\label{sec:concl}
We introduced the class of compound copulas (CCs), which allows, for
$j=1,\dots,d$, the random variable $U_j'$ of $\bm{U}'\sim C'$ to be linked to a
subset $I_j\subseteq\{1,\dots,d''\}$ of variables from a random vector
$\bm{U}''\sim C''$ of latent variables via a linking function $H_j$. CCs are
thus $C''$-mixtures of transformed arguments of $C'$ and therefore enjoy a high
degree of tractability. Our construction of CCs comes with a stochastic
representation important for simulation-based applications. We studied various
fundamental properties of CCs analytically, as well as derived their tail
copulas to capture asymmetric tail mass distributions via the implied maximal
tail concordance measure. One distinguishing feature of the construction of CCs
is their flexibility. We showed that CCs can attain elliptical copulas,
Archimax (and thus Archimedean and extreme value) copulas, factor copulas, and
smooth empirical copulas. Through the lens of CCs, not only can we understand
the construction of all these different parametric and nonparametric copula
classes better, but the CC framework also allowed us to construct new models, in
particular a novel (nonparametric or semiparametric) empirical compound copula
that has positive tail dependence, as well as a smooth density, for the first
time. The unifying CC framework therefore provides both a theoretical laboratory
and a flexible modeling tool for creating new dependence structures via latent
factors in a principled way.

\appendix
\section{Samples and tail clustering of compound copulas}\label{subsec:sim}
In the following example, we consider samples of CCs, generated via the
stochastic representation~\eqref{eq:CC:sr} under different choices of copulas
$C', C''$, and linking functions $H_1,\dots,H_d$ with corresponding index sets
$I_1,\dots,I_d$. The four selected simulation designs highlight distinct aspects
of CCs, the roles of $C'$, $C''$, different linking families, and the fact
that CCs can be asymmetric purely by the choice of index sets $I_1,\dots,I_d$.
\begin{example}[Samples of CCs under different setups]\label{eg:CC:sample}
  Consider the setup of Definition~\ref{def:CC} for $d=3$.
  In all cases considered, $C'$ is a copula and the linking functions $H_j$ are obtained from copulas
  $C^{H_j}$, with the compatibility condition of Remark~\ref{rem:compatibility} enforced if necessary to guarantee
  the resulting CC $C^{\text{C}}$ to indeed have $\U(0,1)$ margins.
  All samples shown have sample size $n=2000$.
\begin{enumerate}
  \item \emph{Effect of $C'$ under different linking
      functions.} As $C'$ consider the following choices:
    \begin{enumerate}[label=(\roman*), labelwidth=\widthof{(iii)}]
      \item\label{item:CC:case1:i} $C'=\Pi$;
      \item\label{item:CC:case1:ii} $C'=C_{3,0.7}^{\text{G}}$;
      \item\label{item:CC:case1:iii} $C'=C_{3,0.7}^{\text{Cl}}$; and
      \item\label{item:CC:case1:iv} $C'=C_{3,(-0.5,-0.3,-0.1)}^{\text{Ga}}$.
    \end{enumerate}
    Let $d''=d=3$, $C''=M$, $I_j=\{j\}$, $j=1,2,3$, and consider the linking copulas
    $C^{H_1}= C_{2,0.75}^{\text{Cl}}$, $C^{H_2}= C_{2,0.35}^{\text{G}}$,
    $C^{H_3}= C_{2,-0.5}^{\text{Ga}}$.  Scatter plots of the CCs corresponding
    to~\ref{item:CC:case1:i}--\ref{item:CC:case1:iv} are displayed in
    Figure~\ref{fig:CC:inner:copula}.%
    \begin{figure}
      \centering
      \includegraphics[width=0.48\textwidth]{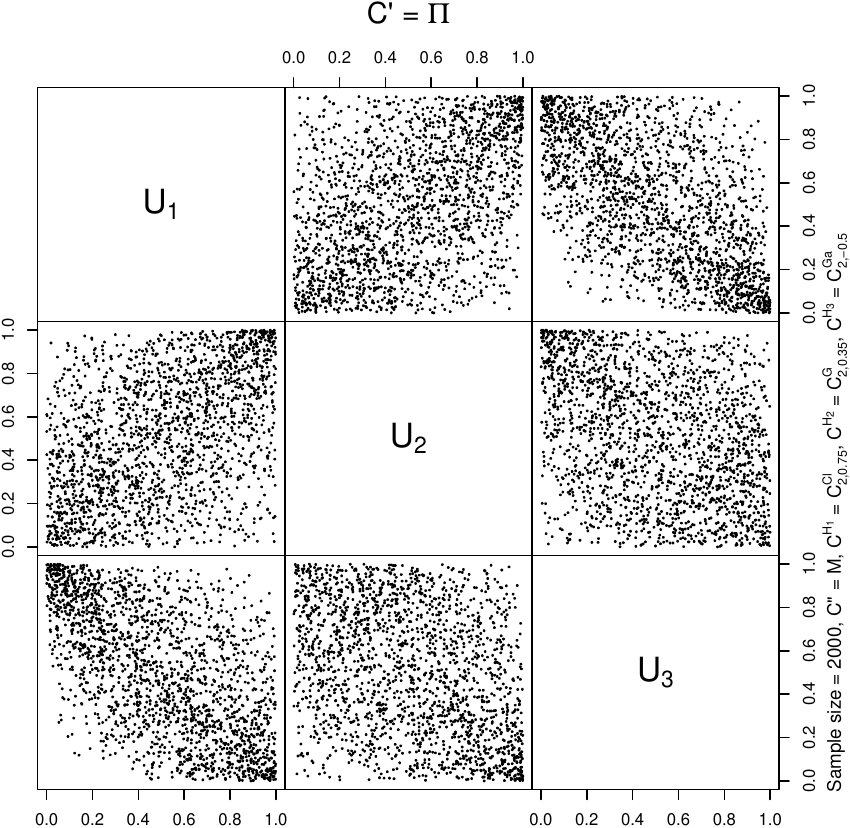}\hfill
      \includegraphics[width=0.48\textwidth]{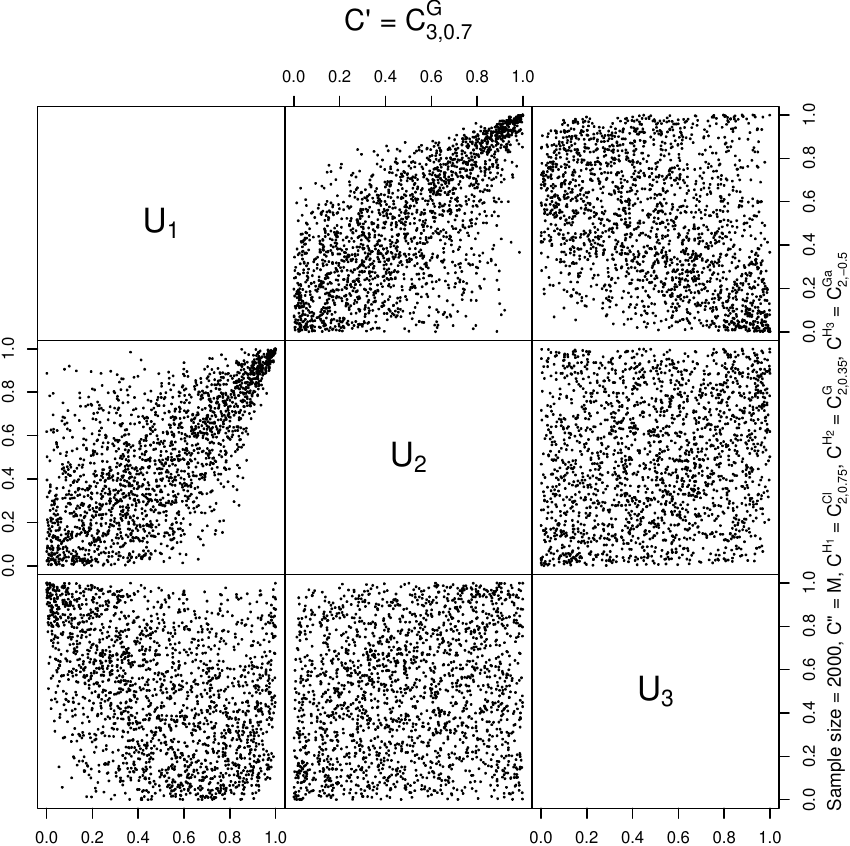}\\[2mm]
      \vspace{3mm}
      \includegraphics[width=0.48\textwidth]{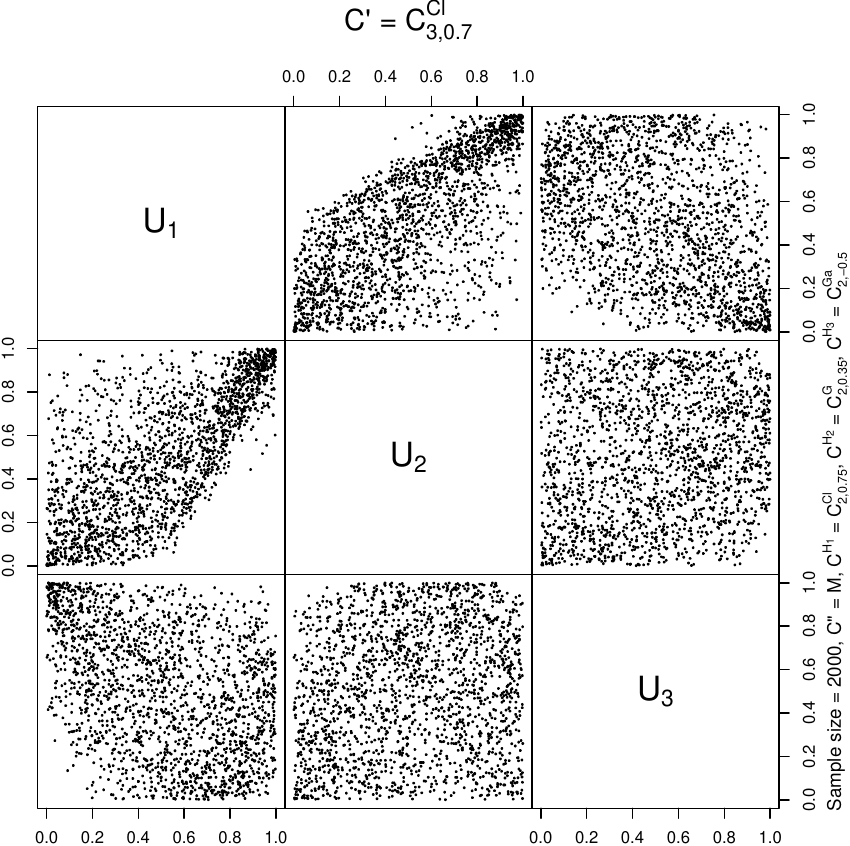}\hfill
      \includegraphics[width=0.48\textwidth]{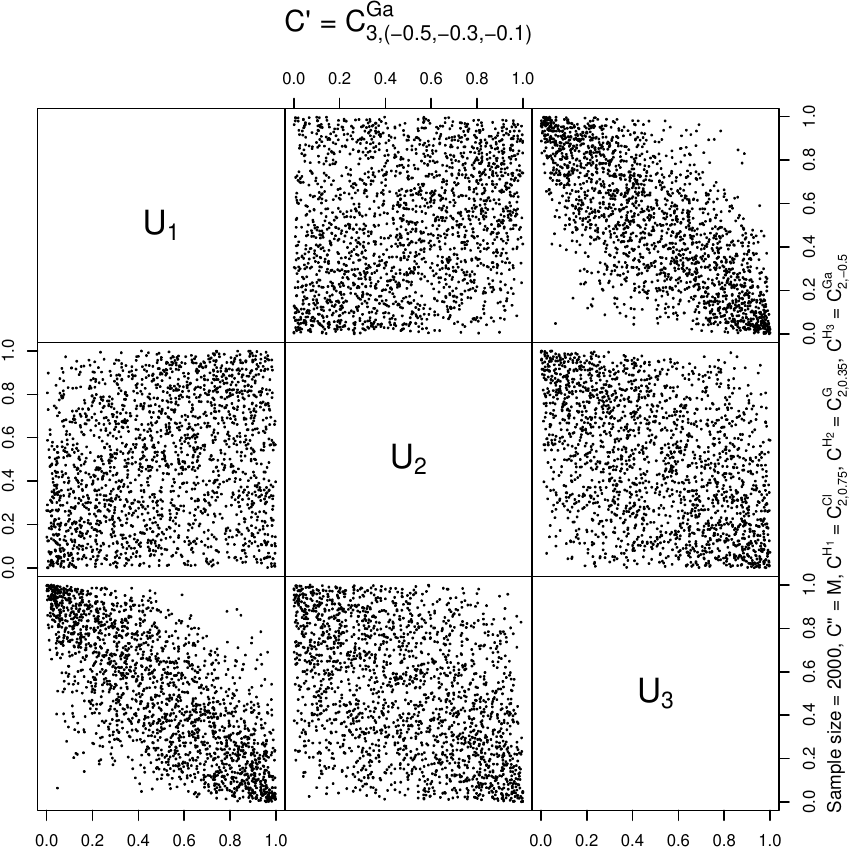}
      \caption{Simulated samples of trivariate CCs $C^{\text{C}}$ corresponding to
        Example~\ref{eg:CC:sample}~\ref{item:CC:case3}, where
        \ref{item:CC:case1:i} $C'=\Pi$ (top-left);
        \ref{item:CC:case1:ii} $C'=C_{3,0.7}^{\text{G}}$ (top-right);
        \ref{item:CC:case1:iii} $C'=C_{3,0.7}^{\text{Cl}}$ (bottom-left); and
        \ref{item:CC:case1:iv} $C'=C_{3,(-0.5,-0.3,-0.1)}^{\text{Ga}}$ (bottom-right),
        with $d''=d=3$, $C''=M$,
        $I_j=\{j\}$, $j=1,2,3$, and linking copulas
        $C^{H_1} = C^{\text{Cl}}_{2, 0.8}$,
        $C^{H_2}=C^{\text{G}}_{2,0.4}$, $C^{H_3}=C_{2,-0.5}^{\text{Ga}}$.
      }
      \label{fig:CC:inner:copula}
    \end{figure}

  \item\label{item:CC:case2} \emph{Effect of $C''$ under different linking functions.}
    Let $C'=M$. Consider $d''=d=3$ and the following choices of $C''$:
    \begin{enumerate}[label=(\roman*), labelwidth=\widthof{(iii)}]
      \item\label{item:CC:case2:i} $C''=C_{3,0.8}^{\text{Ga}}$;
      \item\label{item:CC:case2:ii} $C''=C_{3,0.8}^{\text{Cl}}$;
      \item\label{item:CC:case2:iii} $C''=C_{3,0.8}^{\text{G}}$; and
      \item\label{item:CC:case2:iv} $C''=C_{3,(-0.2,-0.4,-0.6)}^{\text{Ga}}$.
    \end{enumerate}
    Let $I_j=\{j\}$, $j=1,2,3$, and consider the linking copulas
    $C^{H_1} = C^{\text{Cl}}_{2, 0.75}$, $C^{H_2}=C^{\text{G}}_{2,0.35}$,
    $C^{H_3}=C_{2,-0.5}^{\text{Ga}}$. Scatter plots of the CCs corresponding
    to~\ref{item:CC:case2:i}--\ref{item:CC:case2:iv} are displayed in
    Figure~\ref{fig:CC:outer:copula}.%
    \begin{figure}
      \centering
      \includegraphics[width=0.48\textwidth]{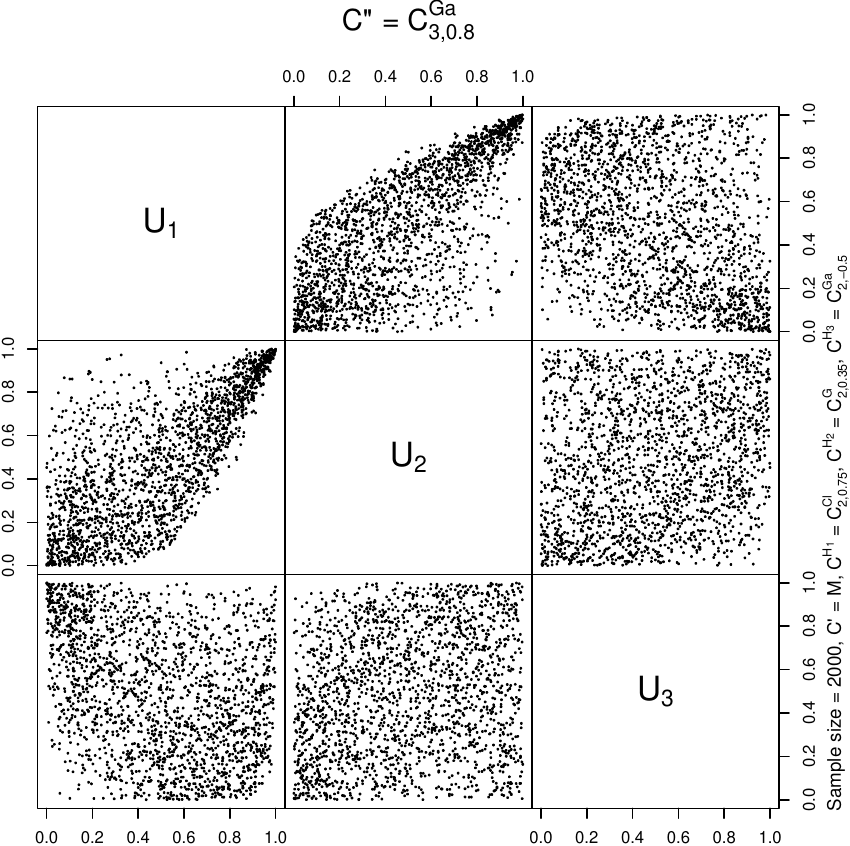}\hfill
      \includegraphics[width=0.48\textwidth]{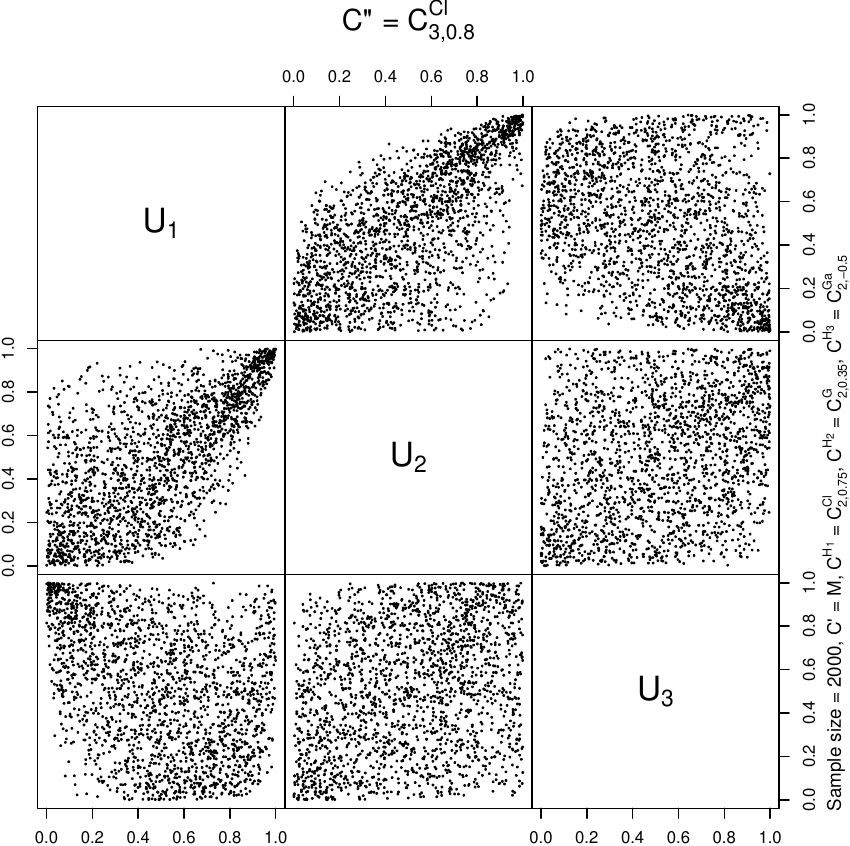}\\[2mm]
      \vspace{3mm}
      \includegraphics[width=0.48\textwidth]{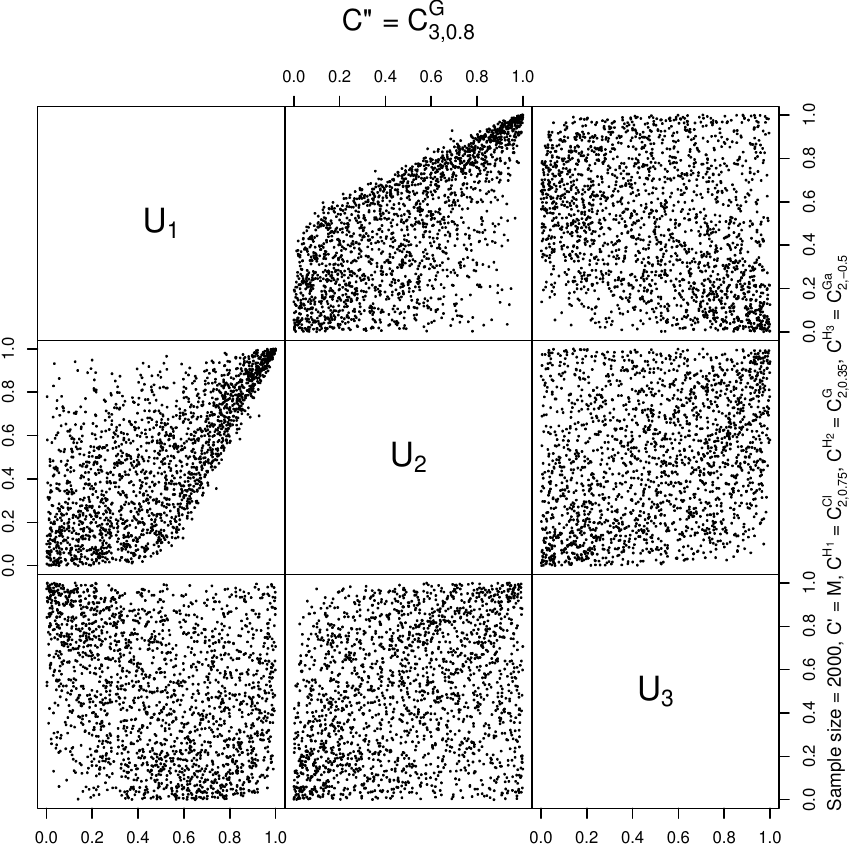}\hfill
      \includegraphics[width=0.48\textwidth]{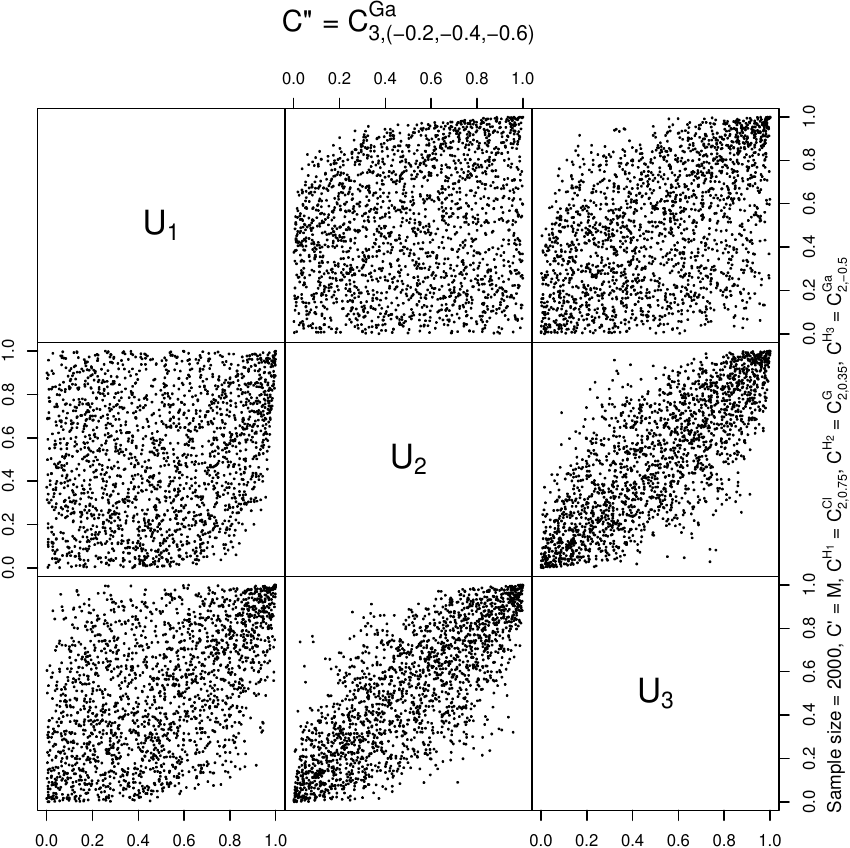}
      \caption{Simulated samples of trivariate CCs $C^{\text{C}}$ corresponding to
        Example~\ref{eg:CC:sample}~\ref{item:CC:case2}, where $C'=M$,
        \ref{item:CC:case2:i} $C''=C_{3,0.8}^{\text{Ga}}$ (top-left);
        \ref{item:CC:case2:ii} $C''=C_{3,0.8}^{\text{Cl}}$ (top-right);
        \ref{item:CC:case2:iii} $C''=C_{3,0.8}^{\text{G}}$ (bottom-left); and
        \ref{item:CC:case2:iv} $C''=C_{3,(-0.2,-0.4,-0.6)}^{\text{Ga}}$ (bottom-right),
        with $I_j=\{j\}$, $j=1,2,3$, and linking copulas
        $C^{H_1}= C_{2,0.75}^{\text{Cl}}$, $C^{H_2}= C_{2,0.35}^{\text{G}}$
        and $C^{H_3}= C_{2,-0.5}^{\text{Ga}}$.}
      \label{fig:CC:outer:copula}
    \end{figure}

  \item\label{item:CC:case3} \emph{Four cases of different linking functions.}
    Let $C'=C''=M$ (so any bivariate copula can be used as linking
    copula $C^{H_j}$ without compatibility restrictions according to
    Remark~\ref{rem:compatibility}), $I_j=\{j\}$, $j=1,2,3$,
    with the following choices of linking copulas:
    \begin{enumerate}[label=(\roman*), labelwidth=\widthof{(iii)}]
      \item\label{item:CC:case3:i} $C^{H_j}=C_{2,0.8}^{\text{Ga}}$, $j=1,2,3$;
      \item\label{item:CC:case3:ii} $C^{H_1}=C_{2,0.6}^{\text{Cl}}$, $C^{H_2}=C_{2,0.6}^{\text{G}}$, and $C^{H_3}=C_{2,0.45}^{\text{F}}$;
      \item\label{item:CC:case3:iii} $C^{H_1}=C_{2,-0.6}^{\text{Ga}}$, $C^{H_2}=C_{2,0.6}^{\text{Ga}}$, and $C^{H_3}=C_{2,0.6}^{\text{Cl}}$; and
      \item\label{item:CC:case3:iv} $C^{H_1}=C_{2,0.65}^{\text{Cl}}$, $C^{H_2}=C_{2,0.75}^{\text{G}}$, and $C^{H_3}=C_{2,0.33}^{\text{Ga}}$,
    \end{enumerate}
    Scatter plots of the CCs corresponding to~\ref{item:CC:case3:i}--\ref{item:CC:case3:iv} are displayed in Figure~\ref{fig:CC:diff:linkings}.%
    \begin{figure}
      \centering
      \includegraphics[width=0.48\textwidth]{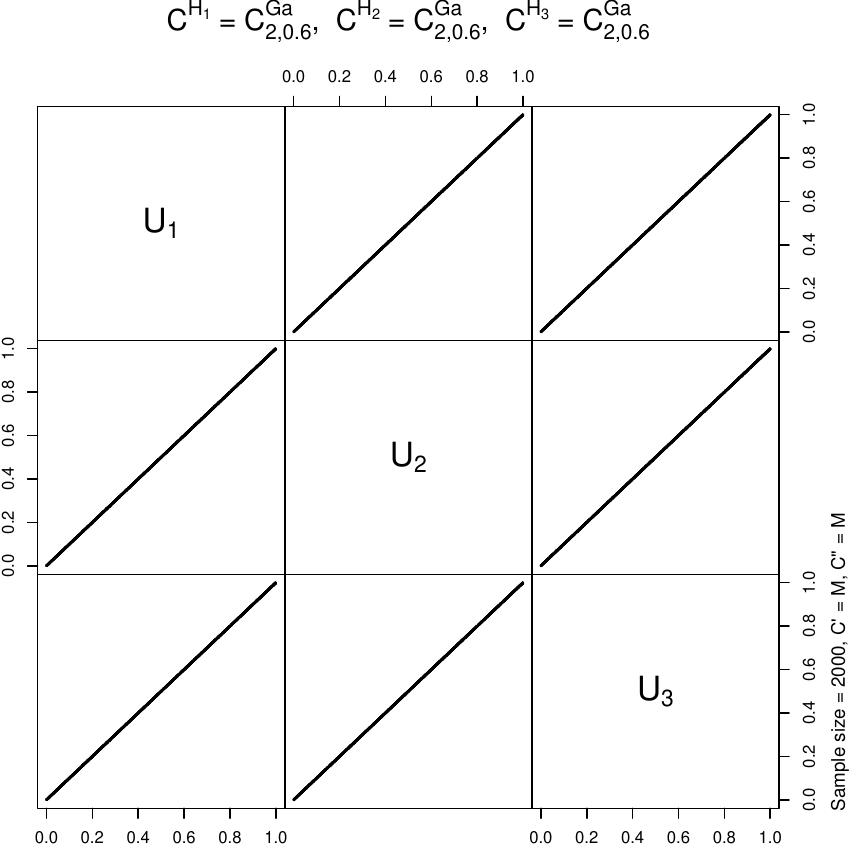}\hfill
      \includegraphics[width=0.48\textwidth]{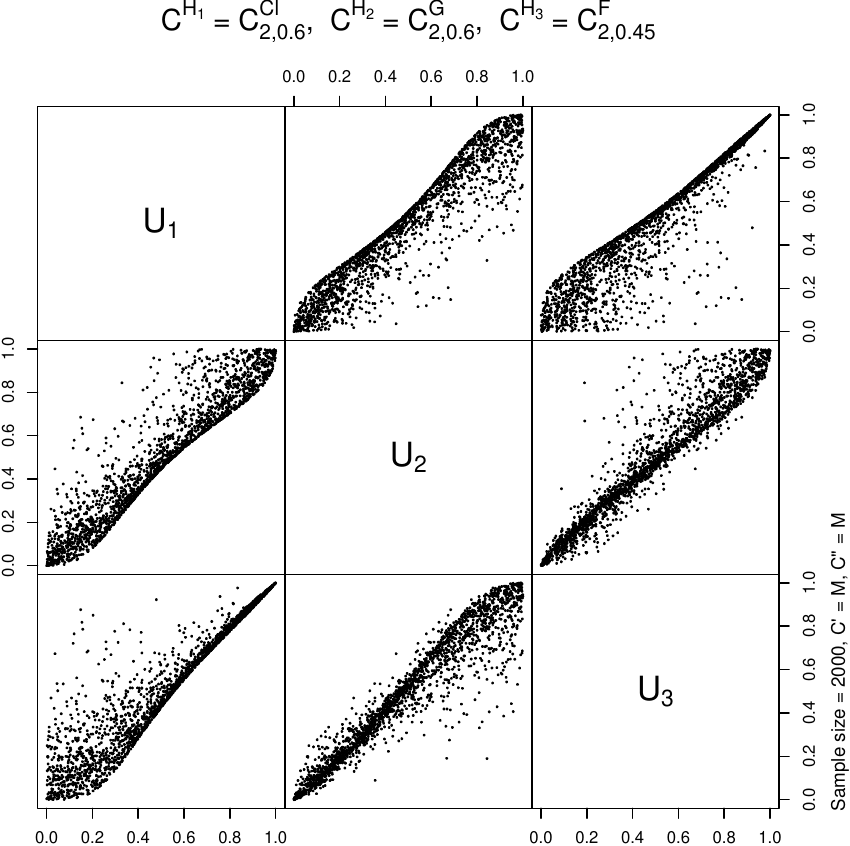}\\[2mm]
      \vspace{3mm}
      \includegraphics[width=0.48\textwidth]{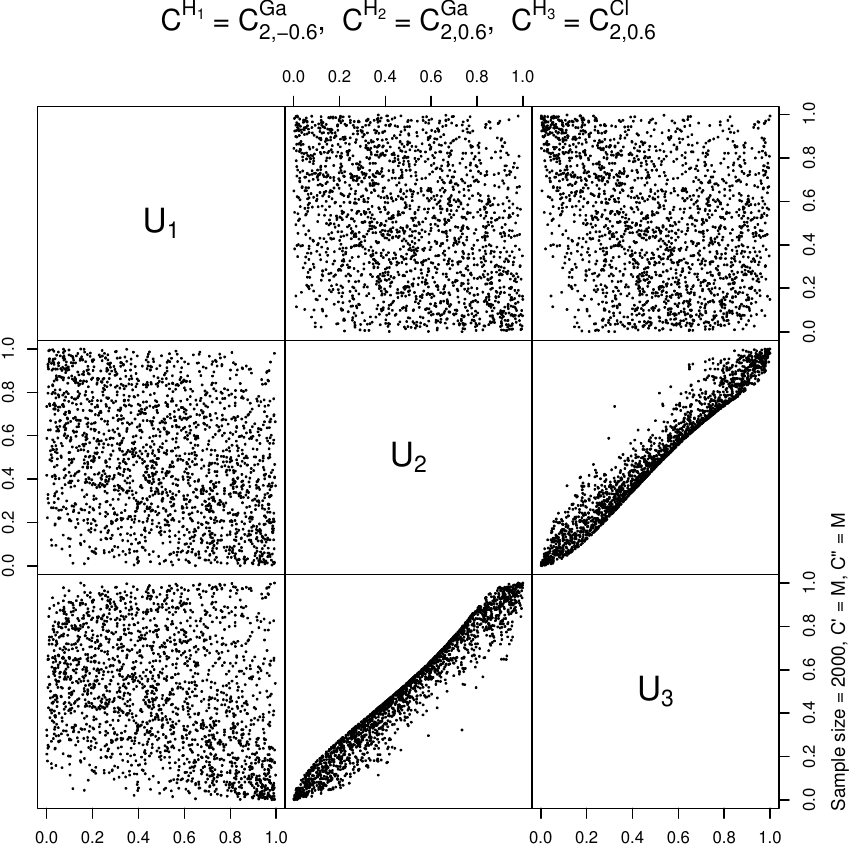}\hfill
      \includegraphics[width=0.48\textwidth]{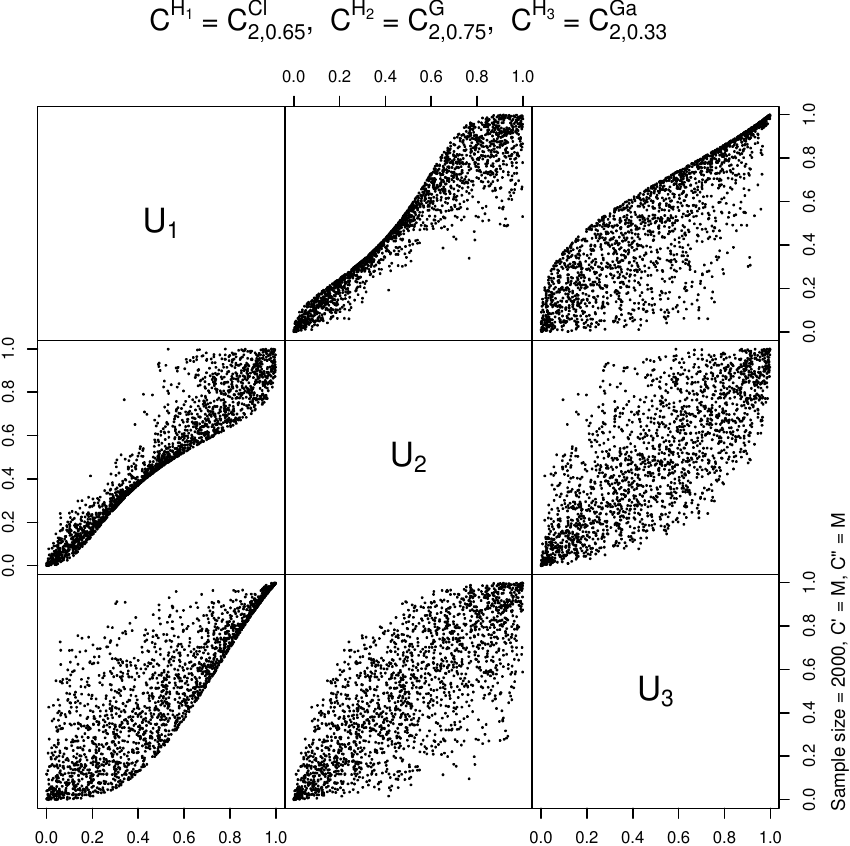}
      \caption{Simulated samples of trivariate CCs $C^{\text{C}}$ corresponding to
        Example~\ref{eg:CC:sample}~\ref{item:CC:case3}, where $C'=C''=M$,
        $I_j=\{j\}$, $j=1,2,3$, and the linking copulas \ref{item:CC:case3:i}
        $C^{H_j}=C_{2,0.8}^{\text{Ga}}$, $j=1,2,3$ (top-left); \ref{item:CC:case3:ii}
        $C^{H_1}=C_{2,0.6}^{\text{Cl}}$, $C^{H_2}=C_{2,0.6}^{\text{G}}$, and
        $C^{H_3}=C_{2,0.45}^{\text{F}}$ (top-right); \ref{item:CC:case3:iii}
        $C^{H_1}=C_{2,-0.6}^{\text{Ga}}$, $C^{H_2}=C_{2,0.6}^{\text{Ga}}$, and
        $C^{H_3}=C_{2,0.6}^{\text{Cl}}$ (bottom-left); and \ref{item:CC:case3:iv}
        $C^{H_1}=C_{2,0.65}^{\text{Cl}}$, $C^{H_2}=C_{2,0.75}^{\text{G}}$, and
        $C^{H_3}=C_{2,0.33}^{\text{Ga}}$ (bottom-right).}
      \label{fig:CC:diff:linkings}
    \end{figure}

  \item\label{item:CC:case4} \emph{Asymmetry solely from index sets.}
    Let $C'=C_{3,0.80}^{\text{F}}$. Consider $d''=10$, $C''=C^{\text{Cl}}_{10, 0.35}$, and
    linking copulas $C^{H_j}=C^{\text{Cl}}_{|I_j|+1, 0.35}$, $j=1,2,3$, for the following
    choices of index sets $I_1,I_2,I_3$:
    \begin{enumerate}[label=(\roman*), labelwidth=\widthof{(iii)}]
      \item\label{item:CC:case4:part} Partition: $I_1=\{1,\dots,6\}$, $I_2=\{7,8,9\}$, $I_3=\{10\}$;
      \item\label{item:CC:case4:equal} Equal: $I_1=I_2=I_3=\{1,\dots,10\}$;
      \item\label{item:CC:case4:mon} Monotone: $I_1=\{1\}$, $I_2=\{1,\dots,5\}$, $I_3=\{1,\dots,10\}$; and
      \item\label{item:CC:case4:sw} Moving window: $I_1=\{1,\dots,7\}$, $I_2=\{4,\dots,10\}$,
      $I_3=\{7,\dots,10,1,2,3\}$.
    \end{enumerate}
    Scatter plots of the CCs corresponding
    to~\ref{item:CC:case4:part}--\ref{item:CC:case4:sw} are displayed in
    Figure~~\ref{fig:CC:asymmetry:index}.%
    \begin{figure}
      \centering
      \includegraphics[width=0.48\textwidth]{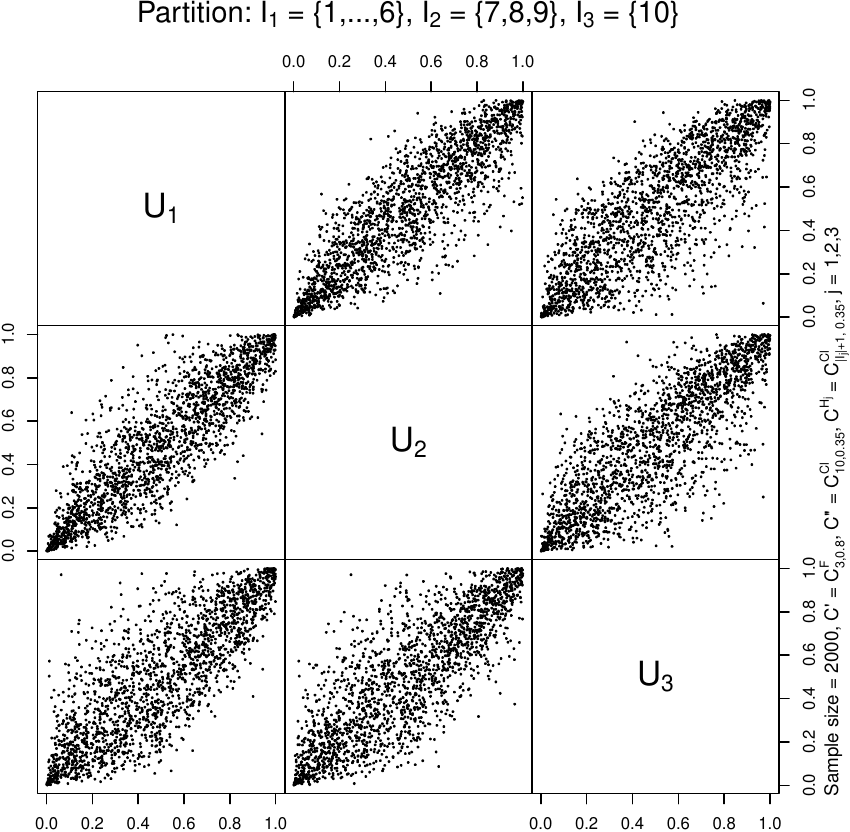}\hfill
      \includegraphics[width=0.48\textwidth]{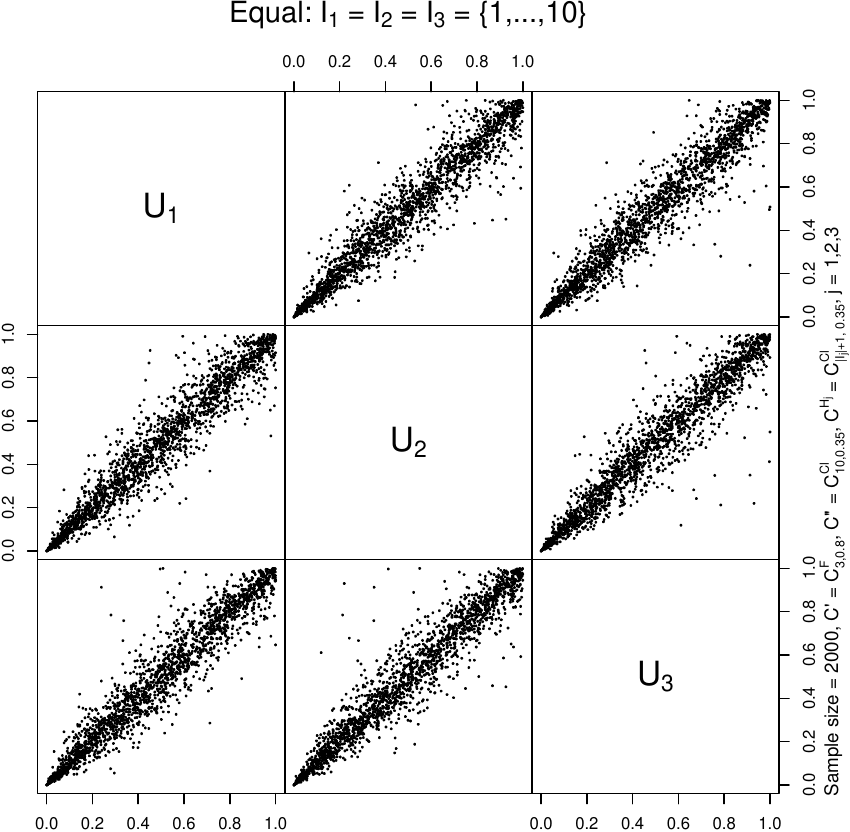}\\[2mm]
      \vspace{3mm}
      \includegraphics[width=0.48\textwidth]{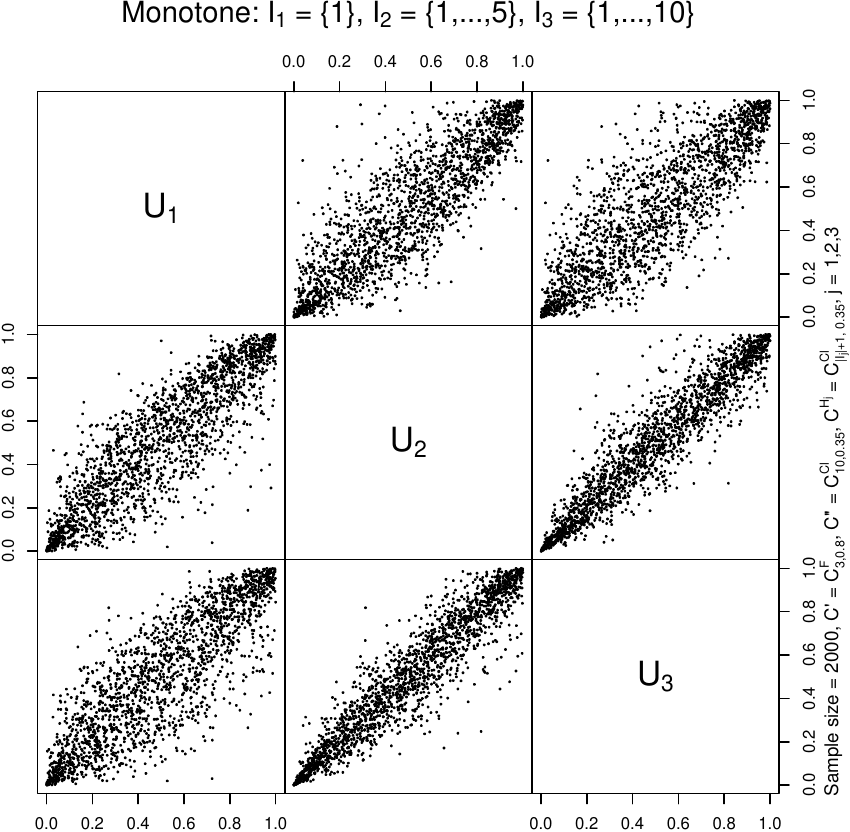}\hfill
      \includegraphics[width=0.48\textwidth]{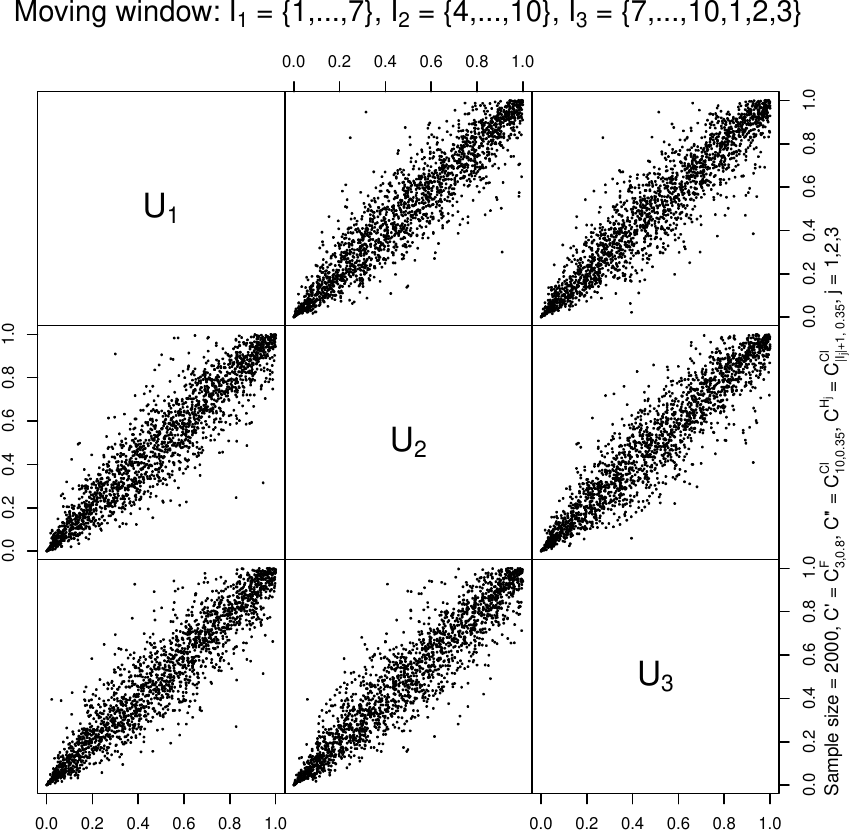}
      \caption{Simulated samples of trivariate CCs $C^{\text{C}}$ corresponding to
        Example~\ref{eg:CC:sample}~\ref{item:CC:case4}, where $C'=C_{3,0.8}^{\text{F}}$,
        $d''=10$, $C''=C^{\text{Cl}}_{10, 0.35}$, and linking copulas $C^{H_j}=C^{\text{Cl}}_{|I_j|+1, 0.35}$, $j=1,2,3$,
        for the index sets
        \ref{item:CC:case4:part} $I_1=\{1,\dots,6\}$, $I_2=\{7,8,9\}$, $I_3=\{10\}$ (top-left);
        \ref{item:CC:case4:equal} $I_1=I_2=I_3=\{1,\dots,10\}$ (top-right);
        \ref{item:CC:case4:mon} $I_1=\{1\}$, $I_2=\{1,\dots,5\}$, $I_3=\{1,\dots,10\}$ (bottom-left); and
        \ref{item:CC:case4:sw} $I_1=\{1,\dots,7\}$, $I_2=\{4,\dots,10\}$, $I_3=\{7,\dots,10,1,2,3\}$ (bottom-right).}
      \label{fig:CC:asymmetry:index}
    \end{figure}
  \end{enumerate}

  Let us now interpret the generated samples. First, the concordance of the pairwise margins of
  the CCs considered ranges from comonotonicity (Figure~\ref{fig:CC:diff:linkings}, top-left, all pairs) to
  near independence (Figure~\ref{fig:CC:inner:copula}, top-right, pair
  $(U_2,U_3)$), and to negative association (Figure~\ref{fig:CC:outer:copula},
  bottom-left, pair $(U_1,U_3)$). Second, CCs can produce a rich
  variety of patterns in the tails. Some pairs display upper tail clustering
  (Figure~\ref{fig:CC:inner:copula}, top-right, pair $(U_1,U_2)$) and some show
  lower tail clustering (Figure~\ref{fig:CC:asymmetry:index}, top-right, all
  pairs), and the tail clustering is frequently asymmetric about the main
  diagonal (Figure~\ref{fig:CC:diff:linkings}, bottom-right, pair $(U_1,U_3)$,
  and Figure~\ref{fig:CC:inner:copula}, top-right, pair $(U_1,U_2)$),
  illustrating that the tail behavior is determined jointly by choices of $C'$,
  $C''$, linking functions and the index sets. Third, non-exchangeability is a
  common feature. It can arise from heterogeneous linking functions
  (Figures~\ref{fig:CC:inner:copula} and~\ref{fig:CC:diff:linkings}).
  And it can result solely from the structure of the index sets alone: Even when
  $C'$, $C''$ are exchangeable and all $C^{H_j}$ are equal, a
  non-exchangeable choice of the conditioning sets $I_j$ tilts the scatter
  clouds and shifts the tail clustering away from the diagonal
  (Figure~\ref{fig:CC:asymmetry:index}). The asymmetry is most clearly visible in
  the bottom-left panel of Figure~\ref{fig:CC:asymmetry:index}, where the lower tail clustering of the pair $(U_1,U_3)$
  is markedly off-diagonal; in the top-left panel of
  Figure~\ref{fig:CC:asymmetry:index} the effect is more subtle. By contrast,
  the top-right and bottom-right panels of Figure~\ref{fig:CC:asymmetry:index}
  show scatter plots that are visually indistinguishable from exchangeability,
  hinting at the fact that certain symmetric index-set structures can preserve
  exchangeability, a question we will examine formally
  in Proposition~\ref{prop:CC:property}~\ref{item:CC:exchangeable}.
\end{example}

Example~\ref{eg:CC:sample} demonstrates that CCs can generate a rich variety of
dependence structures, including comonotonicity, independence, negative
association, mixed tail behaviors and asymmetric patterns. The tail copula
formula~\eqref{eq:simp:tail:cop}, and direct calculations for cases where tail
scaling fails (see Example~\ref{ex:tail:compute}), explain many of the tail
clusterings observed in Example~\ref{eg:CC:sample}. When the linking functions
satisfy the tail scaling condition, the tail behavior of $C^{\text{C}}$ is
inherited from $C'$, modulated by the scaling functions
$h_{\text{l},1},\dots,h_{\text{l},d}$.  If, for some $j\in\{1,\dots,d\}$,
$C^{H_j}$ has a bivariate margin with positive tail dependence, the
corresponding $H_j$ fails the tail scaling condition, and the tail behavior of
$C^{\text{C}}$ can be dominated by $H_j$. To see how, consider
Example~\ref{eg:CC:sample}~\ref{item:CC:case2}: When $C'=M$, some pairs do not
display lower tail clustering (for example, $(U_1,U_2)$ in
case~\ref{item:CC:case2:iv} because $(U_1,U_2)$ is linked via the Clayton copula
$C^{H_1}= C_{2,0.75}^{\text{Cl}}$ (lower tail dependent and therefore lower tail
scaling fails) and the Gumbel copula $C^{H_2}= C_{2,0.35}^{\text{G}}$ (upper
tail dependent and therefore upper tail scaling fails), or even display negative
concordance (for example, pair $(U_1,U_3)$ in
Example~\ref{eg:CC:sample}~\ref{item:CC:case2}~\ref{item:CC:case2:i}) because
the linking copula for $U_3$ is $C^{H_3}=C_{2,-0.5}^{\text{Ga}}$. In
Example~\ref{eg:CC:sample}~\ref{item:CC:case4}, all component copulas are
Clayton and therefore share lower tail dependence. While the lower tail scaling
condition is violated, a direct calculation confirms that $C^{\text{C}}$
inherits non-zero lower tail dependence; see
Example~\ref{ex:tail:compute}~\ref{item:clayton:compute}. The off-diagonal
concentration observed in
Example~\ref{eg:CC:sample}~\ref{item:CC:case4}~\ref{item:CC:case4:mon} reflects
the fact that the index sets $I_1=\{1\}$, $I_2= \{1,\dots,5\}$,
$I_3=\{1,\dots,10\}$ break symmetry, leading to an asymmetric lower tail copula
and an MTCM maximizer different from the diagonal.

\section{Closure under Gaussianity}\label{app:gaussianity}
In this section, we prove that CCs are closed under \emph{Gaussianity}, meaning
that if $C'$, $C''$, and $C^{H_1},\dots,C^{H_d}$ are Gaussian copulas, so is the
resulting CC, with correlation matrix admitting an explicit, interpretable
decomposition.

\begin{proposition}[Closure under Gaussianity]\label{prop:closure:gauss}
  Let $C'$ be a $d$-dimensional Gaussian copula with correlation matrix $P'$,
  and let $C''$ be a $d''$-dimensional Gaussian copula with correlation matrix
  $P''$. For each $j=1,\dots,d$, let
  $\emptyset\neq I_j\subseteq\{1,\dots,d''\}$ and $\ell_j = |I_j|$. Denote by
  $P''_{I_j}$ the $\ell_j\times \ell_j$ submatrix of $P''$ formed by the rows
  and columns with indices in $I_j$. For each $j=1,\dots,d$, consider a vector
  $\bm{\rho}_j\in[-1,1]^{\ell_j}$ and assume that the $(\ell_j+1)\times(\ell_j+1)$
  matrix %
    \begin{align*}
        P^{H_j}\coloneq\begin{pmatrix}
        1 & \bm{\rho}_j^\top\\
        \bm{\rho}_j    & P_{I_j}''
        \end{pmatrix}
    \end{align*}
    is positive definite. Let $C^{H_j}$ be the Gaussian copula with correlation matrix $P^{H_j}$,
    and let the linking function $H_j$ be the conditional copula of $C^{H_j}$ given the last $|I_j|$ margins,
    that is
    \begin{align*}
        H_j(u_j,\bm{u}_{I_j}'') = \Phi\Biggl(\frac{\Phi^{-1}(u_j)-\bm{\rho}_j^\top P_{I_j}''^{\,-1}
        \Phi^{-1}(\bm{u}_{I_j}'')}{\sigma_j}\Biggr),
        \quad u_j\in[0,1],\ \bm{u}_{I_j}''\in[0,1]^{\ell_j},
    \end{align*}
    where $\sigma_j\coloneq\sqrt{1-\bm{\rho}_j^\top P_{I_j}''^{\,-1} \bm{\rho}_j}$
    and $\Phi(\cdot)$ denotes the univariate standard normal distribution function
    with corresponding quantile function $\Phi^{-1}$ (applied componentwise to
    $\bm{u}_{I_j}''$). Then $C^{\text{C}} = C'' \circ_{\bm H}C'$ is a
    $d$-dimensional Gaussian copula with correlation matrix
    $P=(P_{j_1,j_2})_{j_1,j_2=1}^d$ satisfying
    \begin{align}
        P_{j_1,j_2}=\begin{cases}
            \sigma_{j_1}\sigma_{j_2} P'_{j_1,j_2}+\bm{\rho}_{j_1}^\top P_{I_{j_1}}''^{\,-1}
        P''_{I_{j_1},I_{j_2}}P_{I_{j_2}}''^{\,-1}\bm{\rho}_{j_2}, & j_1\neq j_2,\\
        1, & j_1=j_2,
        \end{cases}\label{eq:cor:matrix}
    \end{align}
    where $P''_{I_{j_1},I_{j_2}}$ denotes the $\ell_{j_1}\times \ell_{j_2}$ submatrix of $P''$
    formed by the rows (columns) with indices in $I_{j_1}$ ($I_{j_2}$).
\end{proposition}

Formula~\eqref{eq:cor:matrix} decomposes the correlation $P_{j_1,j_2}$ of the $(j_1,j_2)$th margin of
$C^{\text{C}}$ into two sources. The first term $\sigma_{j_1}\sigma_{j_2}P'_{j_1,j_2}$ carries the
dependence within $C'$, but scaled by the factors $\sigma_{j_1}\sigma_{j_2}$. To interpret the second term
$\bm{\rho}_{j_1}^\top P_{I_{j_1}}''^{\,-1}P''_{I_{j_1},I_{j_2}}P_{I_{j_2}}''^{\,-1}\bm{\rho}_{j_2}$,
let $\bm{Z}'\sim\N_d(\bm{0},P')$ and $\bm{Z}''\sim\N_{d''}(\bm{0},P'')$ be independent, and recall that
each linking function $H_j$ is derived from the normal random vector $(X_j,\bm{Z}_{I_j}'')\sim\N_{|I_j|+1}$
$(\bm{0},P^{H_j})$ with copula $C^{H_j}$ that couples the latent subvector $\bm{Z}_{I_j}''$ with an
additional standard normal random variable $X_j$ with correlations $\bm{\rho}_j=\cor(X_j,\bm{Z}_{I_j}'')$. By
\cite{fang2018symmetric}, $\bm{\rho}_j^\top P_{I_j}''^{\,-1}\bm{Z}_{I_j}''=\E(X_j\,|\,\bm{Z}_{I_j}'')$.
Consequently, the second term can be written as
\begin{align*}
    &\phantom{{}={}}\bm{\rho}_{j_1}^\top P_{I_{j_1}}''^{\,-1}P''_{I_{j_1},I_{j_2}}P_{I_{j_2}}''^{\,-1}\bm{\rho}_{j_2}
      =\bm{\rho}_{j_1}^\top P_{I_{j_1}}''^{\,-1} \cov(\bm{Z}_{I_{j_1}}'', \bm{Z}_{I_{j_2}}'') P_{I_{j_2}}''^{\,-1}\bm{\rho}_{j_2}\\
    &=\cov\bigl(\bm{\rho}_{j_1}^\top P_{I_{j_1}}''^{\,-1}\bm{Z}_{I_{j_1}}'', \bm{\rho}_{j_2}^\top P_{I_{j_2}}''^{\,-1}\bm{Z}_{I_{j_2}}''\bigr)=\cov\bigl(\E(X_{j_1}\,|\,\bm{Z}_{I_{j_1}}''),\E(X_{j_2}\,|\,\bm{Z}_{j_2}'')\bigr),
\end{align*}
which is precisely the covariance between the parts of $X_{j_1}$ and $X_{j_2}$ that
are explained by their selected latent subvectors in $C''$, weighted by the loadings $\bm{\rho}_{j_1}$
and $\bm{\rho}_{j_2}$.

For the auxiliary copula $C^{H_j}$ to exist and be nondegenerate, the correlation matrix $P^{H_j}$ must be
positive definite, that is $\bm{a}\T P^{H_j}\bm{a}>0$ for all $\bm{a}\in\IR^{|I_j|+1}\backslash\{\bm{0}\}$.
Since $P_{I_j}''$ is positive definite, $P^{H_j}$ being positive definite is equivalent to
$\det(P^{H_j})=\det(P_{I_j}'')(1-\bm{\rho}_j^\top P_{I_j}''^{\,-1}\bm{\rho}_j)=\det(P_{I_j}'')\sigma^2_j>0$,
where $\sigma^2_j\coloneq 1-\bm{\rho}_j^\top P_{I_j}''^{\,-1}\bm{\rho}_j$, that is,
\begin{align}
    \sigma_j^2=1-\bm{\rho}_j^\top P_{I_j}''^{\,-1}\bm{\rho}_j>0. \label{eq:gaussian:condition}
\end{align}
Stochastically, writing
$R_j^2\coloneq \bm{\rho}_j\T P_{I_j}''^{\,-1}\bm{\rho}_j$ for the squared
multiple correlation coefficient between $X_j$ and $Z_{I_j}''$,
\eqref{eq:gaussian:condition} becomes $\sigma_j^2=1-R_j^2>0$. Equivalently, the
latent variables $\bm{Z}_{I_j}''$ cannot perfectly linearly determine $X_j$. If
they were, then $X_j=\bm{a}^\top\bm{Z}_{I_j}''$ almost surely for some
$\bm{a}\in\IR^{|I_j|}$, so the matrix $P^{H_j}$ would be singular, and the
auxiliary Gaussian copula $C^{H_j}$ would be degenerate.
Condition~\eqref{eq:gaussian:condition} defines the open ellipsoid
$\{\bm{\rho}_j: R_j^2=\bm{\rho}_j\T P_{I_j}''^{\,-1}\bm{\rho}_j<1\}$ in
$\IR^{|I_j|}$ in which $\bm{\rho}_j$ can be chosen. Moreover, if the latent
variables $\bm{Z}_{I_j}''$ are highly
correlated, %
$P_{I_j}''^{\,-1}$ has large eigenvalues, and hence only small loadings
$\bm{\rho}_j$ are allowed in those directions. Consequently, $\sigma_j$ becomes
small even with moderate loadings $\bm{\rho}_j$, and the contribution
$\sigma_{j_1}\sigma_{j_2}P_{j_1,j_2}'$ from $C'$ is heavily
attenuated. %
In such situations the overall dependence is largely driven by $C''$, the index
sets $I_j$, and loading vectors $\bm{\rho}_j$, while the copula $C'$ serves as a
minor adjustment. Hence, condition~\eqref{eq:gaussian:condition} not only
guarantees the validity of a Gaussian CC but also controls the weight of two
dependence sources in~\eqref{eq:cor:matrix}, namely the source inherited from
$C'$ (through the first summand $\sigma_{j_1}\sigma_{j_2}P_{j_1,j_2}'$) and the
source inherited from $C''$ (through $I_{j_1}$, $I_{j_2}$, and the loadings
$\bm{\rho}_{j_1}$, $\bm{\rho}_{j_2}$ in the second summand). Note that
Proposition~\ref{prop:closure:gauss} does not extend to the case where $C'$,
$C''$, or $C^{H_1},\dots,C^{H_d}$ are $t$ or more general elliptical copulas,
since linear combinations of independent elliptically distributed
random variables are not generally elliptical
anymore. %

\section{Proofs}

\begin{proof}[Proof of Lemma~\ref{lem:link:cont}]
  By Definition~\ref{def:linking}~\ref{def:linking:A1},
  $u_j\mapsto H_j(u_j,\bm{u}_{I_j}'')$ is increasing on $[0,1]$ for every
  $\bm{u}_{I_j}''\in[0,1]^{|I_j|}$. Hence, pointwise, for every $u_j\in[0,1)$,
  $H_j(u_j,\bm{U}_{I_j}'')\le H_j(u_j+,\bm{U}_{I_j}'')$. By the monotone
  convergence theorem,
  $\lim_{t\to u_j+}\E(H_j(t,\bm{U}_{I_j}''))=\E(\lim_{t\to
    u_j+}H_j(t,\bm{U}_{I_j}''))=\E(H_j(u_j+,\bm{U}_{I_j}''))$.  By
  Definition~\ref{def:linking}~\ref{def:linking:A2},
  $\E(H_j(u_j,\bm{U}_{I_j}''))=u_j$, $u_j\in[0,1]$, hence
  $\E(H_j(u_j+,$ $\bm{U}_{I_j}''))=\lim_{t\to u_j+}t=u_j$, $u_j\in[0,1)$, and thus,
  again by Definition~\ref{def:linking}~\ref{def:linking:A2}, we have
  $0\le\E(H_j(u_j+,\bm{U}_{I_j}'')-H_j(u_j,\bm{U}_{I_j}''))=u_j-\E(H_j(u_j,\bm{U}_{I_j}''))=0$, $u_j\in[0,1)$,
  so $H_j(u_j+,\bm{U}_{I_j}'')=H_j(u_j,\bm{U}_{I_j}'')$ almost surely, for every $u_j\in[0,1)$.
  Similarly, $H_j(u_j-,\bm{U}_{I_j}'')=H_j(u_j,\bm{U}_{I_j}'')$ almost surely,
  for every $u_j\in(0,1]$. Hence, for every $u_j\in(0,1)$, $H_j(\cdot;\bm{U}_{I_j}'')$ is continuous in $u_j$ almost surely.
\end{proof}

\begin{proof}[Proof of Theorem~\ref{thm:CC:sto}]
  \mbox{}
  \begin{enumerate}
  \item Let $\bm{0}\le\bm{a}\le\bm{b}\le\bm{1}$. By linearity of the expectation operator,
    the $C^{\text{C}}$-volume over the hyperrectangle $(\bm{a},\bm{b}]$ is
    \begin{align*}
      \Delta_{(\bm{a},\bm{b}]}C^{\text{C}}&=\sum_{\bm{i}\in\{0,1\}^d}(-1)^{\sum_{j=1}^d i_j}
                            C^{\text{C}}(a_1^{i_1}b_1^{1-i_1},\dots,a_d^{i_d}b_d^{1-i_d})\\
                          &=\sum_{\bm{i}\in\{0,1\}^d}(-1)^{\sum_{j=1}^d i_j}
                            \E_{\bm{U}''}\bigl(C'(H_1(a_1^{i_1}b_1^{1-i_1},\bm{U}_{I_1}''),\dots,
                            H_d(a_d^{i_d}b_d^{1-i_d},\bm{U}_{I_d}''))\bigr)\\
                          &=\E_{\bm{U}''}\biggl(\,\sum_{\bm{i}\in\{0,1\}^d}(-1)^{\sum_{j=1}^d i_j}
                            C'(H_1(a_1^{i_1}b_1^{1-i_1},\bm{U}_{I_1}''),\dots,
                            H_d(a_d^{i_d}b_d^{1-i_d},\bm{U}_{I_d}''))\biggr)\\
                          &=\E_{\bm{U}''}(\Delta_{\prod_{j=1}^d(H_j(a_j,\bm{U}_{I_j}''),H_j(b_j,\bm{U}_{I_j}'')]}C').
    \end{align*}
  \item For $j=1,\dots,d$, since $H_j$ is a linking function, we have by
    definition that $\ran(H_j)\subseteq[0,1]$ and
    $\E(H_j(u_j,\bm{U}_{I_j}''))=u_j$, $u_j\in[0,1]$, which implies that
    $H_j(0,\bm{U}_{I_j}'')=0$ and $H_j(1,\bm{U}_{I_j}'')=1$ almost
    surely; e.g.\ for $u_j=1$ via $0\le \E(1-H_j(1,\bm{U}_{I_j}''))=1-1=0$.
    Since $C'$ is a grounded distribution function on $[0,1]^d$, we have
    for any $j=1,\dots,d$ that
    \begin{align*}
      C^{\text{C}}(\bm{u}_{j\leftarrow 0}) &=\E_{\bm{U}''}\bigl(C'(H_1(u_1,\bm{U}_{I_1}''),\dots,H_{j-1}(u_{j-1},\bm{U}_{I_{j-1}}''),H_j(0,\bm{U}_{I_j}''),\\ %
      &\phantom{{}=\E_{\bm{U}''}\bigl(C'(} H_{j+1}(u_{j+1},\bm{U}_{I_{j+1}}'')\dots, H_d(u_d,\bm{U}_{I_d}'')) \bigr)\\
      &=\E_{\bm{U}''}(0)=0, %
    \end{align*}
    so $C^{\text{C}}$ is grounded.  And because $C'$ satisfies the MUM condition
    $\E\bigl(C'(\bm{1},H_j(u_j,\bm{U}_{I_j}''),\bm{1})\bigr)$ $=u_j$,
    $u_j\in[0,1]$, $j=1,\dots,d$, we have for any $j=1,\dots,d$ that
    \begin{align*}
      C^{\text{C}}(\bm{1}_{j\leftarrow u_j}) &=\E_{\bm{U}''}\bigl(C'(H_1(1,\bm{U}_{I_1}''),\dots,H_{j-1}(1,\bm{U}_{I_{j-1}}''),H_j(u_j,\bm{U}_{I_j}''),\\ %
                                             &\phantom{{}=\E_{\bm{U}''}\bigl(C'(} H_{j+1}(1,\bm{U}_{I_{j+1}}'')\dots, H_d(1,\bm{U}_{I_d}'')) \bigr)\\
      &=\E_{\bm{U}''}\bigl(C'(\bm{1},H_j(u_j,\bm{U}_{I_j}''),\bm{1})\bigr) = u_j,\quad u_j\in[0,1], %
    \end{align*}
    so $C^{\text{C}}$ has $\U(0,1)$ margins. By~\ref{thm:CC:sto:vol}, the fact that $C'$ is $d$-increasing,
    and monotonicity of the expectation operator, we have for any $\bm{0}\le\bm{a}\le\bm{b}\le\bm{1}$ that
    \begin{align*}
      \Delta_{(\bm{a},\bm{b}]}C^{\text{C}}=\E_{\bm{U}''}(\Delta_{\prod_{j=1}^d(H_j(a_j,\bm{U}_{I_j}''),H_j(b_j,\bm{U}_{I_j}'')]}C')\ge 0,
    \end{align*}
    so $C^{\text{C}}$ is $d$-increasing. Taken together, $C^{\text{C}}$ is a copula.

  \item
    By Lemma~\ref{lem:link:cont}, %
    \cite[Proposition~1~(5)]{embrechtshofert2013c}, %
    and independence of $\bm{U}'$ and $\bm{U}''$, %
    we have
    \begin{align*}
      &\phantom{{}={}}\P(H_1^{-1}(U_1',\bm{U}_{I_1}'')\le u_1,\dots, H_d^{-1}(U_d',\bm{U}_{I_d}'')\le u_d)\\
      &=\E_{\bm{U}''}(\P(H_1^{-1}(U_1',\bm{U}_{I_1}'')\le u_1,\dots, H_d^{-1}(U_d',\bm{U}_{I_d}'')\le u_d\,|\,\bm{U}''))\\
      &=\E_{\bm{U}''}(\P(U_1'\le H_1(u_1,\bm{U}_{I_1}''),\dots, U_d'\le H_d(u_d,\bm{U}_{I_d}'')\,|\,\bm{U}''))\\
      &=\E\bigl(C'(H_1(u_1,\bm{U}_{I_1}''),\dots,H_d(u_d,\bm{U}_{I_d}'')) \bigr) = C''\circ_{\bm{H}}C'(\bm{u})=C^{\text{C}}(\bm{u}), \quad\bm{u}\in[0,1]^d. %
    \end{align*}

  \item By Lemma~\ref{lem:link:cont}, %
    \cite[Proposition~1~(5)]{embrechtshofert2013c}, %
    and independence of $\bm{U}'$ and $\bm{U}''$,
    for $C''$-almost every $\bm{u}''\in[0,1]^{d''}$,
    the conditional distribution function of $\bm{U}\,|\,\bm{U}''=\bm{u}''$ is
    \begin{align*}
      F_{\bm{U}|\bm{U}''}(\bm{u}\,|\,\bm{u}'')&=\P(H_1^{-1}(U_1',\bm{U}_{I_1}'')\le u_1,\dots, H_d^{-1}(U_d',\bm{U}_{I_d}'')\le u_d\,|\, \bm{U}''=\bm{u}'')\\
                                              &=\P(U_1'\le H_1(u_1,\bm{U}_{I_1}''),\dots,U_d'\le H_d(u_d,\bm{U}_{I_d}'') \,|\, \bm{U}''=\bm{u}'')\\
                                              &=C'(\bm{H}(\bm{u},\bm{u}'')), \quad \bm{u}\in[0,1]^d, %
    \end{align*}
    where $\bm{H}(\bm{u},\bm{u}'')=(H_1(u_1,\bm{u}_{I_1}''),\dots,H_d(u_d,\bm{u}_{I_d}''))$.
    Since, by assumption, $C'$ is absolutely continuous with density $c'$ and, for $C''$-almost every $\bm{u}''$,
    the map $u_j\mapsto H_j(u_j, \bm{u}_{I_j}'')$ is absolutely continuous, the chain rule implies that
    \begin{align*}
      \frac{\partial^d}{\partial u_d\cdots\partial u_1} F_{\bm{U}|\bm{U}''}(\bm{u}\,|\,\bm{u}'')
      =c'(\bm{H}(\bm{u},\bm{u}''))\prod_{j=1}^d\D_1H_j(u_j,\bm{u}_{I_j}'').
    \end{align*}
    For every Borel set $A\subseteq(0,1)^d$, Tonelli's theorem implies that
    \begin{align*}
      \P(\bm{U}\in A)&=\E_{\bm{U}''}(\P(\bm{U}\in A\,|\,\bm{U}''))=\int_{[0,1]^{d''}}\!\int_A\frac{\partial^d}{\partial u_d\cdots\partial u_1} F_{\bm{U}|\bm{U}''}(\bm{u}\,|\,\bm{u}'')\,\rd \bm{u}\,\rd C''(\bm{u''})\\
                     &=\int_{[0,1]^{d''}}\!\int_A
                       c'(\bm{H}(\bm{u},\bm{u}''))\prod_{j=1}^d\D_1H_j(u_j,\bm{u}_{I_j}'')\,\rd \bm{u}\,\rd C''(\bm{u''})\\
                     &=\int_A\biggl(\int_{[0,1]^{d''}}c'(\bm{H}(\bm{u},\bm{u}''))\prod_{j=1}^d\D_1H_j(u_j,\bm{u}_{I_j}'')\,\rd C''(\bm{u''})\biggr)\,\rd \bm{u}=\int_A c^{\text{C}}(\bm{u})\,\rd \bm{u},
    \end{align*}
    which identifies the integrand $c^{\text{C}}(\bm{u})\coloneq\E\bigl(c'(\bm{H}(\bm{u},\bm{U}'')) \prod_{j=1}^d\D_1 H_j(u_j,\bm{U}_{I_j}'')\bigr)$ as density of $C^{\text{C}}$ on $(0,1)^d$. \qedhere
  \end{enumerate}
\end{proof}

\begin{proof}[Proof of Proposition~\ref{prop:CC:reflect}]
  \mbox{}
    \begin{enumerate}
    \item For $j\notin J$, $H_{J,j}=H_j$ is a linking function. Now let $j\in J$. Since $H_j$ is increasing in its first argument, $0\le u_1\le u_2\le 1$ implies that $1-u_1\ge1-u_2$, so $H_j(1-u_1,\bm{u}_{I_j}'')\ge$ $H_j(1-u_2,\bm{u}_{I_j}'')$, $\bm{u}_{I_j}''\in[0,1]^{|I_j|}$, and therefore $\check{H}_j(u_1,\bm{u}_{I_j}'')\le$
      $\check{H}_j(u_2, \bm{u}_{I_j}'')$.
      Hence $\check{H}_j$ is increasing in its first argument.
      Since $H_j$ is a linking function,
      $\E_{\bm{U}''}(\check{H}_j(u_j,\bm{U}_{I_j}''))=1-\E_{\bm{U}''}(H_j(1-u_j,\bm{U}_{I_j}''))=1-(1-u_j)=u_j$, $u_j\in[0,1]$.
      Hence $\check{H}_j$, $j=1,\dots,d$, are linking functions and thus,
      by definition, each $H_{J,j}$ and therefore $\bm{H}_J$ is.

    \item By definition, the $J$-reflection of $\bm{U}\sim C^{\text{C}}$ is
      $\check{\bm{U}}_J\sim \check{C}^{\text{C}}_J$. Hence,
      by conditioning, Theorem~\ref{thm:CC:sto}~\ref{thm:CC:sto:sr},
      and Lemma~\ref{lem:link:cont}, we have
      \begin{align*}
        \check{C}^{\text{C}}_J(\bm{u})&=\P(U_1^{1-\I_J(1)}(1-U_1)^{\I_J(1)}\le u_1,\dots,U_d^{1-\I_J(d)}(1-U_d)^{\I_J(d)}\le u_d)\\
                                      &=\P(U_j\le u_j, \ j\notin J; \ U_j\ge1-u_j, \ j\in J)\\
                                      &=\E(\P(U_j\le u_j, \ j\notin J; \ U_j\ge1-u_j, \ j\in J\,|\,\bm{U}''))\\
                                      &=\E(\P(H_j^{-1}(U_j',\bm{U}_{I_j}'')\le u_j, \ j\notin J; \ H_j^{-1}(U_j',\bm{U}_{I_j}'')\ge1-u_j, \ j\in J\,|\,\bm{U}''))\\
                                      &=\E(\P(U_j'\le H_j(u_j,\bm{U}_{I_j}''), \ j\notin J; \ U_j'\ge H_j(1-u_j,\bm{U}_{I_j}''), \ j\in J\,|\,\bm{U}''))\\
                                      &=\E(\P(U_j'\le H_j(u_j,\bm{U}_{I_j}''), \ j\notin J; \ 1-U_j'<\check{H}_j(u_j,\bm{U}_{I_j}''), \ j\in J\,|\,\bm{U}''))\\ %
                                      &=\E\bigl(\check{C}_J'(H_{J,1}(u_1,\bm{U}_{I_1}''),\dots,H_{J,d}(u_d,\bm{U}_{I_d}''))\bigr) = C''\circ_{\bm{H}_J}\check{C}_J'(\bm{u}),\quad \bm{u}\in[0,1]^d.
      \end{align*}
      The remaining part of the statement is clear.

    \item By~\ref{item:CC:reflect:is:link}, $\bm{H}_J$ is a vector of linking
      functions. By Theorem~\ref{thm:CC:sto}~\ref{thm:CC:sto:cop}, $C''\circ_{\bm{H}_J}\check{C}_J'$ is a copula.
      And by~\ref{item:CC:reflect:cop},
      $\check{C}^{\text{C}}_J=C''\circ_{\bm{H}_J}\check{C}_J'$, so $\check{C}^{\text{C}}_J$
      is a copula. By Theorem~\ref{thm:CC:sto}~\ref{thm:CC:sto:sr}, for independent
      $\check{\bm{U}}_J'\sim \check{C}_J'$ and $\bm{U}''\sim C''$, the random
      vector $\check{\bm{U}}_J$ as stated follows $C''\circ_{\bm{H}_J}\check{C}_J'=\check{C}^{\text{C}}_J$.\qedhere
    \end{enumerate}
\end{proof}

\begin{proof}[Proof of Proposition~\ref{prop:CC:property}]
  \mbox{}
    \begin{enumerate}
    \item It follows from~Definition~\ref{def:linking}~\ref{def:linking:A2},
      that the $j$th linking function, for $j\notin J$,
      satisfies $H_j(1,\bm{U}_{I_j}'')=1$ $C''$-almost surely.
      With $(\bm{u}_{J^c\leftarrow \bm{1}})_j=u_j^{\I_J(j)}$, we obtain
      \begin{align*}
        C''\circ_{\bm{H}}C'(\bm{u}_{J^c\leftarrow \bm{1}}) &= \E\bigl(C'(H_1(u_1^{\I_J(1)}, \bm{U}_{I_1}''),\dots, H_d(u_d^{\I_J(d)}, \bm{U}_{I_d}''))\bigr)\\ %
        &=\E\bigl(C_{J}'\bigl((H_j(u_j,\bm{U}_{I_j}''))_{j\in J}\bigr)\bigr)=C''\circ_{\bm{H}_{J}}C'_{J}(\bm{u}_{J}).
      \end{align*}
    \item Let $\bm{H}=(H_1,\dots,H_d)$ be arbitrary linking functions and $C''$ an arbitrary copula.
      Since $C'_1 \preceq C'_2$, linearity and monotonicity of the expectation operator implies that
      \begin{align*}
        &\mathrel{\phantom{=}}C''\circ_{\bm{H}}C'_2(\bm{u}) - C''\circ_{\bm{H}}C'_1(\bm{u})\\
        &=\E_{\bm{U}''}\bigl(C'_2(H_1(u_1,\bm{U}''_{I_1}),\dots,H_d(u_d,\bm{U}''_{I_d}))-C'_1(H_1(u_1,\bm{U}''_{I_1}),\dots,H_d(u_d,\bm{U}''_{I_d}))\bigr)\ge0
      \end{align*}
      for all $\bm{u}\in[0,1]^d$, and thus that $C''\circ_{\bm{H}} C'_1\preceq$
      $C''\circ_{\bm{H}} C'_2$.

    \item \begin{enumerate}[label=(\roman*), labelwidth=\widthof{(iii)}]
      \item Since $\bm{H}$ is a vector of linking functions for $C''_1$ and
        $C''_2$, and the MUM condition is satisfied for $C_1'$ under $C_1''$ and
        $C_2''$, both $C''_1\circ_{\bm H}C_1'$ and $C''_2\circ_{\bm H}C_1'$ are
        copulas. For any $\bm{u}\in[0,1]^d$, by linearity of the expectation operator
        with respect to the integrator, the MUM condition holds for $C''=\lambda C_1''+(1-\lambda)C_2''$ and we have
        \begin{align*}
          &\mathrel{\phantom{=}}(\lambda C''_1+(1-\lambda)C_2'')\circ_{\bm{H}}C_1'(\bm{u})\\
          &=\E_{\bm{U}''\sim (\lambda C''_1+(1-\lambda)C_2'')}\bigl(C_1'(H_1(u_1,\bm{U}''_{I_1}),
            \dots, H_d(u_d,\bm{U}''_{I_d}))\bigr)\\
          &=\lambda\E_{\bm{U}''\sim C''_1}\bigl(C_1'(H_1(u_1,\bm{U}''_{I_1}),
            \dots, H_d(u_d,\bm{U}''_{I_d}))\bigr)\\
          &\mathrel{\phantom{=}}+(1-\lambda)\E_{\bm{U}''\sim C''_2}\bigl(C_1'(H_1(u_1,\bm{U}''_{I_1}),
            \dots, H_d(u_d,\bm{U}''_{I_d}))\bigr)\\
          &=\lambda ((C''_1\circ_{\bm{H}}C_1')(\bm{u}))+ (1-\lambda)((C''_2\circ_{\bm{H}}C_1')(\bm{u})).
        \end{align*}

      \item The proof works similarly by linearity of the expectation operator
        with respect to the integrand.
      \end{enumerate}

    \item Fix $\bm{u}=(u_1,\dots,u_d)\in[0,1]^d$, a permutation
      $\pi$ of $\{1,\dots,d\}$, and write
      $\bm{u}_\pi=(u_{\pi(1)},\dots,$ $u_{\pi(d)})$. Let $\pi''$ be the permutation
      of $\{1,\dots,d''\}$ such that $I_{j}=\pi''(I_{\pi(j)})$,
      $j=1,\dots,d$. By exchangeability of $C''$, the permuted latent vector
      $\bm{U}''_{(\pi'')^{-1}}=(U''_{(\pi'')^{-1}(1)}, \dots,U_{(\pi'')^{-1}(d'')}'')$ satisfies $\bm{U}''_{(\pi'')^{-1}}\deq\bm{U}''$.
      Applying this property and then $(\bm{U}''_{(\pi'')^{-1}})_{I_j}=(U''_{(\pi'')^{-1}(k)})_{k\in I_j}=\bm{U}_{(\pi'')^{-1}(I_j)}''=\bm{U}_{I_{\pi(j)}}''$, %
      we obtain that
      \begin{align*}
        C^{\text{C}}(\bm{u}_{\pi})&=\E_{\bm{U}''}\bigl(C'(H(u_{\pi(1)},\bm{U}''_{I_1}),\dots, H(u_{\pi(d)},\bm{U}''_{I_d}))\bigr)\\ %
                                  &=\E_{\bm{U}''}\bigl(C'\bigl(H(u_{\pi(1)},(\bm{U}''_{(\pi'')^{-1}})_{I_1}),\dots, H(u_{\pi(d)},(\bm{U}''_{(\pi'')^{-1}})_{I_d}))\bigr)\\ %
                                  &=\E_{\bm{U}''}\bigl(C'\bigl(H(u_{\pi(1)},\bm{U}''_{I_{\pi(1)}}),\dots, H(u_{\pi(d)},\bm{U}''_{I_{\pi(d)}})\bigr)\bigr)\\ %
                                  &=\E_{\bm{U}''}\bigl(C'(H(u_1,\bm{U}''_{I_1}),\dots, H(u_d,\bm{U}''_{I_d}))\bigr)=C^{\text{C}}(\bm{u}),\quad \bm{u}\in[0,1]^d,
      \end{align*}
      where the second last equality follows because $C'$ is exchangeable.
      Since $\bm{u}$ and $\pi$ were arbitrary, $C^{\text{C}}$ is exchangeable.

    \item \begin{enumerate}[label=(\roman*), labelwidth=\widthof{(iii)}]
      \item If $H_j(u_j,\bm{u}_{I_j}'')=u_j$, $u_j\in[0,1]$, $j=1,\dots,d$, we obtain
        $(C''\circ_{\bm{H}}C')(\bm{u})=\E(C'(\bm{u}))=C'(\bm{u})$, $\bm{u}\in[0,1]^d$.
      \item If $d''=d$, $I_j=\{j\}$, $H_j(u_j,u_j'')=\I_{\{u_j''\le u_j\}}$, $j=1,\dots,d$, then
        groundedness of $C'$ and $C'(\bm{1})=1$ imply that
        $(C''\circ_{\bm{H}}C')(\bm{u})=\E(C'(\I_{\{U_1''\le u_1\}},\dots, \I_{\{U_d''\le u_d\}}))=1\cdot\P(U_1''\le u_1,\dots,U_d''\le u_d)=C''(\bm{u})$,
        $\bm{u}\in[0,1]^d$.
      \item If $d''=d$, $J\subseteq\{1,\dots,d\}$, %
        $I_j=\{j\}$, and $H_j(u_j,u_j'')=\begin{cases}
        \I_{\{u_j''> 1-u_j\}},& j\in J,\\
        \I_{\{u_j''\le u_j\}},& j\notin J,
        \end{cases}$,
        $u_j,u_j''\in[0,1]$, $j=1,\dots,d$, then, for $\bm{u}\in[0,1]^d$, since $C'$ is grounded and $C'(\bm{1})=1$,
        we have
        \begin{align*}
          (C''\circ_{\bm{H}_J}C')(\bm{u})&=\E\bigl(C'(H_1(u_1,U_1''),\dots,H_d(u_d,U_d''))\bigr)\\ %
                                         &=\E_{\bm U''}\biggl(\,\prod_{j\notin J}\I_{\{U_j''\le u_j\}}\prod_{j\in J}
                                           \I_{\{U_j''\ge 1-u_j\}}\biggr)\\
                                         &=1\cdot\P\bigl(U_j''\le u_j,\ j\notin J; \ 1-U_j''\le u_j,\ j\in J\bigr)\\
                                         &=\check{C}''_J(\bm{u}),\quad\bm{u}\in[0,1]^d.
        \end{align*}
    \end{enumerate}

  \item \begin{enumerate}[label=(\roman*), labelwidth=\widthof{(iii)}]
    \item If $I_1,\dots,I_d$ are pairwise disjoint, Definition~\ref{def:linking}~\ref{def:linking:A2} implies that $(\Pi\circ_{\bm{H}}\Pi)(\bm{u})=\E(\prod_{j=1}^d H_j(u_j,\bm{U}_{I_j}'')) = \prod_{j=1}^d \E(H_j(u_j,\bm{U}_{I_j}'')) = \prod_{j=1}^d u_j = \Pi(\bm{u})$, $\bm{u}\in[0,1]^d$.
    \item If $I_1=\dots=I_d=\{1,\dots,d''\}$ and $H_1=\dots=H_d=H$,
      we have $\bm{U}_{I_1}''=\cdots=\bm{U}_{I_d}''=\bm{U}''$. For $\bm{u}\in[0,1]^d$ and using the fact that $H$ is
      increasing in its first argument by Definition~\ref{def:linking}~\ref{def:linking:A1}, we have by Definition~\ref{def:linking}~\ref{def:linking:A2}
      that $(C''\circ_{\bm{H}}M)(\bm{u})=\E\bigl(M(H(u_1,\bm{U}''),\dots, H(u_d,\bm{U}''))\bigr)=\E\bigl(H(M(\bm{u}),\bm{U}'')\bigr)=M(\bm{u})$, $\bm{u}\in[0,1]^d$.
      For the second statement, if $d''=d$, $I_j=\{j\}$, $j=1,\dots,d$, and
      $H_j(u_j,u_j'')=\I_{\{u_j''\le u_j\}}$, $u_j,u_j''\in[0,1]$, then
      $(M\circ_{\bm{H}}C')(\bm{u})=\E(C'(\I_{\{U''\le u_1\}},\dots,\I_{\{U''\le u_d\}}))=1\cdot\P(U''\le u_1,\dots,U''\le u_d)=\P(U''\le\min\{u_1,\dots,u_d\})=M(\bm{u})$, $\bm{u}\in[0,1]^d$.
    \item If $d=d''=2$, $\{I_j\}=\{j\}$, $H_1=H_2=H$, and $H(u_j,u_j'')=1-H(1-u_j,1-u_j'')$, $j=1,2$, then,
      by Definition~\ref{def:linking}~\ref{def:linking:A1} and~\ref{def:linking:A2},
      \begin{align*}
        (W\circ_{\bm{H}}W)(u_1,u_2)&=\E(\max\{H(u_1,U'')+H(u_2,1-U'')-1,0\})\\
                                   &=\E(\max\{H(u_1,U'')-(1-H(u_2,1-U'')),0\})\\
                                   &=\E(\max\{H(u_1,U'')-H(1-u_2,U''),0\})\\ %
                                   &=\E\bigl( (H(u_1,U'')-H(1-u_2,U''))\I_{\{u_1+u_2-1\ge 0\}} \bigr)\\
                                   &=\E(H(u_1,U'')-H(1-u_2,U''))\I_{\{u_1+u_2-1\ge 0\}}\\
                                   &=(u_1+u_2-1)\I_{\{u_1+u_2-1\ge 0\}}=W(u_1,u_2),\quad u_1,u_2\in[0,1]. %
      \end{align*}
    \end{enumerate}

  \item \begin{enumerate}[label=(\roman*), labelwidth=\widthof{(iii)}]
    \item For $\bm{u}\in[0,1]^d$, linearity of the expectation operator and the triangle inequality imply that
      \begin{align*}
        &\phantom{{}={}}|(C''\circ_{\bm{H}}C_n')(\bm{u}) - (C''\circ_{\bm{H}}C')(\bm{u})|
          =\bigl|\E\bigl(C_n'(\bm{H}(\bm{u},\bm{U}'')) - C'(\bm{H}(\bm{u},\bm{U}''))\bigr) \bigr|\\
        &\le\E\bigl(\bigl|C_n'(\bm{H}(\bm{u},\bm{U}'')) - C'(\bm{H}(\bm{u},\bm{U}'')) \bigr|\bigr)
          \le\sup_{\tilde{\bm{u}}\in[0,1]^d}| C_n'(\tilde{\bm{u}})-C'(\tilde{\bm{u}})|, %
      \end{align*}
      hence
      \begin{align*}
        \lim_{n\to\infty}\sup_{\bm{u}\in[0,1]^d}|(C''\circ_{\bm{H}}C_n')(\bm{u}) - (C''\circ_{\bm{H}}C')(\bm{u})|\le \lim_{n\to\infty}\sup_{\tilde{\bm{u}}\in[0,1]^d}| C_n'(\tilde{\bm{u}})-C'(\tilde{\bm{u}})| = 0, %
      \end{align*}
      with the latter convergence to hold since $(C_n')_{n=1}^\infty$ converges uniformly to $C'$.
    \item For $n\in\IN$, let $\bm{U}_n\sim C_n''$, $\bm{U}\sim C''$,
      $g_n(\bm{u})\coloneq (C_n''\circ_{\bm{H}}C')(\bm{u})=\E\bigl(C'(\bm{H}(\bm{u},\bm{U}_n''))\bigr)$,
      and $g(\bm{u})\coloneq (C''\circ_{\bm{H}}C')(\bm{u})=\E\bigl(C'(\bm{H}(\bm{u},\bm{U}''))\bigr)$,
      $\bm{u}\in[0,1]^d$.  By the continuity assumption on the components of
      $\bm{H}$ and since $C'$ is a copula,
      $\bm{u}''\mapsto C'(\bm{H}(\bm{u},\bm{u}''))$ is bounded and continuous
      for all $\bm{u}\in[0,1]^d$ fixed. Since $C_n''\to
      C''$, %
      the portmanteau theorem implies that $g_n(\bm{u})\to g(\bm{u})$ pointwise
      for every $\bm{u}\in[0,1]^d$.
      Now fix $\eps>0$ and choose $m\in\IN$ such that $\frac{d}{m}<\frac{\eps}{2}$.
      Let $G_m\coloneq\{0,\frac{1}{m},\dots,1\}^d$.  Since $|G_m|<\infty$ and
      $g_n\to g$ pointwise, there exists $n_0\in\IN$ such that
      $|g_n(\bm{z})-g(\bm{z})|\le\frac{\eps}{2}$ for all $n\ge n_0$ and all
      $\bm{z}\in G_m$, hence
      $\Delta_{n,m}\coloneq \max_{\bm{z}\in
        G_m}|g_n(\bm{z})-g(\bm{z})|\le\frac{\eps}{2}$. Let $\bm{u}\in[0,1]^d$
      and choose $\bm{a}\le\bm{u}\le\bm{b}$ with
      $\max_{1\le j\le d}|b_j-a_j|\le\frac{1}{m}$. %
      Componentwise nondecreasingness of $g_n,g$ and the Lipschitz inequality
      (see \cite[Theorem~1.1.3]{hofert2010c}) imply that
      $g_n(\bm{u})-g(\bm{u})\le
      g_n(\bm{b})-g(\bm{u})=g_n(\bm{b})-g(\bm{b})+g(\bm{b})-g(\bm{u})\le
      \Delta_{n,m}+g(\bm{b})-g(\bm{u})\le \Delta_{n,m}+\sum_{j=1}^d (b_j-u_j)\le
      \Delta_{n,m}+\frac{d}{m}<\frac{\eps}{2}+\frac{\eps}{2}=\eps$. Similarly,
      $g(\bm{u})-g_n(\bm{u})<\eps$, so for every $\bm{u}\in[0,1]^d$, we have
      $|g_n(\bm{u})-g(\bm{u})|<\eps$ for all $n\ge n_0$. Hence
      $\sup_{\bm{u}\in[0,1]^d}|g_n(\bm{u})-g(\bm{u})|\to 0$ for $n\to \infty$
      and thus $g_n\to g$ uniformly.
    \item Let $\bm{U}''\sim C''$. The triangle inequality and Lipschitz inequality (see \cite[Theorem~1.1.3]{hofert2010c})
      imply that
      \begin{align*}
        &\mathrel{\phantom{=}}|C''\circ_{\bm{H}_n}C'(\bm{u})-C''\circ_{\bm{H}}C'(\bm{u})|\\
        &=\bigl|\E\bigl(C'(H_{n,1}(u_1,\bm{U}_{I_1}''), \dots, H_{n,d}(u_d,\bm{U}_{I_d}''))-C'(H_1(u_1,\bm{U}_{I_1}''),\dots,H_d(u_d,\bm{U}_{I_d}''))\bigr)\bigr|\\
        &\le\E\bigl(\bigl|C'(H_{n,1}(u_1,\bm{U}_{I_1}''),\dots,H_{n,d}(u_d,\bm{U}_{I_d}''))-
          C'(H_1(u_1,\bm{U}_{I_1}''),\dots,H_d(u_d,\bm{U}_{I_d}''))\bigr|\bigr)\\
        &\le \E\biggl(\,\sum_{j=1}^d|H_{n,j}(u_j,\bm{U}_{I_j}'')-H_j(u_j,\bm{U}_{I_j}'')|\biggr)
          =\sum_{j=1}^d\E\bigl(|H_{n,j}(u_j,\bm{U}_{I_j}'')-H_j(u_j,\bm{U}_{I_j}'')|\bigr)\\
          &=\sum_{j=1}^dD_{n,j}(u_j),\quad \bm{u}\in[0,1]^d.
      \end{align*}
      Uniform convergence of $(D_{n,j})_{n=1}^\infty$ to $0$ implies that $\sup_{\bm{u}\in[0,1]^d}|C''\circ_{\bm{H}_n}C'(\bm{u})- C''\circ_{\bm{H}}C'(\bm{u})|\le \sum_{j=1}^d\sup_{u_j\in[0,1]}D_{n,j}(u_j)\to 0$ ($n\to\infty$),
      so $C''\circ_{\bm{H}_n}C'$ converges to $C''\circ_{\bm{H}}C'$ uniformly.
      \qedhere
    \end{enumerate}
  \end{enumerate}
\end{proof}

\begin{proof}[Proof of Proposition~\ref{prop:CC:tail:dep}]
  Consider the lower tail copula of $C^{\text{C}}$; the upper one works similarly by considering the survival copula
  $\widehat{C^{\text{C}}}$ of $C^{\text{C}}$ and the reflected linking functions
  $\check{H}_j$. Fix $\bm{x}=(x_1,\dots,x_d)\in (0,\infty)^d$. For $t>0$, $j=1,\dots,d$, let
  $T_{t,j}(x_j,\bm{U}_{I_j}'')\coloneq H_j(tx_j,\bm{U}_{I_j}'') / (tx_j)$. Then
  \begin{align}
    \frac{C^{\text{C}}(t\bm{x})}{t}&=\frac{\E\bigl(C'(H_1(tx_1,\bm{U}_{I_1}''),\dots, H_d(t x_d,\bm{U}_{I_d}''))\bigr)}{t}\notag\\
                                   &=\E\biggl(\frac{C'(tx_1T_{t,1}(x_1,\bm{U}_{I_1}''),\dots, tx_dT_{t,d}(x_d,\bm{U}_{I_d}''))}{t}\biggr).\label{eq:t:expect:frac}
  \end{align}
  By assumption of lower tail scalingness and
  Remark~\ref{rem:tail:scaling}~\ref{rem:tail:scaling:L1},
  $H_j(u_j,\bm{U}_{I_j}'')/u_j
  \tmb[0ex][-0.2ex]{$L^1$}{\to}{$u_j\to0+$} h_{\text{l},j}(\bm{U}_{I_j}'')$,
  $j=1,\dots,d$.  Since $tx_j=u_j\to0$ as $t\to0+$, it follows that
  $T_{t,j}(x_j,\bm{U}_{I_j}'')
  \tmb[0ex][-0.2ex]{$L^1$}{\to}{$t\to0+$} h_{\text{l},j}(\bm{U}_{I_j}'')$,
  $j=1,\dots,d$. Therefore, $(T_{t,1}(x_1,\bm{U}_{I_1}''),\dots,
  T_{t,d}(x_d,\bm{U}_{I_d}''))\tmb{p}{\to}{$t\to0+$} (h_{\text{l},1}(\bm{U}_{I_1}''),\dots,
  h_{\text{l},d}(\bm{U}_{I_d}''))$.

  We now show that $\{T_{t,j}(x_j,\bm{U}_{I_j}''): t\in(0,\delta],\ j=1,\dots,d\}$
  is uniformly integrable for sufficiently small $\delta>0$. For nonnegative
  random variables $X,Y$ and $K>0$ one has
  $X\I_{\{X>K\}}\le 2|X-Y|+Y\I_{\{Y>K/2\}}$. This inequality is clear for $X\le K$, and for
  $X>K$, distinguish the cases $Y\le K/2$ (so $Y<X/2$ and thus $X\I_{\{X>K\}}=X\le 2(X-Y)=2|X-Y|$) and $Y>K/2$
  (if $Y\le X$, then $X\le 2X-Y=2(X-Y)+Y=2|X-Y|+Y$, and if $Y>X$, then $X\le 3Y-2X=2(Y-X)+Y=2|X-Y|+Y$).
  Hence, for small $t$, %
  \begin{align*}
    &\phantom{{}={}}\E(T_{t,j}(x_j,\bm{U}_{I_j}'')\I_{\{T_{t,j}(x_j,\bm{U}_{I_j}'')>K\}})\\
    &\le 2\E(|T_{t,j}(x_j,\bm{U}_{I_j}'')-h_{\text{l},j}(\bm{U}_{I_j}'')|)+\E(h_{\text{l},j}(\bm{U}_{I_j}'')\I_{\{h_{\text{l},j}(\bm{U}_{I_j}'')>K/2\}}).
  \end{align*}
  For $\eps>0$, choose $\delta>0$ sufficiently small such that $\sup_{t\in(0,\delta]} \E(|T_{t,j}(x_j,\bm{U}_{I_j}'')-h_{\text{l},j}(\bm{U}_{I_j}'')|)<\eps/4$, and then choose $K$ so large such that $\E(h_{\text{l},j}(\bm{U}_{I_j}'')\I_{\{h_{\text{l},j}(\bm{U}_{I_j}'')>K/2\}})<\eps/2$. Hence $\E(T_{t,j}(x_j,\bm{U}_{I_j}'')\I_{\{T_{t,j}(x_j,\bm{U}_{I_j}'')>K\}})\le 2\frac{\eps}{4}+\frac{\eps}{2}=\eps$ and we see that
  \begin{align*}
    \lim_{K\to\infty}\sup_{t\in(0,\delta]}\E(T_{t,j}(x_j,\bm{U}_{I_j}'')\I_{\{T_{t,j}(x_j,\bm{U}_{I_j}'')>K\}})=0,
  \end{align*}
  so $\{T_{t,j}(x_j,\bm{U}_{I_j}''): t\in(0,\delta],\ j=1,\dots,d\}$ is uniformly integrable.

  Therefore, $\{x_jT_{t,j}(x_j,\bm{U}_{I_j}''): t\in(0,\delta],\ j=1,\dots,d\}$ is also uniformly integrable. %
  For any copula $C'$, the Fr\'echet--Hoeffding bounds theorem implies that
  \begin{align*}
    0 \le \frac{C'(t x_1 T_{t,1}(x_1,\bm{U}_{I_j}''),\dots, t x_d T_{t,d}(x_d,\bm{U}_{I_j}''))}{t} \le \min_{1\le j\le d}\{x_j T_{t,j}(x_j,\bm{U}_{I_j}'')\}\le \sum_{j=1}^{d} x_j T_{t,j}(x_j,\bm{U}_{I_j}'').
  \end{align*}
  As a sum of uniformly integrable functions, the latter sum and thus
  the family of integrands $\{t^{-1}C'(tx_1T_{t,1}(x_1,\bm{U}_{I_j}''),\dots, tx_dT_{t,d}
  (x_d,\bm{U}_{I_j}'')):t\in(0,\delta]\}$ in~\eqref{eq:t:expect:frac}
  is uniformly integrable.

  Since $\E(h_{\text{l},j}(\bm{U}_{I_j}''))=1$ is finite, $h_{\text{l},j}(\bm{U}_{I_j}'')$ is finite $C''$-almost surely.
  By definition, we thus have
  \begin{align*}
    \frac{C'(tx_1h_{\text{l},1}(\bm{U}_{I_1}''),\dots,tx_dh_{\text{l},d}(\bm{U}_{I_d}''))}{t}
    \tmb{a.s.}{\to}{$t\to 0+$}\Lambda_{\text{l}}^{C'}(x_1h_{\text{l},1}(\bm{U}_{I_1}''),\dots,x_dh_{\text{l},d}(\bm{U}_{I_d}'')).
  \end{align*}
  Since $\bm{y}\mapsto C'(t\bm{y})/t$ is Lipschitz,
  \begin{align*}
    &\mathrel{\phantom{=}}\biggl|\frac{C'(tx_1T_{t,1}(x_1,\bm{U}_{I_1}''),\dots,
      t x_dT_{t,d}(x_d,\bm{U}_{I_d}''))}{t}
      -\frac{C'(tx_1h_{\text{l},1}(\bm{U}_{I_1}''),\dots,t x_dh_{\text{l},d}(\bm{U}_{I_d}''))}{t}\biggr|\\
    &\le\sum_{j=1}^d x_j|T_{t,j}(x_j,\bm{U}_{I_j}'')-h_{\text{l},j}(\bm{U}_{I_j}'')|\tmb{a.s.}{\to}{$t\to 0+$} 0.
  \end{align*}
  Therefore, we obtain that
  \begin{align*}
    \frac{C'(tx_1T_{t,1}(x_1,\bm{U}_{I_1}''),\dots, tx_dT_{t,d}(x_d,\bm{U}_{I_d}''))}{t}
    \tmb{a.s.}{\to}{$t\to 0+$}\Lambda^{C'}_{\text{l}}(x_1h_{\text{l},1}(\bm{U}_{I_1}''),\dots,x_dh_{\text{l},d}(\bm{U}_{I_d}'')),
  \end{align*}
  which implies convergence in probability. By Vitali's theorem (see
  \cite[Theorem~4.5.4]{bogachev2007measure}), convergence in probability and
  uniform integrability imply $L^1$ convergence, which in turn implies that
  \begin{align*}
    \Lambda_{\text{l}}^{C^{\text{C}}}(\bm{x})
    &=\lim_{t\to0+}\E\biggl(\frac{C'(t x_1 T_{t,1}(x_1,\bm{U}_{I_1}''),\dots,
      tx_dT_{t,d}(x_d,\bm{U}_{I_d}''))}{t}\biggr)\\
    &=\E\bigl(\Lambda^{C'}_{\text{l}}(x_1 h_{\text{l},1}(\bm{U}_{I_1}''),\dots,x_d
      h_{\text{l},d}(\bm{U}_{I_d}''))\bigr)
      \qedhere
  \end{align*}
\end{proof}

\begin{proof}[Proof of Proposition~\ref{prop:arch:tail:scaling}]
  For the lower tail, write
  $t_{u_j}\coloneq\psi^{-1}(u_j)$, %
  so that $u_j=\psi(t_{u_j})$ and $t_{u_j}\to\infty$ as $u_j\to0+$ due to strictness of
  $\psi$. Fix $u_j''\in(0,1)$ and let $c_{u_j''}\coloneq\psi^{-1}(u_j'')\in(0,\infty)$.
  Then the definition of $H_j^{\psi}$ implies that
  \begin{align*}
    \frac{H_j^{\psi}(u_j,u_j'')}{u_j}=\frac{\psi'(t_{u_j}+c_{u_j''})}{\psi(t_{u_j})\psi'(c_{u_j''})}.
  \end{align*}
  Suppose $\psi\in\ET_{\text{l}, \beta_{\text{l}}}$ for $\beta_{\text{l}}\in[0,\infty]$.
  Let $g(t_{u_j})\coloneq -\ln(\psi(t_{u_j}))$ and note that
  $\lim_{t_{u_j}\to\infty}g'(t_{u_j})$ $=\lim_{t_{u_j}\to\infty}-\psi'(t_{u_j})/\psi(t_{u_j})=\beta_{\text{l}}$.
  Apply the mean
  value theorem to $g$ on $[t_{u_j},t_{u_j}+c_{u_j''}]$ to get $g(t_{u_j}+c_{u_j''})-g(t_{u_j})=c_{u_j''}g'(\xi_{t_{u_j}})$ with
  $\xi_{t_{u_j}}\to\infty$ as $t_{u_j}\to\infty$.  Thus $\lim_{t_{u_j}\to\infty}(g(t_{u_j}+c_{u_j''})-g(t_{u_j}))=\beta_{\text{l}} c_{u_j''}$ (with $\infty$
  if and only if $\beta_{\text{l}}=\infty$) and applying $x\mapsto e^{-x}$ yields
  \begin{align*}
    \lim_{t_{u_j}\to\infty}\frac{\psi(t_{u_j}+c_{u_j''})}{\psi(t_{u_j})}=e^{-\beta_{\text{l}} c_{u_j''}}
  \end{align*}
  (with $e^{-\infty c_{u_j''}}=0$ if and only if $\beta_{\text{l}}=\infty$). Therefore
  \begin{align*}
    \lim_{t_{u_j}\to\infty}\frac{-\psi'(t_{u_j}+c_{u_j''})}{\psi(t_{u_j})} = \lim_{t_{u_j}\to\infty}\frac{-\psi'(t_{u_j}+c_{u_j''})}{\psi(t_{u_j}+c_{u_j''})}\cdot \frac{\psi(t_{u_j}+c_{u_j''})}{\psi(t_{u_j})}=\beta_{\text{l}} e^{-\beta_{\text{l}} c_{u_j''}},
  \end{align*}
  so that
  \begin{align*}
      h_{\text{l},j}^\psi(u_j'')=\lim_{u_j\to0+}\frac{H_j^{\psi}(u_j,u_j'')}{u_j}
      =\lim_{t_{u_j}\to\infty}\frac{-\psi'(t_{u_j}+c_{u_j''})}{\psi(t_{u_j})}\frac{1}{-\psi'(c_{u_j''})}=\frac{\beta_{\text{l}} e^{-\beta_{\text{l}} c_{u_j''}}}{-\psi'(c_{u_j''})},\quad u_j''\in(0,1).
  \end{align*}
  Now consider the claims of the specific cases:
  \begin{enumerate}
  \item If $\beta_{\text{l}}=0$, then $h_{\text{l},j}^\psi(u_j'')=0$,
    $u_j''\in(0,1)$, and the lower tail scaling condition fails.

    If $\beta_{\text{l}}=\infty$, then $\lim_{t_{u_j}\to\infty}\frac{\psi(t_{u_j}+c_{u_j''})}{\psi(t_{u_j})}=0$.
    Since $\psi$ is strictly decreasing and convex, $-\psi'$
    is decreasing. Hence, for all $s\in[t_{u_j}+c_{u_j''}/2,t_{u_j}+c_{u_j''}]$, we have $-\psi'(s)\ge-\psi'(t_{u_j}+c_{u_j''})$.
    Therefore,
    \begin{align*}
      \psi\biggl(t_{u_j}+\frac{c_{u_j''}}{2}\biggr)-\psi(t_{u_j}+c_{u_j''})
      &=\int_{t_{u_j}+c_{u_j''}/2}^{t_{u_j}+c_{u_j''}}-\psi'(s)\,\rd s
      \ge\int_{t_{u_j}+c_{u_j''}/2}^{t_{u_j}+c_{u_j''}}-\psi'(t_{u_j}+c_{u_j''})\,\rd s\\
      &=\frac{c_{u_j''}}{2}(-\psi'(t_{u_j}+c_{u_j''})).
    \end{align*}
    Rearranging, dividing the inequality by $\psi(t_{u_j})>0$, and letting
    $t_{u_j}\to\infty$, we obtain
    \begin{align*}
      0&\le \limsup_{t_{u_j}\to\infty}\frac{-\psi'(t_{u_j}+c_{u_j''})}{\psi(t_{u_j})}
      \le\lim_{t_{u_j}\to\infty}\frac{\psi(t_{u_j}+c_{u_j''}/2)/\psi(t_{u_j})-\psi(t_{u_j}+c_{u_j''})/\psi(t_{u_j})}{c_{u_j''}/2}\\
      &=\frac{0-0}{c_{u_j''}/2}=0
    \end{align*}
    and thus $\lim_{t_{u_j}\to\infty} -\psi'(t_{u_j}+c_{u_j''})/\psi(t_{u_j})=0$. It thus again follows that
    $h_{\text{l},j}^\psi(u_j'')=0$,
    $u_j''\in(0,1)$, and the lower tail scaling condition fails.

  \item If $\beta_{\text{l}}\in(0,\infty)$, $h_{\text{l},j}^\psi(u_j'')=\frac{\beta_{\text{l}} e^{-\beta_{\text{l}} \psi^{-1}(u_j'')}}{-\psi'(\psi^{-1}(u_j''))}$, $u_j''\in(0,1)$, and therefore $\int_0^1h_{\text{l},j}^{\psi}(u_j'')\,\rd u_j''=\int_0^\infty \beta_{\text{l}} e^{-\beta_{\text{l}} c_{u_j''}}\,\rd c_{u_j''}=1$, so the lower tail scaling condition is satisfied.
  \end{enumerate}
  For the upper tail, write $t_{u_j}\coloneq\psi^{-1}(1-u_j)$, so that $u_j=1-\psi(t_{u_j})$ and $t_{u_j}\to0+$ as $u_j\to0+$.
  Since $\psi(0)=1$, l'H\^opital's rule implies that $\lim_{t\to0+}\frac{1-\psi(t_{u_j})}{t_{u_j}}=$ $\lim_{t_{u_j}\to0+}\frac{-\psi'(t_{u_j})}{1}=$
  $\lim_{t_{u_j}\to0+}\frac{-\psi'(t_{u_j})}{\psi(t_{u_j})}=$ $\beta_{\text{u}}\in(0,\infty]$. Fix $u_j''\in(0,1)$.
  and let $c_{u_j''}\coloneq\psi^{-1}(u_j'')\in(0,\infty)$. Then $\check{H}_j^\psi(u_j,u_j'')=1-H_j^\psi(1-u_j,u_j'')$ and the definition of $H_j^{\psi}$ implies that
  \begin{align*}
    \frac{\check{H}_j^\psi(u_j,u_j'')}{u_j}&=\frac{1-\frac{\psi'(t_{u_j}+c_{u_j''})}{\psi'(c_{u_j''})}}{u_j}=\frac{\psi'(c_{u_j''})-\psi'(t_{u_j}+c_{u_j''})}{u_j\psi'(c_{u_j''})}=\frac{\psi'(c_{u_j''})-\psi'(t_{u_j}+c_{u_j''})}{(1-\psi(t_{u_j}))\psi'(c_{u_j''})}\\
    &=\frac{\frac{\psi'(c_{u_j''})-\psi'(t_{u_j}+c_{u_j''})}{t_{u_j}}}{\psi'(c_{u_j''})\frac{1-\psi(t_{u_j})}{t_{u_j}}}.
  \end{align*}
  By differentiability of $\psi'$ at $c_{u_j''}$, we have
  $\lim_{t_{u_j}\to0+}\frac{\psi'(c_{u_j''})-\psi'(t_{u_j}+c_{u_j''})}{t_{u_j}}=-\psi''(c_{u_j''})$,
  so
  \begin{align*}
    h_{\text{u},j}^{\psi}(u_j'')=\lim_{u_j\to0+}\frac{\check{H}_j^\psi(u_j,u_j'')}{u_j}
    =\lim_{t_{u_j}\to0+}\frac{\frac{\psi'(c_{u_j''})-\psi'(t_{u_j}+c_{u_j''})}{t_{u_j}}}{\psi'(c_{u_j''})\frac{1-\psi(t_{u_j})}{t_{u_j}}}=\frac{-\psi''(c_{u_j''})}{\psi'(c_{u_j''})\beta_{\text{u}}}
  \end{align*}
  \begin{enumerate}\setcounter{enumi}{2}%
  \item If $\beta_{\text{u}}=\infty$, %
    then $h_{\text{u},j}^{\psi}(u_j'')=0$,
    $u_j''\in(0,1)$, and the upper tail scaling condition fails.

  \item If $\beta_{\text{u}}\in(0,\infty)$, $h_{\text{u},j}^{\psi}(u_j'')=\frac{-\psi''(\psi^{-1}(u_j''))}{\psi'(\psi^{-1}(u_j''))\beta_{\text{u}}}$, $u_j''\in(0,1)$, and therefore
    \begin{align*}
      \int_0^1h_{\text{u},j}^{\psi}(u_j'')\,\rd u_j''&=\frac{1}{\beta_{\text{u}}}\int_0^\infty\psi''(c_{u_j''})\,\rd c_{u_j''}=\frac{1}{\beta_{\text{u}}}(\lim_{x\to\infty}\psi'(x)-\lim_{x\to0+}\psi'(x))\\
      &=\frac{\lim_{x\to0+}-\psi'(x)}{\beta_{\text{u}}}=\frac{\lim_{x\to0+}\frac{-\psi'(x)}{\psi(x)}}{\beta_{\text{u}}}=1,
    \end{align*}
    so the upper tail scaling condition is satisfied. \qedhere
  \end{enumerate}
\end{proof}

\begin{proof}[Proof of formula~\eqref{eq:arch:lower:tail:coeff} in Example~\ref{ex:tail:compute}]
  With $H^\psi(u,u'')=\frac{\psi'(\psi^{-1}(u)+\psi^{-1}(u''))}{\psi'(\psi^{-1}(u''))}$, changing the running variable from $u$ to $t=\psi^{-1}(u)$, and substituting $x=\psi^{-1}(u'')/t$ (so $u''=\psi(tx)$, $\rd u''=t\psi'(tx)\,\rd x$),
  the lower tail dependence coefficient of $C^{\text{C}}$ follows from the tail copula formula~\eqref{eq:simp:tail:cop} by linearity of the expectation operator as
  \begin{align}
    \lambda_{\text{l}}^{C^{\text{C}}} &=\lim_{u\to0+}\frac{1}{u}\E_{U''}\bigl(\Pi(H^\psi(u,U''),H^\psi(u,U''))\bigr) = \lim_{u\to0+}\frac{1}{u}\int_0^1(H^\psi(u,u''))^2\,\rd u''\notag\\
    &=\lim_{t\to\infty}\frac{1}{\psi(t)}\int_0^1 \biggl(\frac{\psi'(t+\psi^{-1}(u''))}{\psi'(\psi^{-1}(u''))}\biggr)^2\,\rd u''=\lim_{t\to\infty}\int_\infty^0 \frac{t\psi'(tx)}{\psi(t)} \biggl(\frac{\psi'(t(1+x))}{\psi'(tx)}\biggr)^2\,\rd x\notag\\
    &=\lim_{t\to\infty}\int_0^\infty \frac{-t\psi'(tx)}{\psi(t)} \biggl(\frac{\psi'(t(1+x))}{\psi'(tx)}\biggr)^2\,\rd x=\lim_{t\to\infty}\int_0^\infty\frac{t}{\psi(t)}\frac{\bigl(\psi'(t(1+x))\bigr)^2}{-\psi'(tx)}\,\rd x.\label{eq:arch:compute:lower:tail:coeff}
  \end{align}
  Since $\psi(t)=t^{-1/\alpha}L(t)$ where $L$ is slowly varying at infinity,
  the monotone density theorem, see \cite[Theorem~1.7.2]{bingham1987regular}, implies that
  $\lim_{t\to\infty}\frac{-\psi'(t)}{t^{-1/\alpha-1}L(t)}=\frac{1}{\alpha}$, so, as $t\to\infty$,
  \begin{align}
    -\psi'(t)\sim\frac{1}{\alpha}t^{-1/\alpha-1}L(t).\label{eq:mon:dens:res}
  \end{align}
  Two results follow from~\eqref{eq:mon:dens:res}. First, by regular variation of $\psi$,
  \begin{align*}
    \lim_{t\to\infty}\frac{-t\psi'(t)}{\psi(t)}=\lim_{t\to\infty}\frac{\frac{1}{\alpha}t^{-1/\alpha}L(t)}{\psi(t)}=\frac{1}{\alpha}.
  \end{align*}
  Second,
  \begin{align*}
    \lim_{t\to\infty}\frac{\psi'(ct)}{\psi'(t)}=\lim_{t\to\infty}\frac{-\psi'(ct)}{-\psi'(t)}=c^{-1/\alpha-1}\lim_{t\to\infty}\frac{L(ct)}{L(t)}=c^{-1/\alpha-1}.
  \end{align*}
  For fixed $x\in(0,\infty)$ and $c=1+x$, we thus obtain
  \begin{align*}
    \lim_{t\to\infty} \frac{\psi'(t(1+x))}{\psi'(t)} = (1+x)^{-1/\alpha-1}.
  \end{align*}
  And with $t=s/x$ and $c=\frac{1+x}{x}$, we obtain
  \begin{align*}
    \lim_{t\to\infty} \frac{\psi'(t(1+x))}{\psi'(tx)} = \lim_{s\to\infty}\frac{\psi'(s\frac{1+x}x{})}{\psi'(s)} = \biggl(\frac{1+x}{x}\biggr)^{-1/\alpha-1}.
  \end{align*}
  Combining these limits, the integrand in~\eqref{eq:arch:compute:lower:tail:coeff}
  has pointwise limit, for each fixed $x\in(0,\infty)$, given by
  \begin{align*}
    \lim_{t\to\infty}\frac{t}{\psi(t)}\frac{\bigl(\psi'(t(1+x))\bigr)^2}{-\psi'(tx)}&=\lim_{t\to\infty}\frac{-t\psi'(t)}{\psi(t)}\frac{\psi'(t(1+x))}{\psi'(t)} \frac{\psi'(t(1+x))}{\psi'(tx)}\notag\\
                                                                                    &=\frac{1}{\alpha}(1+x)^{-1/\alpha-1}\biggl(\frac{1+x}{x}\biggr)^{-1/\alpha-1}=\frac{1}{\alpha}x^{1/\alpha+1}(1+x)^{-2/\alpha-2}.
  \end{align*}

  It remains to justify the interchange of the limit and the integral.
  Since $\psi$ is convex and regularly varying with index $-1/\alpha$, the monotone density theorem
  implies that $-\psi'$ is regularly varying with index $-1/\alpha-1$. Moreover, since $\lim_{t\to\infty}
  \frac{-t\psi'(t)}{\psi(t)}=1/\alpha$, there exists $c,t_0>0$ such that for all $t\ge t_0$,
  $\frac{-t\psi'(t)}{\psi(t)}\le c$. By Potter's theorem (see \cite[Theorem~1.5.6]{bingham1987regular}),
  for any $\eps\in(0,1)$ and any $\delta\in(0,1/(3\alpha))$, there exists $t_1=t_{1,\eps,\delta}>0$
  such that for all $t\ge t_1$ and all $x\ge t_1/t$, $\psi'(tx)/\psi'(t)\ge$ $(1-\eps)
  x^{-1/\alpha-1-\delta}$ and $\psi'(t(1+x))/\psi'(t)\le$ $(1+\eps) (1+x)^{-1/\alpha-1+\delta}$.
  Let $t_2=\max\{t_0,t_1\}$. Then for all $t\ge t_2$ and all $x\ge t_2/t$, the integrand of
  \eqref{eq:arch:compute:lower:tail:coeff} is bounded above by
  \begin{align*}
    \frac{t}{\psi(t)}\frac{\bigl(\psi'(t(1+x))\bigr)^2}{-\psi'(tx)}
    &= \frac{-t\,\psi'(t)}{\psi(t)} \biggl(\frac{\psi'\bigl(t(1+x)\bigr)}{\psi'(t)}\biggr)^2
      \biggl(\frac{\psi'(tx)}{\psi'(t)}\biggr)^{-1}\\
    &\le c\frac{(1+\eps)^2}{1-\eps}x^{1/\alpha+1+\delta}(1+x)^{-2/\alpha-2+2\delta},
  \end{align*}
  which is integrable since it is the integrand of the Beta function $B(\frac{1}{\alpha}+
  \delta+2,\ \frac{1}{\alpha}-3\delta)$ scaled by a constant.
  For $0<x<t_2/t$, decreasingness of $-\psi'$ implies $-\psi'(t(1+x))
  \le -\psi'(t)$ and $-\psi'(tx)\ge -\psi'(t_2)$. The integrand in~\eqref{eq:arch:compute:lower:tail:coeff}
  on $x\in(0,t_2/t)$ is thus bounded above by
  \begin{align*}
    \frac{t}{\psi(t)}\frac{\bigl(\psi'(t(1+x))\bigr)^2}{-\psi'(tx)}
    \le \frac{t}{\psi(t)}\frac{(-\psi'(t))^2}{-\psi'(t_2)}
    =\frac{-t\psi'(t)}{\psi(t)}\frac{-\psi'(t)}{-\psi'(t_2)}\le c.
  \end{align*}
  Hence, in both cases, the integrand in~\eqref{eq:arch:compute:lower:tail:coeff} is
  bounded above by an integrable function. Therefore, by dominated convergence,
  \begin{align*}
    \lambda_{\text{l}}^{C^{\text{C}}}
    &=\lim_{t\to\infty}\int_0^\infty\frac{t}{\psi(t)}\frac{\bigl(\psi'(t(1+x))\bigr)^2}{-\psi'(tx)}\,\rd x
      =\int_0^\infty\lim_{t\to\infty}\frac{t}{\psi(t)}\frac{\bigl(\psi'(t(1+x))\bigr)^2}{-\psi'(tx)}\,\rd x\\
    &=\int_0^\infty\frac{1}{\alpha}x^{1/\alpha+1}(1+x)^{-2/\alpha-2}\,\rd x
      =\frac{1}{\alpha}\B\biggl(2+\frac{1}{\alpha},\frac{1}{\alpha}\biggr).\qedhere
  \end{align*}
\end{proof}

\begin{proof}[Proof of Proposition~\ref{prop:ell:CC}]
  Let $C'=C^{A\bm{S}}$, $d''=d$, $C''=M$, $I_j=\{j\}$, and
  $H_j^R$ as in~\eqref{eq:ell:link}, $j=1,\dots,d$. Then, for fixed
  $u''\in[0,1]$, the map $u_j\mapsto H_j^R(u_j,u_j'')$ is increasing on $[0,1]$,
  and for $U''\sim\U(0,1)$, we have
  $\E(H_j^R(u_j,U''))=\E\bigl(F_{X_j|R}(F_{X_j}^{-1}(u_j)\,|\,F_R^{-1}(U''))\bigr)=\E\bigl(F_{X_j|R}(F_{X_j}^{-1}(u_j)\,|\,R)\bigr)=F_{X_j}(F_{X_j}^{-1}(u_j))=u_j$,
  $u_j\in[0,1]$. By Definition~\ref{def:linking}, $H_j^{R}$ is a valid linking
  function, $j=1,\dots,d$. We thus obtain that
  \begin{align*}
    C^{\text{C}}(\bm{u})&=(M\circ_{\bm{H}^R}C^{A\bm{S}})(\bm{u})=\E_{U''}\bigl(C^{A\bm{S}}(H_1^R(u_1,U''),\dots, H_d^R(u_d,U''))\bigr)\\
                        &=\E_{R}\bigl(C^{A\bm{S}}\bigl(F_{X_1|R}(F_{X_1}^{-1}(u_1)\,|\,R),\dots, F_{X_d|R}(F_{X_d}^{-1}(u_d)\,|\,R))\bigr)\\ %
                        &=\E_R(\P(F_{X_1|R}(X_1)\le F_{X_1|R}(F_{X_1}^{-1}(u_1)),\dots,F_{X_d|R}(X_d)\le F_{X_d|R}(F_{X_d}^{-1}(u_d))\,|\,R))\\
                        &=\E_R(\P(X_1\le F_{X_1}^{-1}(u_1),\dots,X_d\le F_{X_d}^{-1}(u_d)\,|\,R))\\
                        &=\P(X_1\le F_{X_1}^{-1}(u_1),\dots,X_d\le F_{X_d}^{-1}(u_d))=\P(F_{X_1}(X_1)\le u_1,\dots,F_{X_d}(X_d)\le u_d)\\
                        &=C^{\text{ell}}(\bm{u}),\quad\bm{u}\in[0,1]^d. \qedhere
  \end{align*}
\end{proof}

\begin{proof}[Proof of Proposition~\ref{prop:archimax:CC}]
  Let $C'=C^{\ell}$, $d''=d$, $C''=M$, $I_j=\{j\}$, and $H_j^{\psi}$ as
  in~\eqref{eq:AX:link}, $j=1,\dots,d$. Then, for fixed $u''\in[0,1]$, the map
  $u_j\mapsto H_j^{\psi}(u_j,u_j'')$ is a distribution function on $[0,1]$, and
  for $U''\sim\U(0,1)$, we have
  $\E(H_j^{\psi}(u_j,
  U''))=\E\bigl(\exp(-F_V^{-1}(U'')\psi^{-1}(u_j))\bigr)=\E(e^{-\psi^{-1}(u_j)V})=\psi(\psi^{-1}(u_j))=u_j$,
  $u_j\in[0,1]$. By Definition~\ref{def:linking}, $H_j^{\psi}$ is a valid
  linking function, $j=1,\dots,d$.  We thus
  obtain %
  that
  \begin{align*}
    C^{\text{C}}(\bm{u})&=(M\circ_{\bm{H}^{\psi}}C^{\ell})(\bm{u})=\E_{U''}\bigl(C^{\ell}(H_1^{\psi}(u_1,U''),\dots, H_d^{\psi}(u_d,U''))\bigr)\\
                        &=\E_{V}\bigl(C^{\ell}(e^{-\psi^{-1}(u_1)V},\dots,e^{-\psi^{-1}(u_d)V})\bigr)=\E_{V}\bigl(\exp\bigl(-\ell(\psi^{-1}(u_1)V,\dots,\psi^{-1}(u_d)V)\bigr)\bigr)\\
                        &=\E_{V}\bigl(\exp\bigl(-V\ell(\psi^{-1}(u_1),\dots,\psi^{-1}(u_d))\bigr)\bigr)=\psi\bigl(\ell(\psi^{-1}(u_1),\dots,\psi^{-1}(u_d))\bigr)\\
                        &=C^{\psi,\ell}(\bm{u}), \quad \bm{u}\in[0,1]^d. \tag*{\qedhere}
  \end{align*}
\end{proof}

\begin{proof}[Proof of Proposition~\ref{prop:comp:emp:cop}]
  Let $C''$ be the $d''=d$-dimensional copula $C''$ of $\bm{W}_{n,\bm{u}}=(W_{n,u_1},$ $\dots,W_{n,u_d})$,
  and $H_{n,j}(u_j,u_j'')=F^{-1}_{W_{n,u_j}}(u_j'')$, $u_j\in[0,1]$, $j=1,\dots,d$, Let $\bm{U}''\sim C''$. %
  By assumption, $u_j\mapsto F^{-1}_{W_{n,u_j}}(u_j'')$ is increasing for every
  $u_j''\in[0,1]$, so $H_{n,j}$ satisfies
  Definition~\ref{def:linking}~\ref{def:linking:A1}, $j=1,\dots,d$.
  And by the assumption $\E(W_{n,u_j})=u_j$, we have
  $\E(H_{n,j}(u_j,U_j''))=\E(F_{W_{n,u_j}}^{-1}(U_j''))=\E(W_{n,u_j})=u_j$,
  $u_j\in[0,1]$, so also Definition~\ref{def:linking}~\ref{def:linking:A2} is satisfied
  and $H_{n,1},\dots,H_{n,d}$ are valid linking functions.
  Since $C'=C_n$ is not a proper copula, we need to make sure that $C''$ and the
  linking functions $H_{n,1},\dots,H_{n,d}$, are such that the MUM condition of
  Definition~\ref{def:CC} is satisfied. For $j=1,\dots,d$, we have
  \begin{align*}
    &\phantom{{}={}}\E_{U_j''}\bigl(C_n(1,\dots,1,H_{n,j}(u_j,U_j''),1,\dots,1)\bigr) = \E_{U_j''}\biggl(\frac{1}{n}\sum_{i=1}^n\I_{\{\hat{U}_{i,j}\le H_{n,j}(u_j,U_j'')\}}\biggr)\\
    &=\frac{1}{n}\sum_{i=1}^n\P(\hat{U}_{i,j}\le H_{n,j}(u_j,U_j'')) = \frac{1}{n}\sum_{i=1}^n\P(\hat{U}_{i,j}\le F_{W_{n,u_j}}^{-1}(U_j'')) = \frac{1}{n}\sum_{i=1}^n\P(\hat{U}_{i,j}\le W_{n,u_j})\\
    &= \frac{1}{n}\sum_{i=1}^n\P(W_{n,u_j}\ge i/n)=u_j, \quad u_j\in[0,1],
  \end{align*}
  where the last equality holds by assumption. This implies that
  the MUM condition of Definition~\ref{def:CC} is satisfied for all $j=1,\dots,d$,
  and thus the resulting CC is indeed a valid copula.
  It is given by
  \begin{align*}
    C_n^{\text{C}}(\bm{u})=(C''\circ_{\bm{H}}C_n)(\bm{u}) = \E_{\bm{U}''}\bigl(C_n(F_{W_{n,u_1}}^{-1}(U_1''),\dots, F_{W_{n,u_d}}^{-1}(U_d''))\bigr) = \E_{\bm{W}_{n,\bm{u}}}(C_n(\bm{W}_{n,\bm{u}})),
  \end{align*}
  for all $\bm{u}\in[0,1]^d$, so $C_n^{\text{C}}$ is indeed the $\bm{W}_{n,\bm{u}}$-mixture of $C_n$. \qedhere
\end{proof}

\begin{proof}[Proof of Proposition~\ref{prop:CC:consistent}]
  For $j=1,\dots,d$, let $H_j^{\id}(u_j,u_j'')\coloneq u_j$, $u_j,u_j''\in[0,1]$.
  By Proposition~\ref{prop:CC:property}~\ref{item:recov:compo}~\ref{item:recov:C'},
  $C''\circ_{\bm{H}^{\id}}C=C$. The triangle inequality then implies that
  \begin{align*}
    &\phantom{{}={}}\sup_{\bm{u}\in[0,1]^d}|C_n^{\text{C}}(\bm{u})-C(\bm{u})|=\sup_{\bm{u}\in[0,1]^d}|(C''\circ_{\bm{H}_n}C_n)(\bm{u})-(C''\circ_{\bm{H}^{\id}}C)(\bm{u})|\\
    &\le\sup_{\bm{u}\in[0,1]^d}|(C''\circ_{\bm{H}_n}C_n)(\bm{u})-(C''\circ_{\bm{H}_n}C)(\bm{u})|+\sup_{\bm{u}\in[0,1]^d}|(C''\circ_{\bm{H}_n}C)(\bm{u})-(C''\circ_{\bm{H}^{\id}}C)(\bm{u})|.
  \end{align*}
  For the first term, the triangle inequality implies that
  \begin{align*}
    &\phantom{{}={}}\sup_{\bm{u}\in[0,1]^d}|(C''\circ_{\bm{H}_n}C_n)(\bm{u})-(C''\circ_{\bm{H}_n}C)(\bm{u})|\\
    &=\sup_{\bm{u}\in[0,1]^d}\bigl|\E_{\bm{U}''}\bigl(C_n(\bm{H}_n(\bm{u},\bm{U}''))-C(\bm{H}_n(\bm{u},\bm{U}''))\bigr)\bigr|\\
    &\le \sup_{\bm{u}\in[0,1]^d}\E_{\bm{U}''}\bigl(\bigl|C_n(\bm{H}_n(\bm{u},\bm{U}''))-C(\bm{H}_n(\bm{u},\bm{U}''))\bigr|\bigr)\\ %
    &\le \E_{\bm{U}''}\bigl(\sup_{\bm{u}\in[0,1]^d}\bigl|C_n(\bm{H}_n(\bm{u},\bm{U}''))-C(\bm{H}_n(\bm{u},\bm{U}''))\bigr|\bigr)\\
    &\le \E_{\bm{U}''}(\sup_{\bm{v}\in[0,1]^d}|C_n(\bm{v})-C(\bm{v})|) = \sup_{\bm{v}\in[0,1]^d}|C_n(\bm{v})-C(\bm{v})| \tmb{a.s.}{\to}{$n\to\infty$}0,
  \end{align*}
  where the last convergence follows from \cite[Theorem~3.1]{deheuvels1979}.
  For the second term, note that
  $\E_{U_j''}(|H_{n,j}(u_j,U_j'')-H_j^{\id}(u_j,U_j'')|)=\E_{U_j''}(|H_{n,j}(u_j,U_j'')-u_j|)=D_{n,j}(u_j)$,
  which, by assumption, satisfies
  $\lim_{n\to\infty}\sup_{u_j\in[0,1]} D_{n,j}(u_j)=0$, $j=1,\dots,d$.  By
  Proposition~\ref{prop:CC:property}~\ref{item:CC:converge}~\ref{item:CC:converge:link}, %
  we thus have
  \begin{align*}
    \sup_{\bm{u}\in[0,1]^d}|(C''\circ_{\bm{H}_n}C)(\bm{u})-(C''\circ_{\bm{H}^{\id}}C)(\bm{u})|\tmb{a.s.}{\to}{$n\to\infty$}0.
  \end{align*}
  Combining the two limits gives $\sup_{\bm{u}\in[0,1]^d}|C_n^{\text{C}}(\bm{u})-C(\bm{u})|\tmb{a.s}{\to}{$n\to\infty$}0$. \qedhere
\end{proof}

\begin{proof}[Proof of Lemma~\ref{lem:tail:sum}]
  For the first statement, if $j=1,\dots,d$ and $\supp(W_{n,u_j})\subseteq \{0,1/n,\dots,$ $n/n\}$, then
  \begin{align*}
    \E(W_{n,u_j})&=\sum_{k=1}^n\frac{k}{n}\P(W_{n,u_j}=k/n) %
                   =\sum_{k=1}^n\sum_{i=1}^k\frac{1}{n}\P(W_{n,u_j}=k/n)\\
                 &=\frac{1}{n}\sum_{i=1}^n \sum_{k=i}^n\P(W_{n,u_j}=k/n) = \frac{1}{n}\sum_{i=1}^n\P(W_{n,u_j}\ge i/n).
  \end{align*}
  The second statement directly follows from the first. \qedhere
\end{proof}

\begin{proof}[Proof of Lemma~\ref{lem:con:Bnp:Beta:alpha:beta}]
  Let $x\in\{0,\dots,n-1\}$ and
  \begin{align*}
    h(p)&\coloneq F_{\B(n,p)}(x)=\sum_{k=0}^x\binom{n}{k}p^k(1-p)^{n-k},\\
    g(p)&\coloneq \bar{F}_{\Beta(x+1,n-x)}(p)=\frac{\int_p^1 z^{(x+1)-1}(1-z)^{(n-x)-1}\,\rd z}{B(x+1,n-x)}.
  \end{align*}
  We show that $h(p)=g(p)$, $p\in [0,1]$, by showing that $h'(p)=g'(p)$,
  $p\in(0,1)$, and that $\exists\,p\in[0,1]:h(p)=g(p)$.
  We have
  \begin{align*}
    h^\prime(p)&=\sum^{x}_{k=0}\binom{n}{k}(kp^{k-1}(1-p)^{n-k}+p^k(-(n-k))(1-p)^{n-k-1})\\ %
               &=\sum^{x}_{k=1}\binom{n}{k}kp^{k-1}(1-p)^{n-k} - \sum^{x}_{k=0}\binom{n}{k}(n-k)p^k(1-p)^{n-k-1}\\
               &=\sum^{x}_{k=1}\binom{n}{k-1}(n\!-\!k\!+\!1)p^{k-1}(1\!-\!p)^{n-k}-\sum^{x}_{k=0}\binom{n}{k}(n\!-\!k)p^k(1\!-\!p)^{n-k-1}\\
               &=\sum^{x-1}_{k=0}\binom{n}{k}(n-k)p^k(1-p)^{n-k-1}-\sum^{x}_{k=0}\binom{n}{k}(n-k)p^k(1-p)^{n-k-1}\\
               &=-\binom{n}{x}(n-x)p^x(1-p)^{n-x-1}=-\frac{n!}{x!(n-x-1)!}p^x(1-p)^{n-x-1}
  \end{align*}
  and
  \begin{align*}
    g^\prime(p)&=-\frac{p^x(1-p)^{n-x-1}}{B(x+1,n-x)}=-\frac{\Gamma(n+1)}{\Gamma(x+1)\Gamma(n-x)}p^x(1-p)^{n-x-1}\\
               &=-\frac{n!}{x!(n-x-1)!}p^x(1-p)^{n-x-1}=h^\prime(p),\quad p\in(0,1).
  \end{align*}
  Finally,
  \begin{align*}
    h(0)&=\binom{n}{0}0^0(1-0)^{n-0}=1=\frac{\int^1_0 z^{(x+1)-1}(1-z)^{n-x-1}\,dz}{B(x+1,n-x)}=g(0). \qedhere
  \end{align*}
\end{proof}

\begin{proof}[Proof of Lemma~\ref{lem:emp:CC:beta:beta:binomial:unif:strong:cons}]
  In both cases, %
  $W_{n,u_j}=H_{n,j}(u_j,U_j'')$ is of the form
  $F_{n,u_j}^{-1}(U_j'')/n$ with $\E(W_{n,u_j})=u_j$, $u_j\in[0,1]$, so that the
  Cauchy--Schwarz inequality implies that
  \begin{align*}
    \E(|H_{n,j}(u_j,U_j'')-u_j|)&=\E(|W_{n,u_j}-\E(W_{n,u_j})|)\le\sqrt{\E((W_{n,u_j}-u_j)^2)}=\sqrt{\var(W_{n,u_j})}\\
                                &=\sqrt{\var(F_{n,u_j}^{-1}(U_j''))/n^2}
  \end{align*}
  and thus $\sup_{u_j\in[0,1]} \E(|H_{n,j}(u_j,U_j'')-u_j|)\le
  \sup_{u_j\in[0,1]}\sqrt{\var(F_{n,u_j}^{-1}(U_j''))}/n$.  With
  \begin{align*}
    \var(\B(n,u_j))&=nu_j(1-u_j),\\
   \var(\BetaB(n,\gamma_\eta u_j,\gamma_\eta(1-u_j))&=\frac{n\gamma_\eta u_j\gamma_\eta(1-u_j)(\gamma_\eta+n)}{\gamma_\eta^2(\gamma_\eta+1)}=nu_j(1-u_j)\eta %
  \end{align*}
  we obtain the upper bounds
  \begin{align*}
    \sup_{u_j\in[0,1]}\sqrt{(u_j(1-u_j))/n}&=\frac{1}{2\sqrt{n}},\\
    \sup_{u_j\in[0,1]}\sqrt{(u_j(1-u_j)\eta)/n}&=\frac{\sqrt{\eta}}{2\sqrt{n}},
  \end{align*}
  both of which converge to $0$ for $n\to\infty$.
\end{proof}

\begin{proof}[Proof of Lemma~\ref{lem:emp:beta:binom:limits:eta}]
  First note that $B_{\gamma_\eta,u_j}\sim\Beta(\gamma_\eta u_j,\gamma_\eta(1-u_j))$ has $k$th
  moment %
  $\E(B_{\gamma_\eta,u_j}^k)=\prod_{l=0}^{k-1} \frac{\gamma_\eta u_j+l}{\gamma_\eta u_j+\gamma_\eta(1-u_j)+l}=u_j\prod_{l=1}^{k-1}\frac{\gamma_\eta u_j+l}{\gamma_\eta+l}$, $u_j\in[0,1]$, $j=1,\dots,d$, $k\in\IN$.
  Fix $n\in\IN$. For $r=1,\dots,n$ and $U_j''\sim\U(0,1)$, the fact that $\supp(W_{n,u_j})\subseteq \{0,1/n,\dots,n/n\}$
  implies by \cite[Proposition~1~(4)]{embrechtshofert2013c} %
  that $\I_{\{r/n\le F_{W_{n,u_j}}^{-1}(U_j'')\}}=\I_{\{F_{W_{n,u_j}}(r/n-)\le U_j''\}}=\I_{\{F_{W_{n,u_j}}((r-1)/n)< U_j''\}}$. Hence the empirical beta-binomial CC admits the representation
  \begin{align}\label{eq:emp:CC:rep:survival}
      C_n^{\text{C},C''\hspace{-0.75ex},\,\nu}(\bm{u})
      &=\E_{\bm{U}''}\bigl(C_n(H_{n,1}(u_1,U_1''),\dots,H_{n,d}(u_d,U_d''))\bigr)\notag\\
      &=\E_{\bm{U}''}\bigl(C_n(F_{W_{n,u_1}}^{-1}(U_1''),\dots,F_{W_{n,u_d}}^{-1}(U_d''))\bigr)\notag\\
      &=\E_{\bm{U}''}\biggl(\frac{1}{n}\sum_{i=1}^n\prod_{j=1}^d\I_{\{R_{i,j}/n\le F_{W_{n,u_j}}^{-1}(U_j'')\}}\biggr)\notag\\
      &=\frac{1}{n}\sum_{i=1}^n\E_{\bm{U}''}\biggl(\,\prod_{j=1}^d\I_{\{U_j''> F_{W_{n,u_j}}((R_{i,j}-1)/n)\}}\biggr)\notag\\
      &=\frac{1}{n}\sum_{i=1}^n\E_{\bm{U}''}\biggl(\,\prod_{j=1}^d\I_{\{1-U_j''\le 1-F_{W_{n,u_j}}((R_{i,j}-1)/n)\}}\biggr)\notag\\
      &=\frac{1}{n}\sum_{i=1}^n\E_{\bm{U}''}(\I_{\{1-U_1''\le 1-F_{W_{n,u_1}}((R_{i,1}-1)/n),\dots,1-U_d''\le 1-F_{W_{n,u_d}}((R_{i,d}-1)/n)\}})\notag\\
      &=\frac{1}{n}\sum_{i=1}^n\P_{\bm{U}''}(1-U_j''\le 1-F_{W_{n,u_j}}((R_{i,j}-1)/n),\ j=1,\dots,d)\notag\\
      &=\frac{1}{n}\sum_{i=1}^n\hat{C}''\bigl(1-F_{W_{n,u_1}}((R_{i,1}-1)/n),\dots,1-F_{W_{n,u_d}}((R_{i,d}-1)/n)\bigr)\notag\\
      &=\frac{1}{n}\sum_{i=1}^n\hat{C}''\bigl(\P(W_{n,u_1}\ge R_{i,1}/n),\dots,\P(W_{n,u_d}\ge R_{i,d}/n)\bigr),
      \quad \bm{u}\in[0,1]^d.
  \end{align}
  \begin{enumerate}
  \item As $\eta\to1+$, $\gamma_\eta=\frac{n-\eta}{\eta-1}\to\infty$, so the $k$th
    moment of $B_{\gamma_\eta,u_j}$ satisfies $\E(B_{\gamma_\eta,u_j}^k)\to u_j^k$,
    $u_j\in[0,1]$, $j=1,\dots,d$, $k\in\IN$. Since this equals the $k$th moment of
    a point mass at $u_j$ and $B_{\gamma_\eta,u_j}\in[0,1]$, the Hausdorff moment
    problem, see \cite{hausdorff1923} or
    \cite{akhiezer1965}, implies that $B_{\gamma_\eta,u_j}$ converges in distribution to the
    constant $u_j$ for $\eta\to 1+$. The mixture representation
    $\BetaB(n,\alpha,\beta)=\B(n,\Beta(\alpha,\beta))$ thus implies that
    $W_{n,u_j}\sim \BetaB(n,\gamma_\eta u_j,\gamma_\eta(1-u_j))/n =
    \B\bigl(n,\Beta(\gamma_\eta u_j,\gamma_\eta(1-u_j))\bigr)/n \to \B(n,u_j)/n$
    for $\eta\to 1+$. %
    Hence, if $C''=\Pi$, then $\hat{C}''=\Pi$, and \eqref{eq:emp:CC:rep:survival}
    gives $C_n^{\text{C},C''\hspace{-0.75ex},\,\nu}(\bm{u})\to$
    $\frac{1}{n}\sum_{i=1}^n\prod_{j=1}^d\P(\B(n,u_j)\ge R_{i,j})=$
    $\frac{1}{n}\sum_{i=1}^n\prod_{j=1}^d\bar{F}_{\B(n,u_j)}(R_{i,j}-1)=C_n^{\beta}(\bm{u})$ as $\eta\to1+$,
    $\bm{u}\in[0,1]^d$. So the empirical CC $C_n^{\text{C},C''\hspace{-0.75ex},\,\nu}$ converges to the empirical
    beta copula $C_n^{\beta}$.
  \item As $\eta\to n-$, $\gamma_\eta=\frac{n-\eta}{\eta-1}\to0+$, so
    the $k$th moment of $B_{\gamma_\eta,u_j}$ satisfies $\E(B_{\gamma_\eta,u_j}^k)\to u_j$,
    $u_j\in[0,1]$, $j=1,\dots,d$, $k\in\IN$. Since this equals the $k$th moment
    of a $\B(1,u_j)$ distribution and $B_{\gamma_\eta,u_j}\in[0,1]$, the
    Hausdorff moment problem implies
    that $B_{\gamma_\eta,u_j}$ converges in distribution to $\B(1,u_j)$ for
    $\eta\to n-$. The mixture representation $\BetaB(n,\alpha,\beta)=\B(n,\Beta(\alpha,\beta))$ thus implies
    $W_{n,u_j}\sim \BetaB(n,\gamma_\eta u_j,\gamma_\eta(1-u_j))/n = \B\bigl(n,\Beta(\gamma_\eta u_j,$ $\gamma_\eta(1-u_j))\bigr)/n
    \to \B(n,\B(1,u_j))/n = \B(1,u_j)$ for $\eta\to n-$.
    Therefore, for $r\in\{1,\dots,n\}$, $\P(W_{n,u_j}\ge r/n)\to$
    $\P(\B(1,u_j)\ge r/n)=\P(\B(1,u_j)=1)=u_j$ as $\eta\to n-$. Since $\hat{C}''$ is continuous, we have
    $\hat{C}''(\P(W_{n,u_1}\ge R_{i,1}/n),\dots,\P(W_{n,u_d}\ge R_{i,d}/n))\to\hat{C}''(\bm{u})$,
    $\bm{u}\in[0,1]^d$. Hence,~\eqref{eq:emp:CC:rep:survival} implies that
    $C_n^{\text{C},C''\hspace{-0.75ex},\,\nu}(\bm{u})\to$ $\hat{C}''(\bm{u})$, $\bm{u}\in[0,1]^d$, as $\eta\to n-$.
    So the empirical CC $C_n^{\text{C},C''\hspace{-0.75ex},\,\nu}$ converges to $\hat{C}''$ as $\eta\to n-$.
    \qedhere
  \end{enumerate}
\end{proof}

\begin{proof}[Proof of Lemma~\ref{lem:smooth:tail:ind}]
  Both $C_n^\beta$ and $C_n^\nu$ are of the form
  $C_n^{\text{smooth}}(u_1,u_2)=\frac{1}{n}\sum_{i=1}^nF_{i,1}(u_1)$ $\cdot F_{i,2}(u_2)$,
  where $F_{i,j}$ are distribution functions on $[0,1]$ that satisfy
  $\frac{1}{n}\sum_{i=1}^n F_{i,j}(u_j)=u_j$, $u_j\in[0,1]$.
  Therefore, the survival copula has the form
  \begin{align*}
    &\phantom{{}={}}\hat{C}_n^{\text{smooth}}(u_1,u_2)=-1+u_1+u_2+\frac{1}{n}\sum_{i=1}^n F_{i,1}(1-u_1)F_{i,2}(1-u_2)\\
    &=1-(1-u_1)-(1-u_2)+\frac{1}{n}\sum_{i=1}^n F_{i,1}(1-u_1)F_{i,2}(1-u_2)\\
    &=\frac{1}{n}\sum_{i=1}^n1 - \frac{1}{n}\sum_{i=1}^n F_{i,1}(1-u_1) - \frac{1}{n}\sum_{i=1}^n F_{i,2}(1-u_2) + \frac{1}{n}\sum_{i=1}^n F_{i,1}(1-u_1)F_{i,2}(1-u_2)\\
    &=\frac{1}{n}\sum_{i=1}^n(1-F_{i,1}(1-u_1))(1-F_{i,2}(1-u_2)).
  \end{align*}
  For $C_n^\beta$, we have $F_{i,j}(u_j)=F_{\Beta(R_{i,j},n+1-R_{i,j})}(u_j)$, and for $C_n^\nu$, we know that
  $F_{i,j}(u_j)=\E_{Y_{\gamma_\eta,u_j}}(F_{\Beta(R_{i,j},n+1-R_{i,j})}(Y_{\gamma_\eta,u_j}))$,
  where $Y_{\gamma_\eta,u_j}\sim F_{\Beta(\gamma_\eta u_j,\gamma_\eta(1-u_j))}$.
  By Lemma~\ref{lem:con:Bnp:Beta:alpha:beta}, the fact that $R_{i,j}\ge 1$, and the Bernoulli
  inequality, we have %
  \begin{align*}
    F_{\Beta(R_{i,j},n+1-R_{i,j})}(u_j)=\bar{F}_{\B(n,u_j)}(R_{i,j}-1)\le\bar{F}_{\B(n,u_j)}(0) = 1-(1-u_j)^n\le n u_j. %
  \end{align*}
  Similarly, by Lemma~\ref{lem:con:Bnp:Beta:alpha:beta}, the fact that $R_{i,j}\le n$, and the Bernoulli
  inequality, we have %
  \begin{align*}
    1-F_{\Beta(R_{i,j},n+1-R_{i,j})}(1-u_j)&=F_{\B(n,1-u_j)}(R_{i,j}-1)\le F_{\B(n,1-u_j)}(n-1) = 1-(1-u_j)^n\\
                                           &\le n u_j.
  \end{align*}
  For $C_n^\beta$, these results directly imply that $F_{i,j}(u_j)=F_{\Beta(R_{i,j},n+1-R_{i,j})}(u_j)\le nu_j$
  and $1-F_{i,j}(1-u_j)=1-F_{\Beta(R_{i,j},n+1-R_{i,j})}(1-u_j)\le nu_j$.
  And for $C_n^\nu$ with $Y_{\gamma_\eta,u_j}\sim F_{\Beta(\gamma_\eta u_j,\gamma_\eta(1-u_j))}$, we (also) obtain
  \begin{align*}
    F_{i,j}(u_j)&=\E_{Y_{\gamma_\eta,u_j}}(F_{\Beta(R_{i,j},n+1-R_{i,j})}(Y_{\gamma_\eta,u_j}))\le \E_{Y_{\gamma_\eta,u_j}}(nY_{\gamma_\eta,u_j})\\
                &=n\frac{\gamma_\eta u_j}{\gamma_\eta u_j+\gamma_\eta(1-u_j)}=nu_j,\\
    1-F_{i,j}(1-u_j)&=1-\E_{Y_{\gamma_\eta,1-u_j}}(F_{\Beta(R_{i,j},n+1-R_{i,j})}(Y_{\gamma_\eta,1-u_j}))\\
                &=\E_{Y_{\gamma_\eta,1-u_j}}\bigl(1-F_{\Beta(R_{i,j},n+1-R_{i,j})}(1-(1-Y_{\gamma_\eta,1-u_j}))\bigr)\\
                &\le \E_{Y_{\gamma_\eta,1-u_j}}(n(1-Y_{\gamma_\eta,1-u_j}))=n\biggl(1-\frac{\gamma_\eta (1-u_j)}{\gamma_\eta (1-u_j)+\gamma_\eta(1-(1-u_j))}\biggr)\\
                &=n(1-(1-u_j))=nu_j.
  \end{align*}
  From the above formulas for $C_n^{\text{smooth}}$ and $\hat{C}_n^{\text{smooth}}$, we thus obtain
  \begin{align*}
    0\le\lambda_{\text{l}}^{C_n^{\text{smooth}}}=\lim_{u\to 0+}\frac{C_n^{\text{smooth}}(u,u)}{u}\le\lim_{u\to 0+}\frac{\frac{1}{n}\sum_{i=1}^n(nu)^2}{u}=\lim_{u\to0+}n^2u=0
  \end{align*}
  and
  \begin{align*}
    0\le \lambda_{\text{u}}^{C_n^{\text{smooth}}}=\lambda_{\text{l}}^{\hat{C}_n^{\text{smooth}}}=\lim_{u\to 0+}\frac{\hat{C}_n^{\text{smooth}}(u,u)}{u}\le\lim_{u\to 0+}\frac{\frac{1}{n}\sum_{i=1}^n(nu)^2}{u}=\lim_{u\to0+}n^2u=0.
  \end{align*}
\end{proof}

\begin{proof}[Proof of Proposition~\ref{prop:tail:cop:eCC:beta:binom:linking}]
    Let $\bm{U}''=(U_1'',\dots,U_d'')\sim C''$. For $j=1,\dots,d$ and $u_j\in[0,1]$,
    let $W_{n,u_j}\sim \frac{1}{n}\BetaB(n,\gamma_\eta u_j,\gamma_\eta(1-u_j))$
    and $H_{n,j}(u_j,u_j'')=F_{W_{n,u_j}}^{-1}(u_j'')$. Then $H_{n,j}(u_j,U_j'')\deq W_{n,u_j}$,
    $j=1,\dots,d$. To facilitate the computation of the two tail copulas of $C_n^{\text{C},C''\hspace{-0.75ex},\,\nu}$,
    we first find $\lim_{u_j\to0+}\frac{\P(W_{n,u_j}=k/n)}{u_j}$, $k=1,\dots,n$.

    The probability mass function of $W_{n,u_j}$ is $\P(W_{n,u_j}=k/n)={n\choose k}\frac{B(k+\gamma_\eta u_j,
      n-k+\gamma_\eta(1-u_j))}{B(\gamma_\eta u_j,\gamma_\eta(1-u_j))}$, $k=1,\dots,n$. %
    Using that $u_j\Gamma(\gamma_\eta u_j)=\Gamma(\gamma_\eta u_j+1)/\gamma_\eta$ (by the functional
    equation of the gamma function) %
    and that the gamma function $\Gamma$ is continuous on the positive real line, we obtain
    \begin{align*}
        &\mathrel{\phantom{=}}\lim_{u_j\to0+}\frac{\P(W_{n,u_j}=k/n)}{u_j}
        =\lim_{u_j\to0+}{n\choose k}\frac{1}{u_j}\frac{B(k+\gamma_\eta u_j,
        n-k+\gamma_\eta(1-u_j))}{B(\gamma_\eta u_j,\gamma_\eta(1-u_j))}\\
        &=\lim_{u_j\to0+}{n\choose k} \frac{1}{u_j}
        \frac{\Gamma(k+\gamma_\eta u_j)\Gamma(n-k+\gamma_\eta(1-u_j))}{\Gamma(n+\gamma_\eta)}
        \frac{\Gamma(\gamma_\eta)}{\Gamma(\gamma_\eta u_j)\Gamma(\gamma_\eta(1-u_j))}\\ %
        &={n\choose k}\frac{\Gamma(\gamma_\eta)}{\Gamma(n+\gamma_\eta)}
        \lim_{u_j\to0+}\frac{1}{u_j\Gamma(\gamma_\eta u_j)}
          \frac{\Gamma(n-k+\gamma_\eta(1-u_j))\Gamma(k+\gamma_\eta u_j)}{\Gamma(\gamma_\eta(1-u_j))}\\
        &={n\choose k}\frac{\Gamma(\gamma_\eta)}{\Gamma(n+\gamma_\eta)}
        \lim_{u_j\to0+}\frac{\gamma_\eta}{\Gamma(\gamma_\eta u_j+1)}
        \frac{\Gamma(n-k+\gamma_\eta(1-u_j))\Gamma(k+\gamma_\eta u_j)}{\Gamma(\gamma_\eta(1-u_j))}\\
        &={n\choose k}\frac{\Gamma(\gamma_\eta)}{\Gamma(n+\gamma_\eta)}\gamma_\eta
        \frac{\Gamma(n-k+\gamma_\eta)\Gamma(k)}{\Gamma(\gamma_\eta)}
          =\gamma_\eta{n\choose k}\frac{\Gamma(k)\Gamma(n-k+\gamma_\eta)}{\Gamma(n+\gamma_\eta)}\\
        &=\gamma_\eta\binom{n}{k}B(k,n-k+\gamma_\eta).
    \end{align*}
    By summing over $k=\{r,r+1,\dots,n\}$, we obtain $\lim_{u_j\to0+}\frac{\P(W_{n,u_j}\ge r/n)}{u_j}=z_r$
    and thus, for fixed $\bm{x}=(x_1,\dots,x_d)\in[0,\infty)^d$,  %
    \begin{align}
      \lim_{u\to0+}\frac{\bar{F}_{W_{n,{u x_j}}}((r-1)/n)}{u}&=\lim_{u\to0+}\frac{\P(W_{n,{u x_j}}>(r-1)/n)}{u}=\lim_{u\to0+}\frac{\P(W_{n,{u x_j}}\ge r/n)}{u}\notag\\
      &= z_r x_j,\quad r=1,\dots,n+1,  \label{eq:sec:tail:lim}
    \end{align}
    where the case $r=n+1$ holds trivial since $\bar{F}_{W_{n,{u x_j}}}(1)=0$ and $z_{n+1}=0$.

    Consider the lower tail copula and fix $\bm{x}=(x_1,\dots,x_d)\in[0,\infty)^d$.
    For sufficiently small $u>0$ and fixed $i\in\{1,\dots,n\}$, \eqref{eq:sec:tail:lim} gives
    $\lim_{u\to0+}\frac{\bar{F}_{W_{n,{u x_j}}}((R_{i,j}-1)/n)}{u}=z_{R_{i,j}}x_j$,
    $j=1,\dots,d$. Since the survival copula $\hat{C}''$ of $C''$ is 1-Lipschitz, we obtain
    \begin{align*}
        &\mathrel{\phantom{=}}\lim_{u\to0+}\biggl|\frac{\hat{C}''\bigl(\bar{F}_{W_{n,{u x_1}}}((R_{i,1}-1)/n),\dots,\bar{F}_{W_{n,{u x_d}}}((R_{i,d}-1)/n)\bigr)}{u}
        - \frac{\hat{C}''(uz_{R_{i,1}}x_1,\dots,uz_{R_{i,d}}x_d)}{u}\biggr|\\
        &\le \lim_{u\to0+}\sum_{j=1}^d\biggl|\frac{\bar{F}_{W_{n,{u x_j}}}((R_{i,j}-1)/n)}{u}
        - z_{R_{i,j}}x_j\biggr|=0.
    \end{align*}
    Therefore, the above implies
    \begin{align*}
       &\mathrel{\phantom{=}}\lim_{u\to0+} \frac{\hat{C}''\bigl(\bar{F}_{W_{n,{u x_1}}}((R_{i,1}-1)/n),\dots,\bar{F}_{W_{n,{u x_d}}}((R_{i,d}-1)/n)\bigr)}{u}\\
       &=\lim_{u\to0+}\frac{\hat{C}''(uz_{R_{i,1}}x_1,\dots,uz_{R_{i,d}}x_d)}{u}
         =\Lambda_{\text{l}}^{\hat{C}''}(z_{R_{i,1}}x_1,\dots,z_{R_{i,d}}x_d)\\
       &=\Lambda_{\text{u}}^{C''}(z_{R_{i,1}}x_1,\dots,z_{R_{i,d}}x_d).
    \end{align*}
    Hence, using \eqref{eq:emp:CC:rep:survival} yields
    \begin{align*}
        \Lambda_{\text{l}}^{C_n^{\text{C},C''\hspace{-0.75ex},\,\nu}}(\bm{x})
        &=\lim_{u\to0+}\frac{C_n^{\text{C},C''\hspace{-0.75ex},\,\nu}(u\bm{x})}{u}\\
        &=\frac{1}{n}\sum_{i=1}^n\lim_{u\to0+}\frac{\hat{C}''\bigl(\P(W_{n,u x_1}\ge R_{i,1}/n),\dots,\P(W_{n,u x_d}\ge R_{i,d}/n)\bigr)}{u}\\
        &=\frac{1}{n}\sum_{i=1}^n\lim_{u\to0+}\frac{\hat{C}''\bigl(\bar{F}_{W_{n,{u x_1}}}((R_{i,1}-1)/n),\dots,\bar{F}_{W_{n,{u x_d}}}((R_{i,d}-1)/n)\bigr)}{u}\\
        &=\frac{1}{n}\sum_{i=1}^n\Lambda_{\text{u}}^{C''}(z_{R_{i,1}}x_1,\dots,z_{R_{i,d}}x_d).
    \end{align*}

    For the upper tail copula, we first obtain an expression for the survival copula
    $\widehat{C_n^{\text{C},C''\hspace{-0.75ex},\,\nu}}$ of
    $C_n^{\text{C},C''\hspace{-0.75ex},\,\nu}$ similar to \eqref{eq:emp:CC:rep:survival}.
    By symmetry of the beta-binomial distribution, $W_{n,1-ux_j}\deq 1-W_{n,ux_j}$, $j=1,\dots,d$.
    Hence $F_{W_{n,1-ux_j}}((R_{i,j}-1)/n)=$ $\P(W_{n,1-ux_j}\le (R_{i,j}-1)/n)=$
    $\P(1-W_{n,ux_j}\le(R_{i,j}-1)/n)=$ $\P(W_{n,ux_j}\ge (n+1-R_{i,j})/n)=$
    $\P(W_{n,ux_j}\ge\bar{R}_{i,j}/n)=$ $\bar{F}_{W_{n,ux_j}}((\bar{R}_{i,j}-1)/n)$,
    $i=1,\dots,n$, $j=1,\dots,d$.
    For independent $\bm{U}'\sim C_n$ and $\bm{U}''\sim C''$, let $U_j=H_{n,j}^{-1}(U_j',U_j'')$,
    $j=1,\dots,d$. By Theorem~\ref{thm:CC:sto}~\ref{thm:CC:sto:sr}, $\bm{U}\sim C_n^{\text{C},C''\hspace{-0.75ex},\,\nu}$.
    For fixed $\bm{x}=(x_1,\dots,x_d)\in[0,\infty)^d$ and sufficiently small $u$, we obtain
    by \cite[Proposition~1~(5)]{embrechtshofert2013c} that
    \begin{align}
        \widehat{C_n^{\text{C},C''\hspace{-0.75ex},\,\nu}}(u\bm{x})
        &=\bar{C}_n^{\text{C},C''\hspace{-0.75ex},\,\nu}(\bm{1}-u\bm{x})
        =\P(U_1>1-ux_1,\dots,U_d>1-ux_d)\notag\\
        &=\E_{\bm{U}''}(\P(H_{n,1}^{-1}(U_1',U_1'')>1-ux_1,\dots,
        H_{n,d}^{-1}(U_d',U_d'')>1-ux_d\,|\,\bm{U}''))\notag\\
        &=\E_{\bm{U}''}(\P(U_1'>H_{n,1}(1-ux_1,U_1''),\dots,
        U_d'>H_{n,d}(1-ux_d,U_d'')\,|\,\bm{U}''))\notag\\
        &=\E_{\bm{U''}}\bigl(\bar{C}_n(H_{n,1}(1-ux_1,U_1''),\dots,H_{n,d}(1-ux_d,U_d''))\bigr)\notag\\
        &=\E_{\bm{U''}}\bigl(\bar{C}_n(F_{W_{n,1-ux_1}}^{-1}(U_1''),\dots,F_{W_{n,1-ux_d}}^{-1}(U_d''))\bigr)\notag\\
        &=\frac{1}{n}\sum_{i=1}^n\E_{\bm{U''}}\biggl(\,\prod_{j=1}^d\I_{\{R_{i,j}/n>F_{W_{n,1-ux_j}}^{-1}(U_j'')\}}\biggr)\notag\\
        &=\frac{1}{n}\sum_{i=1}^n\E_{\bm{U''}}(\I_{\{R_{i,1}/n>F_{W_{n,1-ux_1}}^{-1}(U_1''),\dots,R_{i,d}/n>F_{W_{n,1-ux_d}}^{-1}(U_d'')\}})\notag\\
        &=\frac{1}{n}\sum_{i=1}^n\P(F_{W_{n,1-ux_j}}^{-1}(U_j'')< R_{i,j}/n,\ j=1,\dots,d)\notag\\
        &=\frac{1}{n}\sum_{i=1}^n\P(F_{W_{n,1-ux_j}}^{-1}(U_j'')\le (R_{i,j}-1)/n,\ j=1,\dots,d)\notag\\
        &=\frac{1}{n}\sum_{i=1}^n\P(U_j''\le F_{W_{n,1-ux_j}}((R_{i,j}-1)/n),\ j=1,\dots,d)\notag\\
        &=\frac{1}{n}\sum_{i=1}^nC''(F_{W_{n,1-ux_1}}((R_{i,1}-1)/n),\dots,F_{W_{n,1-ux_d}}((R_{i,d}-1)/n))\notag\\
        &=\frac{1}{n}\sum_{i=1}^nC''(\bar{F}_{W_{n,ux_1}}((\bar{R}_{i,1}-1)/n),\dots,\bar{F}_{W_{n,ux_d}}((\bar{R}_{i,d}-1)/n)).
    \end{align}
    Therefore, a similar argument to the lower tail copula using
    $\lim_{u\to0+}\frac{\bar{F}_{W_{n,{u
            x_j}}}((\bar{R}_{i,j}-1)/n)}{u}=z_{\bar{R}_{i,j}}x_j$, $j=1,\dots,d$,
    and the fact that $C''$ is 1-Lipschitz yields
    \begin{align*}
        \Lambda_{\text{u}}^{C_n^{\text{C},C''\hspace{-0.75ex},\,\nu}}(\bm{x})
        &=\lim_{u\to0+}\frac{\widehat{C_n^{\text{C},C''\hspace{-0.75ex},\,\nu}}(u\bm{x})}{u}\\
        &=\frac{1}{n}\sum_{i=1}^n\lim_{u\to0+}\frac{C''(\bar{F}_{W_{n,ux_1}}((\bar{R}_{i,1}-1)/n),\dots,\bar{F}_{W_{n,ux_d}}((\bar{R}_{i,d}-1)/n))}{u}\\
        &=\frac{1}{n}\sum_{i=1}^n\Lambda_{\text{l}}^{C''}(z_{\bar{R}_{i,1}}x_1,\dots,z_{\bar{R}_{i,d}}x_d).\qedhere
    \end{align*}
\end{proof}

\begin{proof}[Proof of Proposition~\ref{prop:closure:gauss}]
    Let $\bm{Z}'\sim \N_d(\bm{0}, P')$ and $\bm{Z}''\sim \N_{d''}(\bm{0}, P'')$ be independent
    normal random vectors. Then $\bm{U}'=(\Phi(Z_1'),\dots,\Phi(Z_d'))\sim C'$ and $\bm{U}''=
    (\Phi(Z_1''),\dots,\Phi(Z_{d''}''))\sim C''$.
    For each $j=1,\dots,d$, since the matrix $P^{H_j}$ is positive definite by assumption, we consider the
    $(\ell_j+1)$-dimensional random vector $(X_j,\bm{Z}''_{I_j})\sim \N_{\ell_j+1}(\bm{0}, P^{H_j})$,
    where $\bm{Z}''_{I_j}=(Z_k'')_{k\in I_j}$ as usual.
    By \cite[Theorem~2.5.1]{anderson2003} or \cite[Theorem~2.18]{fang2018symmetric},
    $X_j\,|\,\bm{Z}''_{I_j}\sim\N(\bm{\rho}_j^\top P_{I_j}''^{\,-1}\bm{Z}_{I_j}'',\sigma_j^2)$
    for $\sigma_j=\sqrt{1-\bm{\rho}_j^\top P_{I_j}''^{\,-1}\bm{\rho}_j}$.
    Since $X_j\sim\N(0,1)$, we obtain the $j$th linking function as
    \begin{align*}
      H_j(u_j,\bm{u}_{I_j}'')&=\P(\Phi(X_j)\le u_j\,|\,\Phi(\bm{Z}''_{I_j}) =\bm{u}_{I_j}'')\\
      &=\Phi\Biggl(\frac{\Phi^{-1}(u_j)-\bm{\rho}_j^\top P_{I_j}''^{\,-1} \Phi^{-1}(\bm{u}_{I_j}'')}{\sigma_j}\Biggr),\quad u_j\in[0,1],\ \bm{u}_{I_j}''\in[0,1]^{\ell_j},
    \end{align*}
    with inverse with respect to the first argument given by
    \begin{align*}
        H_j^{-1}(u_j,\bm{u}_{I_j}'')=\Phi(\bm{\rho}_j^\top P_{I_j}''^{\,-1}\Phi^{-1}(\bm{u}_{I_j}'') + \sigma_j\Phi^{-1}(u_j)),\quad u_j\in[0,1].
    \end{align*}
    Note that Definition~\ref{def:linking}~\ref{def:linking:A2} is satisfied because the
    unconditional distribution of $X_j$ is $\N(0,1)$, so $\E[H_j(u_j,\bm{U}_{I_j}'')]=\P(\Phi(X_j)\le
    u_j)=u_j$, $u_j\in[0,1]$. Hence, by Theorem~\ref{thm:CC:sto}~\ref{thm:CC:sto:sr}, the random vector
    $\bm{U}=(U_1,\dots,U_d)$ with
    \begin{align*}
        U_j=H_j^{-1}(U_j',\bm{U}_{I_j}'')=\Phi(\bm{\rho}_j^\top P_{I_j}''^{\,-1}\bm{Z}''_{I_j}+\sigma_jZ_j')
        \eqcolon \Phi(Y_j),\quad j=1,\dots,d,
    \end{align*}
    is distributed according to the CC $C^{\text{C}}=C''\circ_{\bm{H}}C'$. Since
    each $Y_j$ is a linear combination of $(\bm{Z}',\bm{Z}'')$, $j=1,\dots,d$,
    $\bm{Y}=(Y_1,\dots,Y_d)$ is jointly normally distributed with mean vector
    $\bm{0}$. Because $\bm{Z}'$ and $\bm{Z}''$ are independent,
    \begin{align*}
        \cov(Y_{j_1},Y_{j_2})&=\cov(\bm{\rho}_{j_1}^\top P_{I_{j_1}}''^{\,-1}\bm{Z}''_{I_{j_1}} + \sigma_{j_1}Z_{j_1}',\
        \bm{\rho}_{j_2}^\top P_{I_{j_2}}''^{\,-1}\bm{Z}''_{I_{j_2}} + \sigma_{j_2}Z_{j_2}')\notag\\
        &=\sigma_{j_1}\sigma_{j_2}\cov(Z_{j_1}',Z_{j_2}')+\bm{\rho}_{j_1}^\top P_{I_{j_1}}''^{\,-1}
        \cov(\bm{Z}''_{I_{j_1}},\bm{Z}_{I_{j_2}}'') P_{I_{j_2}}''^{\,-1}\bm{\rho}_{j_2}\notag\\
        &=\sigma_{j_1}\sigma_{j_2}P_{{j_1},{j_2}}'+\bm{\rho}_{j_1}^\top
        P_{I_{j_1}}''^{\,-1}P_{I_{j_1},I_{j_2}}''
         P_{I_{j_2}}''^{\,-1}\bm{\rho}_{j_2},\quad j_1,j_2=1,\dots,d.
    \end{align*}
    In particular, $\var(Y_j)=\sigma_j^2 + \bm{\rho}_j^\top P_{I_j}''^{\,-1}\bm{\rho}_j=(1-\bm{\rho}_j^\top P_{I_j}''^{\,-1}\bm{\rho}_j)+\bm{\rho}_j^\top P_{I_j}''^{\,-1}\bm{\rho}_j=1$, so $\cor(\bm{Y})=\cov(\bm{Y})=P$ as stated.
    Therefore, the CC $C^{\text{C}}=C''\circ_{\bm{H}}C'$ of $\bm{U}$ is a $d$-dimensional Gaussian copula
    with correlation matrix $P$ as stated.
    \qedhere
\end{proof}

\printbibliography[heading=bibintoc]

\end{document}

%
%
%
%
